\documentclass[aps,prd,reprint,onecolumn,11pt,superscriptaddress,nofootinbib,floatfix]{revtex4-2}
\usepackage{graphicx,bm,booktabs}
\usepackage{amsmath,amssymb}
\usepackage{placeins,needspace}
\usepackage[T1]{fontenc}
\usepackage{lmodern}
\usepackage[colorlinks=true,urlcolor=blue,citecolor=blue,linkcolor=blue,linktoc=all]{hyperref}
\hypersetup{pdftitle={Horizon-resolved spectroscopy of rotating multicenter Kaluza-Klein black holes},pdfauthor={Krishnashis Mandal, Arindam Mondal, Surya Teja Gavva, Rickmoy Samanta},bookmarksnumbered=true,bookmarksdepth=2}
\newcommand{\dd}{\mathrm{d}}
\newcommand{\ii}{\mathrm{i}}
\newcommand{\R}{\operatorname{Re}}
\newcommand{\I}{\operatorname{Im}}

\newcommand{\subhead}[1]{\par\medskip\noindent\textit{#1.}\quad}
\allowdisplaybreaks[2]
\begin{document}
\title{Horizon-resolved spectroscopy of rotating multicenter Kaluza-Klein black holes}
\author{Krishnashis Mandal}
\affiliation{Indian Institute of Technology Kharagpur, West Bengal 721302, India}
\author{Arindam Mondal}
\affiliation{Indian Institute of Technology Kharagpur, West Bengal 721302, India}
\author{Surya Teja Gavva}
\affiliation{ Rutgers University, Piscataway, NJ 08854-8019, USA}
\author{Rickmoy Samanta}
\affiliation{Indian Institute of Technology Kharagpur, West Bengal 721302, India}

\begin{abstract}
In rotating multicenter Kaluza-Klein geometries, neutral scalar
waves with identical frequencies and lifetimes can deposit most
of their energy in different black holes. We investigate this
phenomenon in stationary binaries, a triple and a chain of four rotating
black holes. When black holes form mirror pairs of equal mass
with spins of equal magnitude and opposite sign, reversing the direction of wave
circulation preserves both the quasinormal and quasibound
spectra while interchanging the absorption currents at the
horizons. In one binary, reversing the phase pattern of a
periodic source switches which black hole absorbs nearly all
of the injected power.
For quasinormal modes localized near stable light rings,
we derive and numerically verify a tunnelling prediction
for the spin dependence of the escape currents.
We also identify mode exchanges in unequal-mass binaries.
For weakly bound scalar clouds, we derive individual absorption
rates, including corrections due to the masses and spins of
the companion black holes. 
Our results demonstrate that frame dragging in the exterior
geometry can strongly influence the absorption of scalar
waves by individual black holes, even when the angular
velocity of every horizon vanishes.
\end{abstract}
\maketitle
\raggedbottom

\section{Introduction}\label{sec:intro}

A scalar wave around two black holes can fall into either
horizon or escape to infinity. Its decay rate measures the
combined loss. It is interesting to study which of the two
black holes absorbs more of the wave. In the systems studied
here, reversing the wave's circulation can swap the dominant
absorber while leaving its frequency and lifetime unchanged.

To study the effect of wave circulation independently of
the orbital motion of the black holes, we consider systems
in stationary equilibrium. The static solutions of Majumdar
and Papapetrou~\cite{Majumdar,Papapetrou} describe several
extremal horizons in one asymptotically flat exterior
geometry~\cite{HartleHawking}. The rotating Kaluza-Klein (KK)
dyons~\cite{Rasheed,Larsen,emparan} admit a similar construction.
Teo and Wan obtained equilibria with parallel or antiparallel
spins~\cite{tw}. Tomizawa et al.\ extended these solutions to
unequal electric and magnetic charges~\cite{asym} and more
general spin orientations~\cite{nonalign}.

In this work, we consider the four-dimensional, axisymmetric
subclass of these solutions in which all black holes lie on
a common axis, with their spins directed along or opposite
to that axis. The black holes may have different masses and
angular momenta, but share a common electric-to-magnetic
charge ratio. Most of our numerical calculations use the
Teo-Wan limit, in which each black hole carries equal
electric and magnetic charges. We also explore departures
from this limit to study the influence of the charge ratio
on the wave spectra and horizon absorption.

Placing the centers on the common spin axis has two
advantages. First, axial symmetry allows us to follow modes at fixed azimuthal number $m$. For a positive
oscillation frequency, changing $m$ to $-m$ reverses the
direction of wave circulation. Second, we can check the
regularity of the full metric at each future horizon
in ingoing coordinates.\footnote{The ingoing coordinates include a
logarithmic shift of the azimuthal angle~\cite{asym,nonalign}.
For collinear centers with spins along the common axis,
the contributions of the other black holes to the metric
functions are independent of this angle. The apparent
divergences cancel and the full metric extends analytically
across each future horizon. Without axial symmetry the
shift can introduce oscillations, so horizon
differentiability requires care. A related issue arises
for rotating multicenter black holes in five-dimensional
supergravity~\cite{Candlish}.}
These coordinates also determine the ingoing boundary conditions
for the scalar field.

Frame dragging persists outside the black holes even though every
horizon has zero angular velocity~\cite{emparan,tw,asym}. We can
therefore study how wave circulation affects absorption without
rotational superradiance at the horizons. The black hole centers have no orbital
motion. In this work, we call a black hole pair corotating when the two angular momenta have
the same sign and counterrotating when they have opposite signs.

\subhead{Two ways to probe the same geometry}
We study how long a scalar disturbance can remain near
the black holes and how much of its energy enters each
horizon or escapes to infinity. A useful starting point is the geometrical optics limit,
in which massless scalar waves propagate along null
geodesics. In a binary, these trajectories reveal where
stable light rings can form and how light can
escape~\cite{SD,DS,kag,moreira}. Stable light rings
are of particular interest because they can support
long-lived scalar resonances. We study these resonances
through quasinormal modes (QNMs), whose complex
frequencies determine how rapidly the field oscillates
and decays~\cite{reviewKS,reviewBerti}.

Motivated by earlier studies of KK
spectra~\cite{KKshadow,KKstatic}, wave propagation in
binaries~\cite{ACI,bernard} and long-lived modes of static
binaries~\cite{TT}, we investigate scalar QNMs in rotating
multicenter geometries. We calculate the currents directed
towards each horizon and towards infinity. We also examine
how a periodic source distributes its power among these
channels. Finally, we follow broader resonances as the
black hole masses and spins change. Earlier work on mode
coalescence and
excitation~\cite{KerrEP,KerrCascade,MotohashiEP,NariaiEP}
helps us interpret the mode exchanges observed in our study.

\Needspace{6\baselineskip}
A second way to probe the same geometry is provided by
gravitationally bound scalar waves. A massive scalar field
can form a cloud whose amplitude decreases exponentially
at large distances. Since no flux escapes to infinity,
the cloud decays entirely through absorption by the
horizons. Such quasibound states (QBSs) have been studied
around individual black holes~\cite{Detweiler,DolanKerr}
and in binaries, including cloud transfer and depletion
by a companion~\cite{Wong,Ikeda,Guo,Yang}. In this work,
one scalar cloud surrounds several stationary horizons.
Following the physical idea of matching waves across
regions~\cite{cvetic,siopsis,Costa}, we relate the diffuse
outer cloud to the wave that reaches each throat.

The two kinds of modes probe different regions of the
underlying spacetime. Quasinormal modes localized near
stable light rings are sensitive to the potential barriers
close to the black holes. A weakly bound scalar cloud, on
the other hand, extends far beyond the system and primarily
feels its total mass and angular momentum. Nevertheless,
the small portion of the cloud that reaches the horizons
can be absorbed predominantly by one black hole.
In both cases, it is interesting to understand how the
distribution of absorption depends on the direction of
wave circulation and on the masses and spins of the
individual black holes.

\subhead{Main results}
To the best of our knowledge, we present the first
calculation of the quasinormal and quasibound spectra
of a neutral scalar field in stationary, rotating
multicenter Kaluza-Klein geometries. We compute
quasinormal modes of both massless and massive scalar
fields, as well as quasibound states of massive fields.
In addition to their complex frequencies, we calculate
the absorption currents at the individual horizons.

We extend the reflection symmetry of light
orbits~\cite{kag,moreira} to scalar waves. In an
equal-mass binary with spins $(\chi,-\chi)$, reversing the wave's
circulation preserves both spectra while interchanging
the horizon currents. We also show that vanishing total
angular momentum alone does not guarantee equal lifetimes
for oppositely circulating waves. For massless QNMs near a stable light ring, we use
tunnelling to predict how the current ratio varies
with spin. We also excite scalar waves using a spatially
localized toroidal source centered on the
equatorial plane. At resonance, reversing the
direction of its rotating phase pattern switches
which black hole absorbs $98.36\%$ of the
injected power. 
For the equal-mass pair at $d/M=0.50$ and $\chi_1=\chi_2=0.12$,
the lowest massive scalar QNMs symmetric under reflection
across the equatorial plane have damping rates at $M\mu=1$
that are $21.1\%$ lower
for $m=+24$ and $8.7\%$ higher for $m=-24$ than those
of their massless counterparts. In unequal-mass binaries, we also find evidence
for exceptional points at which two QNMs with
the same azimuthal number coalesce. For weakly bound circular QBSs, we match the cloud to
each horizon and derive separate absorption rates,
including corrections from companion masses and spins.
In an unequal-mass counterrotating binary, we predict
the spin at which the lighter black hole becomes the
dominant absorber.

\subhead{Organization of the paper}
Section~\ref{sec:geometry} introduces the black hole
configurations and explains how frame dragging persists
outside horizons whose angular velocities vanish.
In Sec.~\ref{sec:wave}, we formulate the scalar wave
problem and explain how the boundary condition at
infinity distinguishes QNMs from QBSs. In Sec.~\ref{sec:ring}, we study absorption and escape
for QNMs localized near stable light rings. Using a
periodic source, we show how reversing wave circulation
can switch the dominant absorber. We also investigate
mode exchanges near exceptional points as the black
hole masses and spins vary. In Sec.~\ref{sec:cloud}, we identify the quasibound
states through their hydrogenic limits. For weakly
bound circular clouds, we derive the absorption rate
at each horizon and test our predictions against
numerical solutions of the wave equation. Section~\ref{sec:common} compares quasinormal and
quasibound spectra on the same geometries. We examine
how the lifetimes of these modes appear in the response
to a periodic source and study absorption near an
exceptional point. We summarize our main results in
Sec.~\ref{sec:conclusion}.

Appendix~\ref{sec:methods} describes our numerical
methods and Appendix~\ref{sec:validation} presents
independent checks of our numerical results.

\section{Rotating multicenter geometries}\label{sec:geometry}
We work in four dimensions with $G=c_{\rm light}=\hbar=1$.
In cylindrical coordinates $(\rho,z,\varphi)$, the black hole
centers lie on the symmetry axis at $\rho=0$ and $z=z_i$.
We denote the coordinate distances from the origin and from
center $i$ by $r=\sqrt{\rho^2+z^2}$ and $r_i$, respectively.
Our conventions are
\begin{equation}
 r_i(\rho,z)=\sqrt{\rho^2+(z-z_i)^2},\qquad M=\sum_i M_i,\qquad
 J_{\rm tot}=\sum_i J_i,\qquad \chi_i=\frac{2J_i}{M_i^2}.
 \label{eq:parameters}
\end{equation}
Here $M_i$ and $J_i$ are the mass and signed angular momentum of
black hole $i$, and $\chi_i$ is its dimensionless spin. Positive
$J_i$ denotes spin along the positive $z$-axis. We use the total
ADM mass $M$ as the unit of length and $1/M$ as the unit of
frequency unless specified otherwise. The total angular momentum
is $J_{\rm tot}$. The magnetic charge $P_i$ and electric charge
$Q_i$ obey~\cite{tw,asym}
\begin{equation}
 P_i=2M_i\cos^3\alpha,\qquad Q_i=2M_i\sin^3\alpha,\qquad
 0<\alpha<\pi/2 .
 \label{eq:charges}
\end{equation}
The common angle $\alpha$ fixes the charge ratio $Q_i/P_i=\tan^3\alpha$.
The strict spin bound $|J_i|<P_i Q_i$ is equivalent to
$|\chi_i|<\sin^3(2\alpha)$. Unless stated otherwise, we work in
the Teo-Wan limit $\alpha=\pi/4$, where $P_i=Q_i=M_i/\sqrt{2}$
at each center. The factor of two in Eq.~\eqref{eq:parameters}
sets the limiting magnitude of $\chi_i$ to unity in this case.

We vary $\alpha$ to study how charge asymmetry affects the
spectra and horizon absorption. At fixed mass and nonzero spin,
moving away from equal charges brings each hole closer to its
spin bound. Our four-dimensional scans do not impose the
additional condition $4P_i/R_{\rm KK}\in\mathbb Z$ required
for a global five-dimensional lift with a fixed circle period
$2\pi R_{\rm KK}$.

For the neutral, minimally coupled probe we need only the Einstein-frame metric,
\begin{equation}
 \dd s^2=-\frac{[\dd t+\rho^2 T(\rho,z)\,\dd\varphi]^2}{W(\rho,z)}
 +W(\rho,z)(\dd\rho^2+\dd z^2+\rho^2\dd\varphi^2).
 \label{eq:metric}
\end{equation}
The metric functions $T(\rho,z)$ and $W(\rho,z)$ depend
on the positions of the black holes through $z-z_i$ and
the distances $r_i(\rho,z)$ defined in
Eq.~\eqref{eq:parameters}. In the product defining $W$,
the upper signs are taken together in the first factor
and the lower signs in the second. We also introduce
the function $B(\rho,z)$, which will be useful in
describing frame dragging and scalar wave propagation.
\begin{equation}
\begin{aligned}
 T(\rho,z)&=2\sum_i\frac{J_i}{[\rho^2+(z-z_i)^2]^{3/2}},\\
 W(\rho,z)&=\prod_{\pm}\Bigg[1+(1\pm\cos 2\alpha)
 \Bigg\{2\sum_i\frac{M_i}{r_i(\rho,z)}
 +\sin^2(2\alpha)\left(\sum_i\frac{M_i}{r_i(\rho,z)}\right)^2\\
 &\hspace{40mm}{}\pm\frac{2}{\sin 2\alpha}
 \sum_i\frac{J_i(z-z_i)}{r_i(\rho,z)^3}\Bigg\}\Bigg]^{1/2},\\
 B(\rho,z)&=W(\rho,z)^2-\rho^2T(\rho,z)^2 .
\end{aligned}
 \label{eq:sums}
\end{equation}
At equal charges,
\[
 W(\rho,z)^2=\left(1+\sum_i\frac{M_i}{r_i(\rho,z)}\right)^4
 -4\left(\sum_i\frac{J_i(z-z_i)}{r_i(\rho,z)^3}\right)^2 .
\]
Turning off all angular momenta in this limit recovers
the Majumdar-Papapetrou (MP)
solution~\cite{Majumdar,Papapetrou,HartleHawking}.
Alternatively, retaining a single center with nonzero
angular momentum recovers the underrotating extremal
Rasheed-Larsen dyon with equal electric and magnetic
charges~\cite{Rasheed,Larsen,tw}.

Using the triangle inequality and the strict spin bound
$2|J_i|<M_i^2\sin^3(2\alpha)$ in Eq.~\eqref{eq:sums},
one can show that $B>0$ throughout the exterior.
It follows that $W>0$ and $g^{tt}=-B/W<0$.
Thus, the gradient of $t$ is timelike, and $t$ increases
monotonically along every future-directed causal curve.
This rules out closed causal curves in the exterior.

Near each future horizon, $r_i=0$, the area $\mathcal A_i$ and the angular velocity of a zero-angular-momentum observer obey
\begin{equation}
\begin{aligned}
 \mathcal A_i&=4\pi\sqrt{M_i^4\sin^6(2\alpha)-4J_i^2}
              =8\pi\sqrt{P_i^2Q_i^2-J_i^2},\\
 -\frac{g_{t\varphi}}{g_{\varphi\varphi}}
 &=\frac{T(\rho,z)}{B(\rho,z)}
 =\frac{2J_i r_i(\rho,z)}{M_i^4\sin^6(2\alpha)-4J_i^2}+O(r_i^2).
\end{aligned}
 \label{eq:h}
\end{equation}
The angular velocity of every horizon is therefore
$\Omega_H=0$~\cite{emparan,tw,asym}. For a neutral scalar
wave with real frequency $\omega$ and azimuthal number $m$,
the time-averaged power absorbed by a horizon is
proportional to $\omega(\omega-m\Omega_H)$.
In our geometry, this factor reduces to $\omega^2$
and is always positive for $\omega>0$. Consequently,
the wave cannot extract rotational energy from the
black holes.
Nevertheless, frame dragging in the exterior modifies
the effective potential barrier encountered by the wave.
Waves circulating in opposite directions can therefore
have different probabilities of reaching and being
absorbed by a given horizon.

\subhead{Black hole configurations}
We use a single black hole as a reference for both the
quasinormal and quasibound spectra.
Table~\ref{tab:geo} lists the multicenter configurations.
We number the holes in order of increasing $z$. In a binary,
hole~1 is the lower hole. If the masses differ, we place
the heavier hole at site~1.
We choose the origin so that $\sum_i M_i z_i=0$.\footnote{For
unequal electric and magnetic charges, the asymptotic mass
dipole can be removed by shifting the origin along the axis
by $(J_{\rm tot}/M)\cot(2\alpha)$. This shift leaves the
separations and spectra unchanged.}
Since the proper distance down each extremal throat is
infinite on a constant-$t$ slice, we use the coordinate
separation $d=z_2-z_1$. For a binary of total mass $M$,
we specify the masses and positions by
\begin{equation}
 x=\frac{M_1}{M},\qquad \frac{M_2}{M}=1-x,\qquad
 (z_1,z_2)=\bigl(-(1-x)d,\,xd\bigr).
 \label{eq:massfraction}
\end{equation}

\subhead{Parallel spins}
We consider two families of binaries with parallel spins.
In family A, the black holes have equal dimensionless
spins, while in family B, they have equal angular
momenta. Using $J_i=\chi_i M_i^2/2$, we obtain
\begin{equation}
\begin{aligned}
 \mathrm{A}:\quad &\chi_1=\chi_2
 &\Longrightarrow\quad
 J_1&=\left(\frac{x}{1-x}\right)^2 J_2,\\
 \mathrm{B}:\quad &J_1=J_2
 &\Longrightarrow\quad
 \chi_1&=\left(\frac{1-x}{x}\right)^2\chi_2 .
\end{aligned}
\label{eq:AB}
\end{equation}
The choices coincide for equal masses. For unequal masses
and nonzero spins, the heavier hole carries more angular
momentum in A because $J_i=\chi_i M_i^2/2$. Both holes are then
at the same fraction of their spin bound. In B each
carries half the total angular momentum, so the lighter
hole is closer to its bound.

\begin{table}[htbp]
\centering\small
\caption{Reference configurations in order of increasing $z$.
In the first block $\chi$ denotes the spin of hole~1.
Unless stated otherwise, we use $d/M=0.50$ for localized QNMs
and $d/M=2$ for broad modes and clouds. For equal-mass binaries
the corresponding nonzero spin magnitudes are $0.12$ and $0.4$.
The triple is shown at $\lambda=1$, before rescaling the spins.
Entries are rounded.}
\label{tab:geo}
\setlength{\tabcolsep}{4pt}
\renewcommand{\arraystretch}{1.10}
\begin{tabular*}{\linewidth}{@{\extracolsep{\fill}}lccc@{}}
\toprule
\textit{Reference binaries} & $x$ & $\chi_1$ & $\chi_2$\\
\midrule
Static              & variable & $0$ & $0$\\
Parallel pair       & $0.50$ & $\chi$ & $\chi$\\
Opposite pair       & $0.50$ & $\chi$ & $-\chi$\\
One spin            & $0.50$ & $\chi$ & $0$\\
Unequal, opposite   & $0.65$ & $\chi$ & $-\chi$\\
Fixed-$J_i$ scan in B & $0.50$--$0.75$ & $0.049/x^2$ & $0.049/(1-x)^2$\\
\midrule
\multicolumn{4}{@{}l}{\textit{Parallel binaries at $x=0.65$ and $d/M=2$}}\\
\addlinespace[2pt]
Case & $(\chi_1,\chi_2)$ & $(J_1,J_2)/M^2$ & $J_{\rm tot}/M^2$\\
\midrule
A, equal $\chi_i$ & $(0.4,0.4)$ & $(0.0845,0.0245)$ & $0.109$\\
B, equal $J_i$    & $(0.11598,0.4)$ & $(0.0245,0.0245)$ & $0.049$\\
C, equal $\chi_i$, $J_{\rm tot}$ as in B & $(0.17982,0.17982)$ & $(0.03799,0.01101)$ & $0.049$\\
\midrule
\textit{Triple and chain} & $M_i/M$ & $z_i/M$ & $\chi_i$\\
\midrule
Balanced triple & $(.30,.40,.30)$ & $(-1.25,0,1.25)$ & $(.48,-.54,.48)$\\
Alternating chain & $(.20,.30,.30,.20)$ & $(-1.8,-.6,.6,1.8)$ & $(.4,-.4,.4,-.4)$\\
\bottomrule
\end{tabular*}
\end{table}
Equation~\eqref{eq:AB} applies for any allowed $\chi_2$.
In the standard mass scans we fix $\chi_2=0.4$. At a given
$x>0.50$, going from A to B reduces only the heavier hole's
spin and thus reduces $J_{\rm tot}$. To vary the distribution of angular momentum at fixed
$J_{\rm tot}$, we compare B and C at $x=0.65$ and $d/M=2$.
C is a member of family A. We reduce both spins in A by
the same factor until $J_{\rm tot}$ matches that of B.
This gives $\chi_1=\chi_2=0.098/[x^2+(1-x)^2]$ at $x=0.65$.
The heavier hole carries $50\%$ of the total in B and $77.5\%$ in C.
The leading frame dragging far from the binary is the same
in both cases, but the rotational field near each hole differs.

\subhead{Varying the masses at fixed $J_i$}
In the standard B scan the two angular momenta are equal,
but their common value varies with $x$. In a second scan
within B we fix $M$, $d/M=2$ and $J_1=J_2=0.0245M^2$.
We vary $x$ from $0.50$ to $0.75$. The two scans meet at
$x=0.65$.
At equal charges the lighter hole would reach its spin
bound at $x\simeq0.77864$.

\begin{figure}[htbp]
\centering
\includegraphics[width=.85\linewidth]{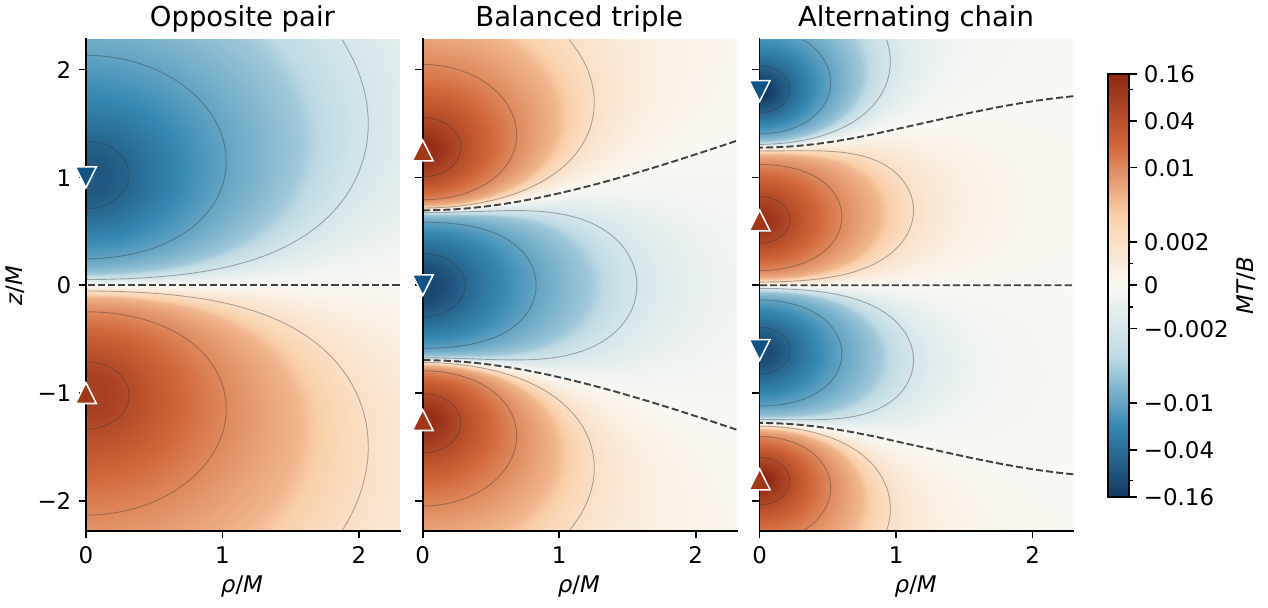}%
\caption{Frame dragging at $J_{\rm tot}=0$ and $P_i=Q_i$.
All panels use the same symmetric logarithmic scale for
$MT(\rho,z)/B(\rho,z)$ from $-0.16$ to $0.16$, linear for
magnitudes below $0.004$. Dashed curves mark zero
frame dragging. Upward and downward triangles indicate positive
and negative spins, respectively. The opposite pair has $d/M=2$
and $(\chi_1,\chi_2)=(0.4,-0.4)$. Reflection reverses the color
in the pair and the alternating chain but preserves it in the triple.}
\label{fig:geometry}
\end{figure}

\subhead{Zero total angular momentum}
Figure~\ref{fig:geometry} compares the equal-mass
counterrotating pair, the balanced triple and the alternating four chain.
In all three, $J_{\rm tot}=0$, so the leading contribution
$2J_{\rm tot}/r^3$ to $T$ vanishes. Frame dragging persists
near each hole. In the pair and the chain, reflection across
$z=0$ pairs holes with equal and opposite spins. In the triple,
the two outer holes have equal spins. For a binary with
$(\chi_1,\chi_2)=(\chi,-\chi)$, Eq.~\eqref{eq:parameters} gives
$J_{\rm tot}/M^2=(x-1/2)\chi$, which is $0.15\chi$ at $x=0.65$.

\section{Scalar waves, horizon currents and reflection symmetry}
\label{sec:wave}

For a neutral scalar of mass $\mu$, we write
$\Phi(t,\rho,z,\varphi)=e^{-\ii\omega t+\ii m\varphi}u(\rho,z)$,
where $m$ is an integer and $\omega=\omega_R-\ii\Gamma$.
We take $\omega_R>0$. The width $\Gamma=-\I\omega>0$ sets
the amplitude lifetime $\tau=1/\Gamma$. Subscripts $\pm$
denote opposite circulations at fixed $|m|$, so
$\tau_+/\tau_-=\Gamma_-/\Gamma_+$.
The Klein-Gordon equation $(\Box_g-\mu^2)\Phi=0$ becomes
\begin{equation}
 \begin{aligned}
 &-\frac{1}{\rho}\frac{\partial}{\partial\rho}
       \left(\rho\frac{\partial u(\rho,z)}{\partial\rho}\right)
 -\frac{\partial^2u(\rho,z)}{\partial z^2}\\
 &\quad+\left[\frac{m^2}{\rho^2}+\mu^2 W(\rho,z)
        +2m\omega T(\rho,z)-\omega^2B(\rho,z)\right]u(\rho,z)=0 .
 \end{aligned}
 \label{eq:wave}
\end{equation}
Only $2m\omega T$ changes sign under $m\to-m$. Spin still
affects modes with $m=0$ through $B$ and $W$.

On the axis $u/\rho^{|m|}$ must be smooth and even in $\rho$.
Regularity at each future horizon selects the ingoing
wave~\cite{asym,nonalign},
\begin{equation}
 \begin{aligned}
 u(\rho,z)&\sim a_i(\theta_i)\exp\Bigg[
 \frac{\ii\omega\mathcal A_i}{4\pi r_i(\rho,z)}
 +\frac{8\pi\ii}{\mathcal A_i}\Bigg\{mJ_i\\
 &\quad{}-\omega M_i^3\sin^4(2\alpha)
 \left(1+\sin^2(2\alpha)\sum_{j\ne i}\frac{M_j}{|z_i-z_j|}\right)
 \Bigg\}\ln\frac{r_i(\rho,z)}{M}\Bigg].
 \end{aligned}
 \label{eq:ingoing}
\end{equation}
Here $a_i(\theta_i)$ is the angular amplitude and
$\cos\theta_i=(z-z_i)/r_i$. At fixed $\omega$, the horizon
area sets the $1/r_i$ phase. The logarithmic term depends
on $J_i$ and the companion masses.

The boundary condition at infinity distinguishes the two spectra.
For QNMs we analytically
continue the outgoing wave with $k=\sqrt{\omega^2-\mu^2}$
from real $\omega>\mu$. QBSs decay exponentially, with
$\R\sqrt{\mu^2-\omega^2}>0$. The clouds have binding
energy $E_b=\mu-\omega_R>0$. The labels $(n,\ell)$ refer
to the hydrogenic limit of weak binding. At finite binding, $\ell$ is generally
not conserved.

\subhead{Horizon currents}
The lifetime measures the total loss. To separate the different  escape
channels, we enclose the system in a sphere and excise a
small sphere around each hole. On each sphere $\mathcal S_j$ the
normal points out of the remaining volume $\mathcal V$,
hence into the throat at each inner boundary.
In real coordinates, with Euclidean area element $\dd S$ and
$\dd^3x=\rho\,\dd\rho\,\dd z\,\dd\varphi$, we define
\begin{equation}
 \begin{aligned}
 F_j&=\int_{\mathcal S_j}
 \I\!\left[u(\rho,z)^*\partial_n u(\rho,z)\right]\dd S,\\
 Q_{\mathcal V}&=\int_{\mathcal V}
 [\omega_R B(\rho,z)-mT(\rho,z)]
 |u(\rho,z)|^2\,\rho\,\dd\rho\,\dd z\,\dd\varphi .
 \end{aligned}
 \label{eq:flux}
\end{equation}
The signed currents $F_j$ and scalar charge $Q_{\mathcal V}$
follow from phase symmetry. Both decay as the squared amplitude,
\[
 Q_{\mathcal V}(t)=Q_{\mathcal V}e^{-2\Gamma t},
 \qquad
 F_j(t)=F_je^{-2\Gamma t}.
\]
The imaginary part of the integrated wave equation gives
\begin{equation}
 F_o+\sum_i F_i=2\Gamma Q_{\mathcal V},\qquad
 \Gamma_i=\frac{F_i}{2Q_{\mathcal V}},\qquad
 f_i=\frac{F_i}{\sum_j F_j},\qquad
 \Gamma_{\rm QBS}=\sum_i\Gamma_i .
 \label{eq:balance}
\end{equation}
The sums run over horizons. The partial rate $\Gamma_i$
and horizon fraction $f_i$ are independent of normalization
and time. For a QBS, $F_o\to0$ at infinity, so absorption
accounts for the entire decay. A QNM can also radiate to
infinity. In a binary, the lower and upper currents are
$F_l=F_1$ and $F_u=F_2$. The three channel fractions are 
\[
 \frac{F_j}{F_l+F_u+F_o},\qquad j=l,u,o.
\]
For a freely decaying QNM, the scalar charge in the
region between two measuring spheres decreases with
time. The currents through the two spheres can
therefore differ. Thus the QNM
current can depend on the measuring radius.

\subhead{Periodic driving}
To obtain an unambiguous measure of the time-averaged
power absorbed by each black hole, we can continuously
supply energy to the scalar field using a periodic
source. In the steady state, the power supplied by
the source balances the total power absorbed by the
black holes and radiated to infinity.

We introduce the source $s_{\rm ext}(\rho,z)$ on
the right-hand side of Eq.~\eqref{eq:wave} and
take the driving frequency $\omega>0$ to be real.
The steady scalar currents then satisfy
\[
 F_o+\sum_i F_i
 =-\I\int_{\mathcal V}
 u(\rho,z)^*s_{\rm ext}(\rho,z)\,\dd^3x .
\]
Since the scalar charge in a source-free shell
remains constant, the same net current crosses
its inner and outer boundaries. The measured
current is therefore independent of the radius
of the sphere within that shell.

The time-averaged power in each channel is
proportional to $\omega F_j$. Since all channels
have the same driving frequency, their current
fractions directly give the fractions of the
injected power.
\subhead{Reflection symmetry and circulation reversal}
\phantomsection\label{sec:exchange}
In an equal-mass binary with opposite spins,
reflection across $z=0$ interchanges the two
black holes. More generally, whenever reflection
pairs black holes with $M_j=M_i$ and $J_j=-J_i$,
the functions $W$ and $B$ remain unchanged,
while $T$ changes sign. Simultaneously reversing
$m$ therefore leaves the frame-dragging term
$2m\omega T$ and hence Eq.~\eqref{eq:wave}
unchanged.

The ingoing phase~\eqref{eq:ingoing} is also
preserved since the product $mJ_i$ remains
unchanged at the reflected horizon. Reflection
preserves the boundary condition at infinity
as well~\cite{Hu}. Consequently, every mode with
$m\ne0$ has a partner with opposite circulation
at the same complex frequency,
\begin{equation}
 u_{-m}(\rho,z)=u_m(\rho,-z).
 \label{eq:exchange}
\end{equation}
The reflection symmetry of null
geodesics~\cite{kag,moreira} thus extends to both
quasinormal and quasibound spectra. Reversing
circulation preserves the frequency and lifetime
but interchanges the horizon currents of equally
normalized modes. The same exchange occurs when
we reverse the phase pattern of a periodic source
symmetric about the equatorial plane.

A different symmetry arises when reflection
pairs black holes with equal masses and equal
angular momenta, $M_j=M_i$ and $J_j=J_i$.
In this case, reflection preserves $m$ and
interchanges the electric and magnetic charges,
\begin{equation}
 \bigl(\alpha,u_m(\rho,z)\bigr)
 \longmapsto
 \bigl(\pi/2-\alpha,u_m(\rho,-z)\bigr).
 \label{eq:complement}
\end{equation}
At $\alpha=\pi/4$, the electric and magnetic
charges are equal, so reflection leaves the
geometry unchanged. The modes of the equal-mass
parallel binary and the balanced triple can then
be chosen even or odd under reflection, satisfying
$u_m(\rho,-z)=\pm u_m(\rho,z)$, respectively.
Both parities give equal currents at reflected
horizons, although opposite circulations can
have different frequencies and lifetimes.

To understand how the individual spins affect
the spectrum, we gradually turn on the angular
momenta while keeping the masses, positions
and $\alpha=\pi/4$ fixed. We introduce a common
spin multiplier $\lambda$,
\[
 J_i\longrightarrow\lambda J_i.
\]
The values $\lambda=0,1,-1$ correspond to the
static MP, original rotating and spin-reversed
geometries, respectively. For a simple pole at
fixed $m$, differentiating Eq.~\eqref{eq:wave}
at $\lambda=0$ gives
\begin{equation}
 \left.\frac{\dd\omega}{\dd\lambda}\right|_{\lambda=0}
 =2m\,\frac{\displaystyle\sum_i J_i\int
 \frac{u(\rho,z)^2}{[\rho^2+(z-z_i)^2]^{3/2}}
 \,\dd^3x}
 {\displaystyle\int B(\rho,z)\,u(\rho,z)^2
 \,\dd^3x}.
 \label{eq:spin}
\end{equation}
Here $u$ is the static mode profile. We evaluate
both integrals on the contour described in
Appendix~\ref{sec:methods}.\footnote{The weight
is $u^2$ because the analytically continued wave
operator is symmetric under transposition.}

Equation~\eqref{eq:spin} shows that the spatial
distribution of the wave determines how strongly
each spin contributes to the frequency shift.
In the balanced triple, for example, the wave
can respond differently to the spins of the
central and outer black holes. Their contributions
need not cancel even when $J_{\rm tot}=0$.
Reversing circulation can therefore change both
the oscillation frequency and the lifetime.
\section{Quasinormal modes}\label{sec:ring}

Equation~\eqref{eq:spin} shows that each mode samples the spins
differently. We now ask how reversing the circulation of the scalar field affects
a QNM's frequency, lifetime and current into each horizon.
We start with a single black hole, then study localized and
broad QNMs in multicenter systems. Unless stated otherwise,
we take $\mu=0$ and $\alpha=\pi/4$.

\Needspace{4\baselineskip}
\subhead{Circulation around a single black hole}
For a single dyon, $B(\rho,z)=(1+M/r)^4-4J^2/r^4$ depends
only on $r=\sqrt{\rho^2+z^2}$. We can therefore separate the
massless wave into spherical harmonics $Y_{\ell m}(\theta,\varphi)$.
The radial term proportional to $m\chi$ changes sign with
circulation. This has direct consequences on spectra. For example, at $\chi=0.6$, the $m=+1$ dipole oscillates
about $25\%$ faster than its $m=-1$ counterpart, yet their damping
rates differ by only $3\%$ (Table~\ref{tab:one}).

\begin{table}[htbp]\centering\small
\caption{Quasinormal frequencies of a massless scalar around a single black hole. The static frequencies agree with the extremal Reissner-Nordstr\"om values ~\cite{Ono,newextremal}.}\label{tab:one}
\begin{tabular}{@{}crcrrl@{}}\toprule
$\ell$ & $m$ & $\chi$ & $M\omega_R$ & $M\Gamma$ & Literature comparison $M\omega$\\\midrule
1 & $1$ & 0 & 0.37764186 & 0.08938431 & $0.37764-0.089384\ii$\\
2 & $2$ & 0 & 0.62657278 & 0.08874832 & $0.62657-0.088748\ii$\\\midrule
1 & $-1$ & .6 & 0.346117 & 0.087944 & \\
1 & $0$  & .6 & 0.382090 & 0.086870 & \\
1 & $+1$ & .6 & 0.432087 & 0.085271 & \\
2 & $-2$ & .6 & 0.565864 & 0.087467 & \\
2 & $0$  & .6 & 0.634042 & 0.086348 & \\
2 & $+2$ & .6 & 0.735751 & 0.084437 & \\\bottomrule
\end{tabular}
\end{table}

\Needspace{4\baselineskip}
\subhead{Stable light rings and localized QNMs}
\leavevmode\phantomsection\label{sec:trapping}%
To understand how long a scalar disturbance can
remain near a binary, we first examine the stability
of light rings. In the
geometrical optics limit, massless scalar waves
propagate along null geodesics. Near a stable light
ring, neighboring rays remain confined to a small
region. This allows long-lived scalar QNMs to
develop, with energy escaping through the surrounding
potential barriers towards the horizons and
infinity~\cite{SD,DS,TT}. The orbital frequency
also provides an estimate of $\omega_R/|m|$ at
large $|m|$. We therefore examine how the black
hole spins affect the location and stability of
these orbits.
A light ring is a circular null orbit at fixed
$(\rho,z)$. We distinguish the two directions of
circulation by the signs of $m$, with $+$ denoting
$m>0$ and $-$ denoting $m<0$. The impact parameter
magnitudes $b_\pm$ and orbital frequencies $\Omega_\pm$
satisfy~\cite{SD,DS,kag,moreira}
\begin{equation}
 b_\pm(\rho,z)=\rho W(\rho,z)\mp\rho^2T(\rho,z),\qquad
 |\Omega_\pm(\rho,z)|=\frac{1}{b_\pm(\rho,z)} .
 \label{eq:impact}
\end{equation}
Light rings occur at stationary points of $b_\pm$.
A local maximum corresponds to a stable orbit and
hence to a minimum of $|\Omega_\pm|$, which we call
the \emph{optical minimum}.

In the absence of spin and at $\alpha=\pi/4$, the
geometry reduces to that of an MP binary. For equal masses, the light ring in
the equatorial plane $z=0$ is stable within the
interval~\cite{SD}
\begin{equation}
 \frac{2}{\sqrt{27}}<\frac{d}{M}<\sqrt{\frac{8}{27}} .
 \label{eq:MPwindow}
\end{equation}
At the lower limit, the orbit loses stability against
vertical displacements. At the upper limit, it merges
with a radially unstable orbit. Within this interval,
the MP binary supports a family of scalar QNMs whose
damping rates become exponentially small as $|m|$
increases~\cite{TT}.

\begin{figure}[htbp]
\centering
\includegraphics[width=.97\linewidth]{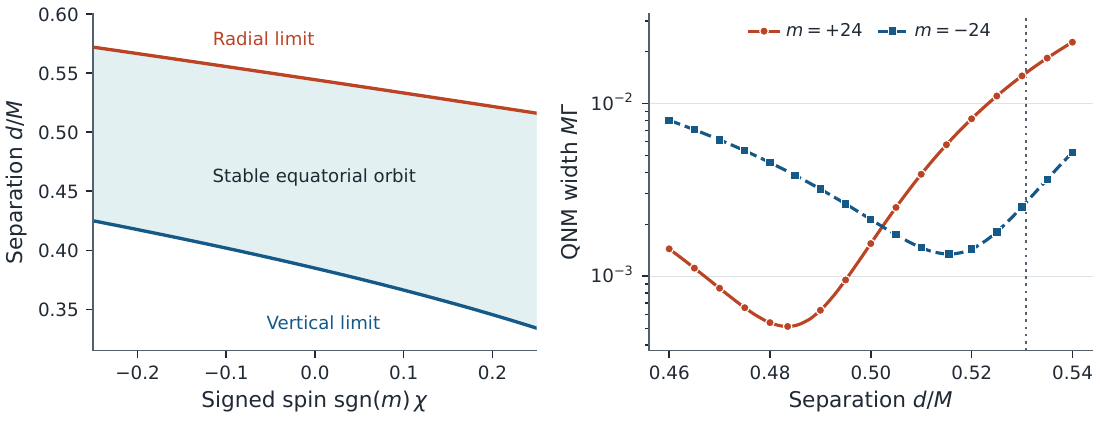}%
\caption{Equal-mass binary with parallel spins.
Left, range of separations admitting stable equatorial
light rings for the two directions of circulation.
Right, damping rates of localized massless scalar QNMs
with $m=\pm24$ at $\chi=0.12$. The dotted line marks
the radial stability limit for positive circulation.}
\label{fig:trapping}
\end{figure}

For parallel spins, $\chi_1=\chi_2=\chi>0$, the
stable light ring remains in the equatorial plane.
Frame dragging shifts both stability limits towards
smaller separations for $m>0$ and larger separations
for $m<0$ (Table~\ref{tab:opt} and
Fig.~\ref{fig:trapping}).

For an equal-mass binary with opposite spins,
$\chi_1=-\chi_2=\chi>0$, the two contributions to
frame dragging cancel at $z=0$, but their vertical
gradients add. The stable light ring therefore
shifts away from the equatorial plane towards the
black hole whose spin opposes the photon's
circulation. It lies closer to the upper black
hole for $m>0$ and to the lower one for $m<0$.
Reversing $m$ changes $z$ to $-z$ while preserving
$\rho$ and both stability limits~\cite{kag,moreira}. As we show below, frame dragging also lowers the
effective potential barrier for scalar waves towards
the nearer black hole and raises it towards the
farther one. 
\begin{table}[htbp]\centering\small
\caption{Range of separations admitting stable light
rings in equal-mass binaries at $\alpha=\pi/4$.
The signs in the third column denote the direction
of circulation. For opposite spins, the two light
rings are related by reflection across the equatorial
plane and have identical stability limits.}
\label{tab:opt}
\begin{tabular}{@{}lccrr@{}}\toprule
Configuration & $|\chi|$ & Direction
& Lower $d/M$ & Upper $d/M$\\\midrule
Static   & 0   & both & .384900 & .544331\\
Parallel & .02 & $+$  & .381332 & .542092\\
Parallel & .02 & $-$  & .388404 & .546564\\
Parallel & .12 & $+$  & .362374 & .530819\\
Parallel & .12 & $-$  & .405058 & .557650\\
Opposite & .02 & both & .418662 & .544400\\
Opposite & .12 & both & .490705 & .546860\\
\bottomrule
\end{tabular}
\end{table}

\Needspace{4\baselineskip}
\subhead{Lifetimes of localized QNMs}
At $d/M=0.50$ the static light ring has $\rho/M=\sqrt3/4$
and $M|\Omega|=4/(9\sqrt3)\simeq0.25660$. For the lowest
localized QNM with $|m|=24$ we find $M\omega_R/|m|=0.26172$.
Thus, as expected, the orbital frequency of the stable light ring
provides an accurate estimate of the QNM oscillation
frequency, with $\omega_R\simeq |m|\,|\Omega|$ holding
to within $2\%$.

\begin{figure}[htbp]
\centering
\includegraphics[width=.94\linewidth]{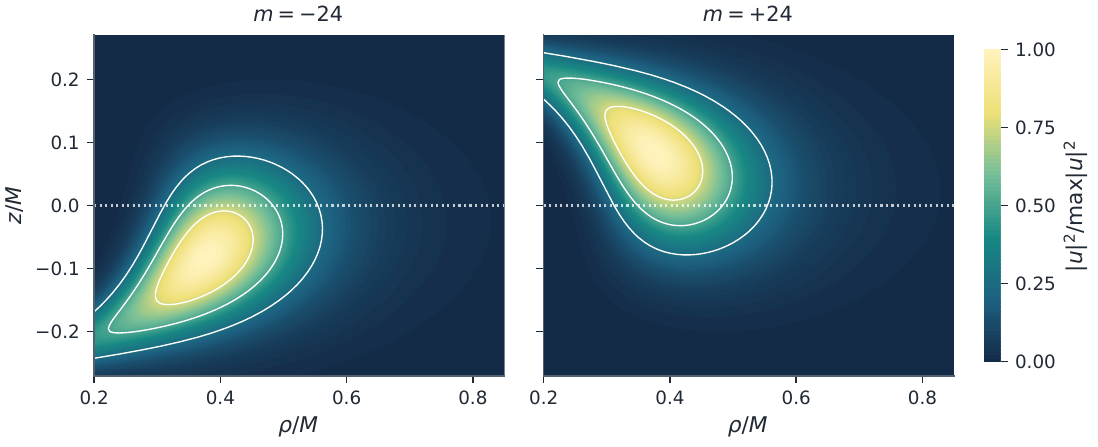}%
\caption{Intensity $|u|^2$ divided by its sampled maximum
for each sign in the opposite-spin binary of Table~\ref{tab:trap}.
The peaks are at $(\rho,z)/M=(0.375,\pm0.085)$ for $m=\pm24$.
The complex coordinate stretching used to impose
the boundary conditions (Appendix~\ref{sec:methods})
lies entirely outside the plotted region. The horizons are at
$\rho=0$, $z/M=\pm0.25$.}
\label{fig:fields}
\end{figure}

Giving the black holes opposite spins of magnitude $0.12$ lowers $\omega_R$ by only
$0.232\%$ but increases $\Gamma$ by a factor of $11.2$
(Table~\ref{tab:trap}). Reversing $m$ moves the intensity peak
towards the other hole (Fig.~\ref{fig:fields}) while preserving
$\omega_R$ and $\Gamma$ [Eq.~\eqref{eq:exchange}].

\begin{table}[htbp]\centering\small
\caption{Localized QNMs of a massless scalar at $d/M=0.50$ and $|m|=24$. Subscripts give the sign of $m$. The lower hole carries spin $\chi_1$.}\label{tab:trap}
\begin{tabular}{@{}llrrrr@{}}\toprule
System & $(\chi_1,\chi_2)$ & $M\omega_{R,+}$ & $10^3M\Gamma_+$ & $M\omega_{R,-}$ & $10^3M\Gamma_-$\\\midrule
Static & $(0,0)$ & 6.28128 & .891 & 6.28128 & .891\\
Parallel & $(.12,.12)$ & 6.42818 & 1.545 & 6.13841 & 2.131\\
Opposite & $(.12,-.12)$ & 6.26674 & 9.993 & 6.26674 & 9.993\\
One spin & $(.12,0)$ & 6.35038 & 1.957 & 6.20508 & 4.123\\
Parallel & $(.24,.24)$ & 6.57893 & 5.159 & 6.00056 & 4.690\\\bottomrule
\end{tabular}
\end{table}

As $|m|$ increases from $12$ to $36$, the static width falls
by a factor of $47$. With opposite spins it falls by only $25\%$.

For parallel spins $\chi=0.12$, the smallest sampled widths
occur at $d/M=0.4835$ for $m=+24$ and $0.5155$ for $m=-24$
(Fig.~\ref{fig:trapping}). The $m=+24$ QNM persists beyond
the radial stability limit of its light ring.

For equal masses and parallel spins, the scalar modes
can be classified as even or odd according to whether
the scalar field remains unchanged or changes sign
under reflection across the equatorial plane.
At $d/M=0.50$, the lowest odd $m=+24$ mode decays
six times as fast as the lowest even mode.

\begin{figure}[htbp]
\centering
\includegraphics[width=.97\linewidth]{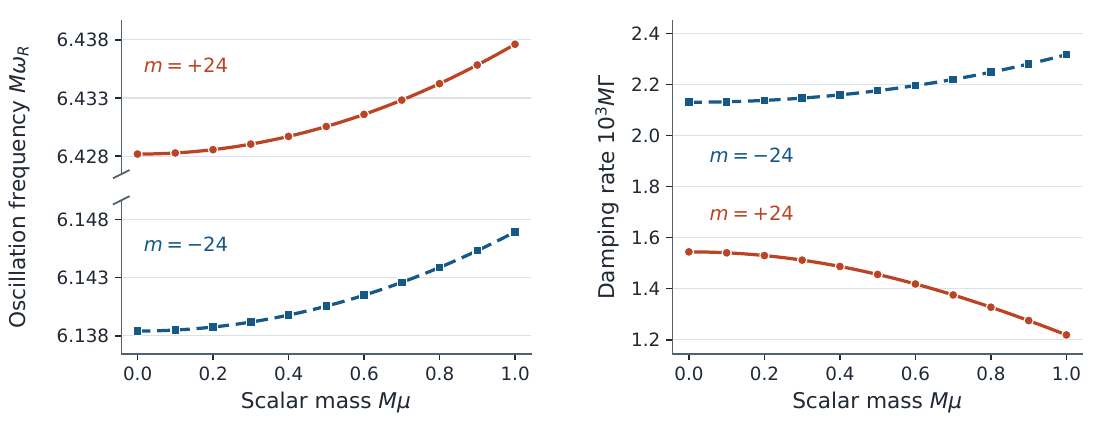}%
\caption{Lowest even QNMs of the parallel binary
at $d/M=0.50$ and $\chi_1=\chi_2=0.12$. The split frequency
axis (left) resolves small shifts. The damping rates (right)
change in opposite directions. Curves interpolate about 50 numerical solutions for each
sign of $m$. For clarity, every fifth point is marked.}
\label{fig:massive_qnms}
\end{figure}

We next consider the lowest even modes with $m=\pm24$.
As we increase $M\mu$ from $0$ to $1$, both modes
continue to radiate to infinity
(Fig.~\ref{fig:massive_qnms}). Their oscillation
frequencies rise by less than $0.15\%$, yet the
damping rate $\Gamma$ decreases by $21.1\%$ for
$m=+24$ and increases by $8.7\%$ for $m=-24$.

\FloatBarrier
\Needspace{4\baselineskip}
\subhead{Tunnelling into the two horizons}
The damping rate measures the total loss of the
scalar wave but does not tell us how much of the
wave enters each black hole. We now examine how
the currents into the two horizons depend on spin.

\begin{figure}[htbp]
\centering
\includegraphics[width=.97\linewidth]{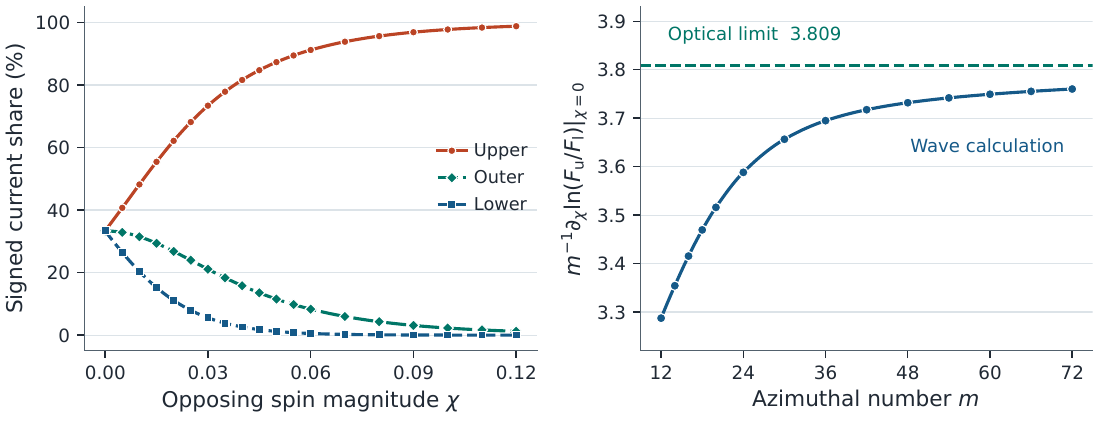}%
\caption{Massless scalar QNMs of the opposite-spin
binary at $d/M=0.50$. Left, the three signed current fractions
for $m=+24$ on the surfaces of Table~\ref{tab:slope}. The
markers are wave solutions. 
Right, the initial slope of the logarithm of
the horizon current ratio, divided by $m$, approaches the
tunnelling prediction in Eq.~\eqref{eq:slope}.}
\label{fig:escape}
\end{figure}

We return to the massless scalar field in the
equal-mass binary at $d/M=0.50$ with spins
$(\chi,-\chi)$. In the static MP limit, reflection
symmetry ensures equal currents into the two
horizons, $F_u=F_l$. As we increase $\chi$, the
current towards the upper black hole increases
relative to that towards the lower one for $m>0$
(Fig.~\ref{fig:escape}). Reversing $m$ interchanges
the two currents [Eq.~\eqref{eq:exchange}].

\begin{figure}[htbp]
\centering
\includegraphics[width=.98\linewidth]{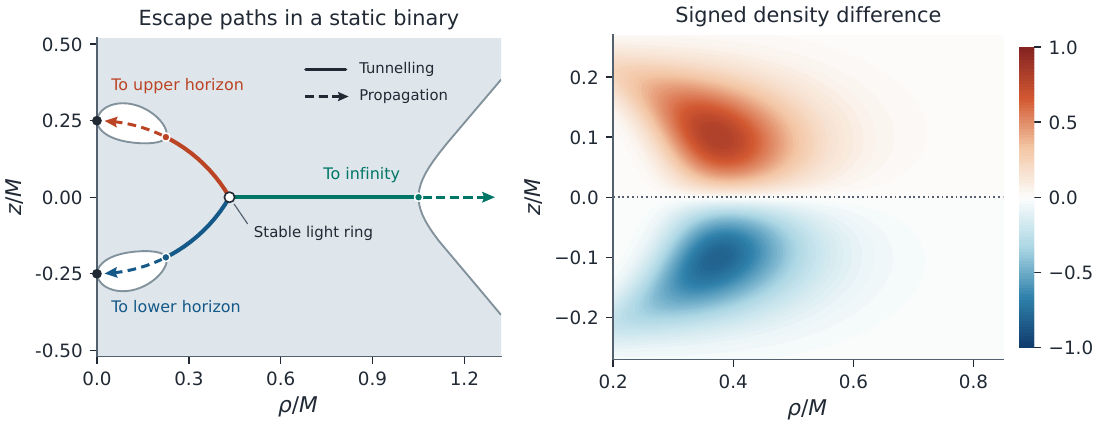}%
\caption{Equal-mass binaries at $d/M=0.50$.
Left, solid curves show tunnelling from the stable light ring
across the grey barriers of the static binary. Dashed arrows
indicate propagation towards the horizons or infinity.
Right, for $(\chi_1,\chi_2)=(0.12,-0.12)$ we normalize each
mode to the same sum of $\rho|u|^2$ on the uniform real grid
of Fig.~\ref{fig:fields}. Color shows
$\rho(|u_+|^2-|u_-|^2)/\max_{m,\rho,z}(\rho|u_m|^2)$.
To compare the wave intensities directly, we retain
the cylindrical volume factor $\rho$ but omit the
circulation-dependent factor $\omega_R B-mT$ in
the scalar charge density [Eq.~\eqref{eq:flux}].}
\label{fig:paths}
\end{figure}

To understand this asymmetry, we consider the
potential barriers separating the stable light
ring from the two horizons and infinity
(Fig.~\ref{fig:paths}). For large positive $m$,
$\omega_R/m$ approaches the orbital frequency.
The tunnelling action across each barrier is
\begin{equation}
 S_j(\chi)=\int_{\text{path }j}
 \sqrt{\frac{1}{\rho^2}+\frac{2\omega_R}{m}T(\rho,z)
 -\frac{\omega_R^2}{m^2}B(\rho,z)}\,
 \sqrt{\dd\rho^2+\dd z^2},
 \label{eq:q}
\end{equation}
where $j=u,l,o$ labels the upper horizon, lower
horizon or infinity. At zero spin, inversion about either hole maps the
equatorial path to infinity onto a path down its throat.
All three actions equal $0.09906957$ at the optical minimum.

At zero spin the paths are stationary and the spin derivatives
of $B(\rho,z)$ and the orbital frequency vanish. Only $T(\rho,z)$
contributes at first order. Differentiating with respect to
$\chi$, we find $S'_u(0)=-0.95225571$, $S'_l(0)=-S'_u(0)$
and $S'_o(0)=0$. Spin lowers the upper barrier and raises the
lower one. If these paths dominate and the prefactors of
$e^{-2mS_j(\chi)}$ in the currents vary slowly with spin, we predict
\begin{equation}
 \lim_{m\to\infty}\frac{1}{m}
 \left.\frac{\partial}{\partial\chi}\ln\frac{F_u(\chi)}{F_l(\chi)}\right|_{\chi=0}
 =-4S'_u(0)=3.80902284 .
 \label{eq:slope}
\end{equation}
At $m=72$ the numerical slope lies $1.28\%$ below this limit
(Table~\ref{tab:slope} and Fig.~\ref{fig:escape}).

\begin{table}[htbp]\centering\small
\caption{Small-spin response of the two throat currents at
$d/M=0.50$. The outer sphere has radius $1.05M$, and its
inversion images define the two inner measuring surfaces.
The last row compares the wave results with
Eq.~\eqref{eq:slope}.}\label{tab:slope}
\begin{tabular}{@{}lrrrrrr@{}}\toprule
$m$ & 12 & 24 & 36 & 48 & 60 & 72\\\midrule
Scaled derivative &3.2873&3.5882&3.6949&3.7319&3.7494&3.7602\\
Difference (\%) &$-13.70$&$-5.80$&$-3.00$&$-2.02$&$-1.57$&$-1.28$\\\bottomrule
\end{tabular}
\end{table}

At zero spin, approximately one-third of the scalar
current escapes through each of the three channels
for $m=+24$ (Fig.~\ref{fig:escape}). As the spins
increase, the potential barrier towards the upper
black hole decreases, while that towards the lower
one increases. At $\chi=0.12$, the angular frequency
of the wave pattern, $M\omega_R/24=0.26111$, is
sufficiently high for the wave to propagate towards
the upper black hole and infinity without tunnelling.
The wave must still tunnel through the barrier
towards the lower black hole.

Using the measuring surfaces specified in
Table~\ref{tab:slope}, we find that $98.77\%$ of
the total signed current flows towards the upper
black hole. For a freely decaying QNM, the scalar charge stored
between two measuring surfaces decreases with time.
The currents through these surfaces can therefore
differ even when they enclose the same black hole
[Eq.~\eqref{eq:balance}]. A periodic source, on the
other hand, continuously replenishes the energy lost
through the horizons and to infinity. In the resulting
steady state, the time-averaged current is independent
of the measuring surface, provided the region between
the surfaces contains no source. We now use
periodic driving to determine the power absorbed by
each black hole.

\Needspace{4\baselineskip}
\subhead{Horizon absorption under periodic driving}
\leavevmode\phantomsection\label{sec:periodic}%
We now introduce a periodic scalar source to determine
how much power each black hole absorbs and how much
escapes to infinity. In the steady state, the power
supplied by the source balances the total power lost
through these three channels. A source orbiting with angular velocity $\Omega$
excites scalar waves at frequencies
$\omega=m\Omega$~\cite{Warburton2010}. Waves emitted
by several orbiting sources can also
interfere~\cite{Mendes2011}. Resonant absorption by
a massive black hole can arise when the source is
itself a small binary~\cite{Cardoso2021}. Here we wish to study how reversing the direction
of wave circulation affects the distribution of
absorbed power while keeping the driving frequency
fixed. To this end, we prescribe the phase of the
source directly~\cite{Kanai2013},
\[
 m\varphi-\omega t.
\]
Changing $m$ to $-m$ at fixed $\omega>0$ reverses
the direction in which the phase pattern rotates.

We consider a smooth toroidal source surrounding
the symmetry axis. Its cross section in the
$(\rho,z)$ plane is a disk of radius $R_s=0.095M$
centered at $(\rho_{\rm src},z_{\rm src})$. Writing
\[
 D^2=(\rho-\rho_{\rm src})^2+(z-z_{\rm src})^2,
\]
we choose the source profile
\[
 s_{\rm ext}(\rho,z)=
 \begin{cases}
 B(\rho,z)\exp\!\left[1-
 \dfrac{1}{1-D^2/R_s^2}\right], & D<R_s,\\[6pt]
 0, & D\geq R_s.
 \end{cases}
\]
The source vanishes smoothly at the boundary of
the torus. Its relation to the covariant source
harmonic is
$s_{\rm ext}(\rho,z)=-W(\rho,z)\mathcal J_m(\rho,z)$.

To study resonant absorption, we set the driving
frequency equal to the oscillation frequency of
the corresponding QNM, $\omega=\omega_R$. Since
the scalar field is concentrated near the stable
light ring, we first center the toroidal source
on this orbit to obtain a large spatial overlap
with the mode. For opposite spins, the stable
light ring lies away from the equatorial plane.
Reversing $m$ reflects the orbit across this
plane, and we move the source accordingly
(Table~\ref{tab:power}).

\begin{table}[htbp]\centering\small
\caption{Channel-resolved power fractions at resonance
($\omega=\omega_R$) for a source centered at the
optical minimum of the counterrotating binary at
$d/M=0.50$. For $\chi=0.12$ and $m=\pm24$, the
source centers are
$(\rho_{\rm src},z_{\rm src})=(0.40717,\pm0.06212)M$.}
\label{tab:power}
\begin{tabular}{@{}rcrrr@{}}\toprule
$m$ & $\chi$ & Lower & Upper & Outgoing\\\midrule
$+24$ &0 & .333338 & .333338 & .333324\\
$+24$ &.06 & .005678 & .908168 & .086154\\
$+24$ &.12 & .000052 & .984284 & .015665\\
$-24$ &.12 & .984284 & .000052 & .015665\\
$+36$ &.06 & .000357 & .976804 & .022839\\
$+36$ &.12 & $2.18\times10^{-7}$ & .998727 & .001273\\\bottomrule
\end{tabular}
\end{table}

For $|m|=24$ and $\chi=0.12$, the black hole closer
to the stable light ring absorbs $98.4284\%$ of the
total power (Table~\ref{tab:power}). However, this
black hole is also closer to the center of the
source. It is therefore useful to examine whether
the absorption asymmetry persists when the source
is placed equidistant from the two black holes.

To isolate the effect of wave circulation, we now
center the toroidal source on the equatorial plane
at $(\rho_{\rm src},z_{\rm src})=(0.40717,0)M$.
We keep both the spatial distribution of the source
and its driving frequency, $M\omega=6.266739$,
fixed. For $m=+24$, the upper black hole absorbs
$98.3639\%$ of the total power. Reversing the
direction of the phase pattern to $m=-24$ directs
the same fraction of power into the lower black
hole. Thus, reversing the wave's circulation alone
is sufficient to switch the dominant absorber,
even when the source is symmetrically placed
between the two black holes. The absorption asymmetry also persists under small
changes in the source position and driving frequency. Note that  The source need not rotate physically,  
  the rotating phase pattern can be generated by
stationary emitters oscillating with appropriate
relative phases. 

\begin{figure}[htbp]
\centering
\includegraphics[width=.97\linewidth]{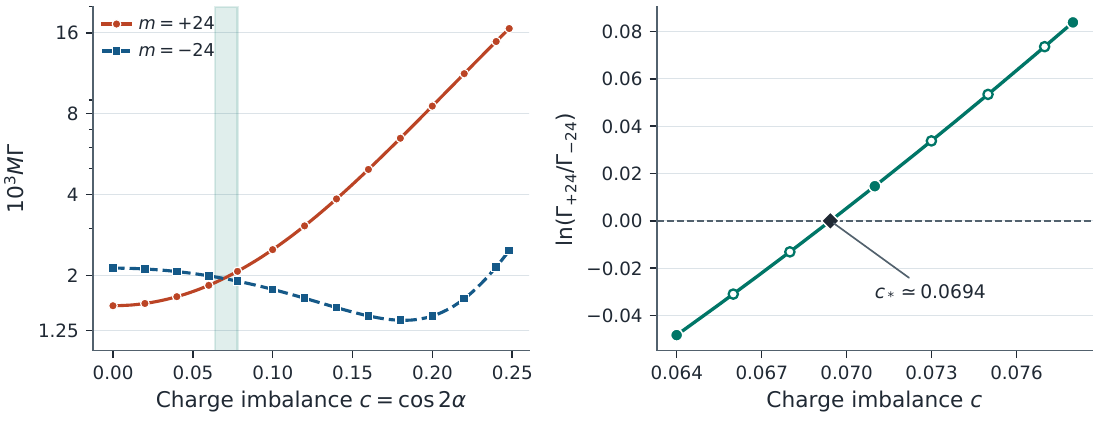}%
\caption{Damping rates of the parallel pair in
Table~\ref{tab:charge} as $c=\cos 2\alpha$ varies. The right
panel enlarges the shaded interval. The filled circles determine
a quadratic in $c^2$ for the logarithm of the width ratio.
Open circles test the fit. The diamond marks the wave solution
at the predicted crossing.}
\label{fig:charge_ring}
\end{figure}

\Needspace{4\baselineskip}
\subhead{Charge ratio and lifetime reversal}
We next vary the charge ratio at fixed masses and spins.
Exchanging electric and magnetic charges sends $\alpha$ to
$\pi/2-\alpha$, reverses the sign of $\cos 2\alpha$ and gives
\begin{equation}
 W^2(\rho,z,\alpha)-W^2(\rho,z,\pi/2-\alpha)
 =8\cot(2\alpha)\sum_i\frac{J_i(z-z_i)}{[\rho^2+(z-z_i)^2]^{3/2}} .
 \label{eq:charge}
\end{equation}
For equal masses and identical spins the right-hand side
is odd in $z$, so reflection preserves the spectrum under
charge exchange [Eq.~\eqref{eq:complement}]. As $|\cos 2\alpha|$
increases, the lifetimes exchange order (Table~\ref{tab:charge}
and Fig.~\ref{fig:charge_ring}). We find
\begin{equation}
 \Gamma_{+24}=\Gamma_{-24}\quad\text{at}\quad
 |\cos 2\alpha|\simeq0.0694 .
 \label{eq:cstar}
\end{equation}
The oscillation frequencies remain distinct, near $6.45/M$
and $6.16/M$. For opposite spins, both circulations shift together.
At $\alpha=\pi/4$ the slopes of $M\omega_R$ and $M\Gamma$
with respect to $\cos 2\alpha$ are $-0.00851$ and
$-3.77\times10^{-4}$ for either sign of $m$. Both slopes
vanish for parallel spins.

\begin{table}[htbp]\centering\small
\caption{Localized massless QNMs of equal-mass binaries with $d/M=0.50$ and $|\chi_i|=0.12$. Widths denote $10^3M\Gamma$. The last two angles exchange electric and magnetic charges.}\label{tab:charge}
\begin{tabular}{@{}lrrrrrr@{}}\toprule
&\multicolumn{2}{c}{Parallel, $m=+24$}&\multicolumn{2}{c}{Parallel, $m=-24$}&\multicolumn{2}{c}{Opposite, $|m|=24$}\\
$\alpha$ (rad)&$M\omega_R$&Width&$M\omega_R$&Width&$M\omega_R$&Width\\\midrule
$\pi/4$&6.4282&1.54&6.1384&2.13&6.2667&9.99\\
.730&6.4944&2.77&6.2013&1.71&6.3309&8.34\\
.690&6.6242&7.40&6.3248&1.37&6.4579&6.12\\
.660&6.7670&16.60&6.4597&2.48&6.5972&6.73\\
$\pi/2-.660$&6.7670&16.60&6.4597&2.48&6.6021&6.92\\\bottomrule
\end{tabular}
\end{table}

\Needspace{4\baselineskip}
\subhead{Light rings and localized QNMs in unequal-mass binaries}
\leavevmode\phantomsection\label{sec:uptrap}%
We now examine how a difference in mass affects the
stability of a light ring and the distribution of scalar
current between the two horizons. We return to equal
electric and magnetic charges and increase the mass
fraction $x=M_1/M$ from $1/2$ at fixed total mass $M$.

We consider parallel spins and hold $\chi_2$ fixed.
Recall that in family A the black holes have equal dimensionless spins,
so the heavier hole carries more angular momentum.
In family B the holes have equal angular momenta
[Eq.~\eqref{eq:AB}]. The two families coincide at
$x=1/2$~\cite{kag,moreira}.

\begin{figure}[htbp]
\centering
\includegraphics[width=.97\linewidth]{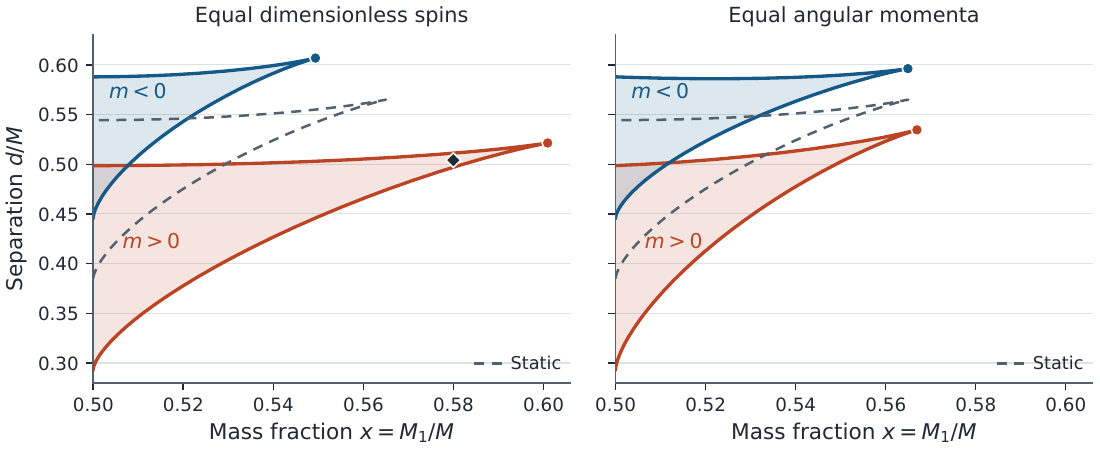}%
\caption{Stable light rings in families A (left)
and B (right) at $\chi_2=0.4$. Shading shows the allowed
separations for positive (red) and negative (blue)
circulation. Dots mark where the intervals close.
Dashed curves give the static MP limits. At the diamond
($x=0.58$, $d/M=0.50406$), only the positive-circulation
orbit in A remains stable.}
\label{fig:unequal_optics}
\end{figure}

For each direction of circulation, a stable light ring
exists over a range of separations
$d_{\min}(x)<d<d_{\max}(x)$. As the mass difference
grows, the orbit moves towards the heavier hole and
this range narrows (Fig.~\ref{fig:unequal_optics}).
At a critical mass fraction $x_c$, the two limits meet
at $d/M=D_c$. Beyond $x_c$, no separation supports
a stable light ring for that direction of circulation.

The lower limit rises sharply as the masses become unequal.
To see why, consider a small vertical displacement of the
orbit in the equal-mass binary. At $d=d_{\min}(1/2)$, the
linear restoring force vanishes. Reflection symmetry
allows only odd powers of the displacement, so the leading
term is cubic. Even a small mass difference can then
shift the orbit appreciably.

As $x$ approaches $x_c$, the local maximum of $b_\pm$
merges with two saddle points. Expanding about the
equal-mass and critical configurations, respectively,
we find
\begin{align}
 \frac{d_{\min}(x)-d_{\min}(1/2)}{M}
 &\simeq K(x-1/2)^{2/3}
 &&(x\to1/2),\label{eq:ufoldlaw}\\
 \frac{d_{\max}(x)-d_{\min}(x)}{M}
 &\simeq K_c(x_c-x)^{3/2}
 &&(x\to x_c).\label{eq:ucusp}
\end{align}
The first relation gives the shift of the lower limit.
The second gives the width of the remaining stability
interval. Near equal masses, the upper limit changes
more gradually. In A, $d_{\max}$ has zero slope at
$x=1/2$. In B, it initially increases for positive
circulation and decreases for negative circulation.

\begin{table}[htbp]\centering\small
\caption{Separation intervals for stable light rings in the
static binary and in families A and B at $\chi_2=0.4$.
The first two numerical columns give the limits at equal
masses. The interval closes at $(x,d/M)=(x_c,D_c)$.
Equations~\eqref{eq:ufoldlaw} and~\eqref{eq:ucusp} define
$K$ and $K_c$.}\label{tab:ufold}
\setlength{\tabcolsep}{6pt}
\begin{tabular}{@{}lrrrrrr@{}}\toprule
Family and sign & $d_{\min}(1/2)/M$ & $d_{\max}(1/2)/M$
& $K$ & $x_c$ & $D_c$ & $K_c$\\\midrule
Static & .38490 & .54433 & 1.244 & .56504 & .56504 & 6.386\\
A, $+$ & .29344 & .49860 & 1.124 & .60095 & .52139 & 4.559\\
A, $-$ & .44602 & .58796 & 1.373 & .54937 & .60685 & 8.293\\
B, $+$ & .29344 & .49860 & 1.549 & .56695 & .53463 & 7.415\\
B, $-$ & .44602 & .58796 & 1.120 & .56494 & .59625 & 5.786\\
\bottomrule
\end{tabular}
\end{table}

In the static limit we recover the critical mass fraction
$x_c=D_c=3\sqrt3/(4+3\sqrt3)$~\cite{DS}. At this point
the light ring lies at
$(\rho,z-(z_1+z_2)/2)/d=(2\sqrt2/3,-1/6)$.
The effect of spin on $x_c$ depends on how the holes
share the angular momentum. In A, the stable light ring
survives a larger mass difference for positive circulation
than for negative circulation. In B, the two directions
have nearly the same critical mass fraction
(Table~\ref{tab:ufold}). This difference between the
families is already apparent at zero spin, where the
slope of $x_c$ with respect to $\operatorname{sgn}(m)\chi_2$
is much larger in A than in B.

A stable light ring alone does not guarantee a long-lived
QNM at finite $|m|$. A scalar wave extends over a region
around the orbit. To account for this finite extent, we
expand $b_\pm$ to quadratic order about its maximum.
The local wave equation then describes two independent
harmonic oscillators in the $(\rho,z)$ plane. Let $n_i$
denote their excitation numbers and $\partial_i$ the
derivatives along the two orthonormal principal directions
at the maximum. For large $|m|$, we obtain
\begin{equation}
 M\omega_R\simeq \left.
 \frac{M}{b_\pm(\rho,z)}
 \left[|m|+\frac{1}{2}\sum_{i=1}^2(2n_i+1)
 \sqrt{-\frac{\rho}{W(\rho,z)}\,\partial_i^2 b_\pm(\rho,z)}
 \right]
 \right|_{\text{light ring}} .
 \label{eq:uosc}
\end{equation}
The first term gives the geometrical optics estimate
$\omega_R\simeq |m|\,|\Omega_\pm|$. The second raises the
frequency even for the lowest mode, $n_1=n_2=0$. Including
this correction brings the estimate for the static binary
closer to the numerical QNM frequency.

Each saddle sets a bound for propagation across the
corresponding barrier. At the diamond in
Fig.~\ref{fig:unequal_optics}, the correction for $m=+24$
raises $\omega_R/|m|$ above the frequency of the nearest
saddle. The wave can therefore cross that barrier without
tunnelling even though the light ring remains stable.

Even a small mass difference can strongly affect how the
two horizons share the scalar current.
For all four modes in Table~\ref{tab:ulocal},
Eq.~\eqref{eq:uosc} closely reproduces the numerical
frequencies. In each case, $\omega_R/|m|$ lies above
the saddle frequency towards the heavier hole and below
it towards the lighter one. The wave can reach the
heavier hole directly but must tunnel to reach the
lighter one. For both directions of circulation, the
heavier hole receives almost all of the combined
horizon current.

\begin{table}[htbp]\centering\small
\caption{Localized massless scalar QNMs at $x=0.52$,
$d/M=0.50$ and $\chi_2=0.12$. The heavier hole has
$\chi_1=0.12$ in A and $0.10225$ in B. The oscillator
estimate from Eq.~\eqref{eq:uosc} is compared with the
frequency obtained from the QNM pole. The last column
gives the heavier hole's share of the combined inward
current measured on spheres of radius $0.225M$.
It excludes radiation to infinity.}\label{tab:ulocal}
\setlength{\tabcolsep}{11pt}
\begin{tabular}{@{}lrrrrr@{}}\toprule
Family & $m$ & Oscillator $M\omega_R$ & Pole $M\omega_R$
& $10^3M\Gamma$ & $F_1/(F_1+F_2)$\\\midrule
A & $+24$ & 6.42736 & 6.42113 & 2.678 & .99986\\
B & $+24$ & 6.41363 & 6.40737 & 3.320 & .99994\\
A & $-24$ & 6.11963 & 6.12736 & 13.02 & .99944\\
B & $-24$ & 6.13939 & 6.14009 & 10.80 & .99897\\
\bottomrule
\end{tabular}
\end{table}

\Needspace{4\baselineskip}
\subhead{Broad resonances of a binary}
At $d/M=2$ we follow broad QNMs that extend across the binary.
For $m=0$ the term $2m\omega T(\rho,z)$ vanishes. Even this
axisymmetric mode distinguishes parallel from opposite spins
through the cross terms in
\[
 B(\rho,z)=\left(1+\sum_i\frac{M_i}{r_i(\rho,z)}\right)^4
 -4\left(\sum_i\frac{J_i(z-z_i)}{r_i(\rho,z)^3}\right)^2
 -4\rho^2\left(\sum_i\frac{J_i}{r_i(\rho,z)^3}\right)^2 .
\]
For the massless mode in Table~\ref{tab:mono},
$M(\omega_{\parallel}-\omega_{\rm opp})\simeq(1.98-1.45\ii)\times10^{-5}$.
Raising $M\mu$ to $0.08$ reduces the tabulated damping rates
by $2.8$--$3.5\%$.

\begin{table}[htbp]\centering\small
\caption{Axisymmetric frequencies found by starting the search at $M\omega=0.17-0.082\ii$. The binaries have $d/M=2$ and $|\chi_i|=0.4$ for nonzero spins. The static pair has equal masses. We take $\alpha=\pi/4$ unless specified. See Table~\ref{tab:geo} for the triple and chain.}\label{tab:mono}
\setlength{\tabcolsep}{8pt}
\begin{tabular}{@{}lcc@{}}\toprule
System & $M\mu=0$ & $M\mu=0.08$\\\midrule
Static & $.167666-.101513\ii$ & $.168562-.098046\ii$\\
Parallel & $.168498-.100462\ii$ & $.169395-.097038\ii$\\
Opposite & $.168478-.100447\ii$ & $.169375-.097022\ii$\\
One spin & $.168081-.100987\ii$ & $.168978-.097541\ii$\\
Unequal, opposite & $.162610-.099013\ii$ & $.163792-.095674\ii$\\
Parallel, $\alpha=.60$ & $.181046-.112076\ii$ & $.181669-.108880\ii$\\
Balanced triple & $.181921-.094003\ii$ & $.182508-.090836\ii$\\
Alternating chain & $.189182-.111002\ii$ & $.189335-.107449\ii$\\\bottomrule
\end{tabular}
\end{table}

For $|m|=1$ the linear coupling to $T(\rho,z)$ returns.
For the equal-mass parallel pair at $d/M=2$ and $\chi=0.4$,
the oscillation frequencies differ by less than $1\%$, yet
the $m=+1$ mode decays $1.47$ times as fast as the $m=-1$
mode (Table~\ref{tab:low}). For opposite spins of equal
magnitude, reflection enforces equal frequencies and lifetimes
at $x=0.50$. Both split at $x=0.65$.

\begin{table}[htbp]\centering\small
\caption{Selected broad massless QNMs with $|m|=1$. Each row compares the two circulations on the same geometry. The first four rows use $|\chi_i|=0.4$.}\label{tab:low}
\setlength{\tabcolsep}{9pt}
\begin{tabular}{@{}lcc@{}}\toprule
System & $M\omega_{+1}$ & $M\omega_{-1}$\\\midrule
Parallel, $d/M=1$ & $.4826-.0819\ii$ & $.4291-.0680\ii$\\
Parallel, $d/M=2$ & $.4868-.2423\ii$ & $.4826-.1643\ii$\\
Opposite, $d/M=2$ & $.5102-.1944\ii$ & $.5102-.1944\ii$\\
Unequal, opposite, $d/M=2$ & $.5313-.1355\ii$ & $.4543-.1156\ii$\\
Balanced triple & $.51602-.22445\ii$ & $.48082-.21102\ii$\\
Alternating chain & $.4587-.2601\ii$ & $.4587-.2601\ii$\\\bottomrule
\end{tabular}
\end{table}

\Needspace{4\baselineskip}
\subhead{How the mass ratio and spins affect broad QNMs}
\leavevmode\phantomsection\label{sec:uring}%
We first examine whether an axisymmetric QNM can
distinguish binaries with the same total angular momentum.
At $x=0.65$ and $d/M=2$, we consider configurations A,
B and C of Table~\ref{tab:geo}. In each case we multiply
both spins by a common factor $\lambda$. Increasing
$\lambda$ from zero to unity takes us from the static
binary to the configuration listed in the table.

For $m=0$, the term $2m\omega T$ in Eq.~\eqref{eq:wave}
vanishes. Rotation still affects the massless scalar
through the quadratic spin terms in $B(\rho,z)$.
For small spins, the complex frequency therefore satisfies
\[
 \omega(\lambda)=\omega(0)+c_2\lambda^2+O(\lambda^4).
\]
The static mode and the quadratic terms in $B$ determine
$c_2$.

At $\lambda=1$, B and C have the same $J_{\rm tot}$.
The holes share it equally in B, whereas the heavier
hole carries a larger share in C. For the massless mode,
the shift in $\omega_R$ from its static value is about
$39\%$ larger in B than in C (Table~\ref{tab:ucurve}).
Thus even a wave with no azimuthal circulation is
sensitive to how the two holes share the angular momentum.

\begin{table}[htbp]\centering\small
\caption{Axisymmetric QNMs for a binary with masses
$(0.65,0.35)M$ at $d/M=2$. The coefficient $c_2$ gives
the leading change in the massless QNM frequency as
the spins increase from zero. The last two columns give
independently computed frequencies for the two scalar
masses. For A, B and C we use $\lambda=1$.}\label{tab:ucurve}
\setlength{\tabcolsep}{13pt}
\begin{tabular}{@{}lccc@{}}\toprule
System & $10^3 M c_2$ & $M\omega$ at $M\mu=0$ & $M\omega$ at $M\mu=0.08$\\\midrule
Static & --- & $.161873-.100179\ii$ & $.163048-.096787\ii$\\
A & $.754+1.067\ii$ & $.162623-.099024\ii$ & $.163805-.095686\ii$\\
B & $.207+.211\ii$ & $.162085-.099958\ii$ & $.163264-.096574\ii$\\
C & $.152+.216\ii$ & $.162025-.099960\ii$ & $.163201-.096578\ii$\\\bottomrule
\end{tabular}
\end{table}

We next follow the massless modes with $m=\pm1$ as we
vary the mass ratio. In the static equal-mass binary,
both directions of circulation have the same complex
frequency. Starting from the even mode $E_1$, we first
increase both spins to $0.4$ while keeping the masses
equal. We then increase $x$ from $0.50$ to $0.80$ along
A or B, keeping $\chi_2=0.4$. We call this the
\emph{spin-first} path. At $x=0.65$ we also follow the
modes from B to C at fixed masses and $J_{\rm tot}$
(Table~\ref{tab:uring}).

The two families coincide at equal masses but respond
differently to a small mass imbalance. In A, exchanging
the holes sends $x$ to $1-x$ and leaves both spins
unchanged. The complex frequency is therefore symmetric
about $x=1/2$, so its first derivative vanishes there.

In B, keeping $J_1=J_2$ as $x$ increases requires us to
reduce the heavier hole's dimensionless spin. From
Eq.~\eqref{eq:AB}, $\dd\chi_1/\dd x=-8\chi_2$ as $x$
approaches $1/2$ from above. Let $\omega_m^{\rm eq}(\chi)$
denote the equal-mass frequency for a common spin
$\chi_1=\chi_2=\chi$. By symmetry, varying either spin
alone gives half the frequency response to varying both
together. Combining these results gives
\begin{equation}
 \left.\frac{\dd\omega_m^{\rm A}(x)}{\dd x}\right|_{x=1/2}=0,\qquad
 \left.\frac{\dd\omega_m^{\rm B}(x)}{\dd x}\right|_{x=1/2^+}
 =-4\chi_2\left.\frac{\dd\omega_m^{\rm eq}(\chi)}{\dd\chi}\right|_{\chi=\chi_2}.
 \label{eq:utan}
\end{equation}
In B, the initial changes in both the oscillation
frequency and the damping rate arise entirely from the
change in $\chi_1$.

\begin{figure}[htbp]
\centering
\includegraphics[width=.99\linewidth]{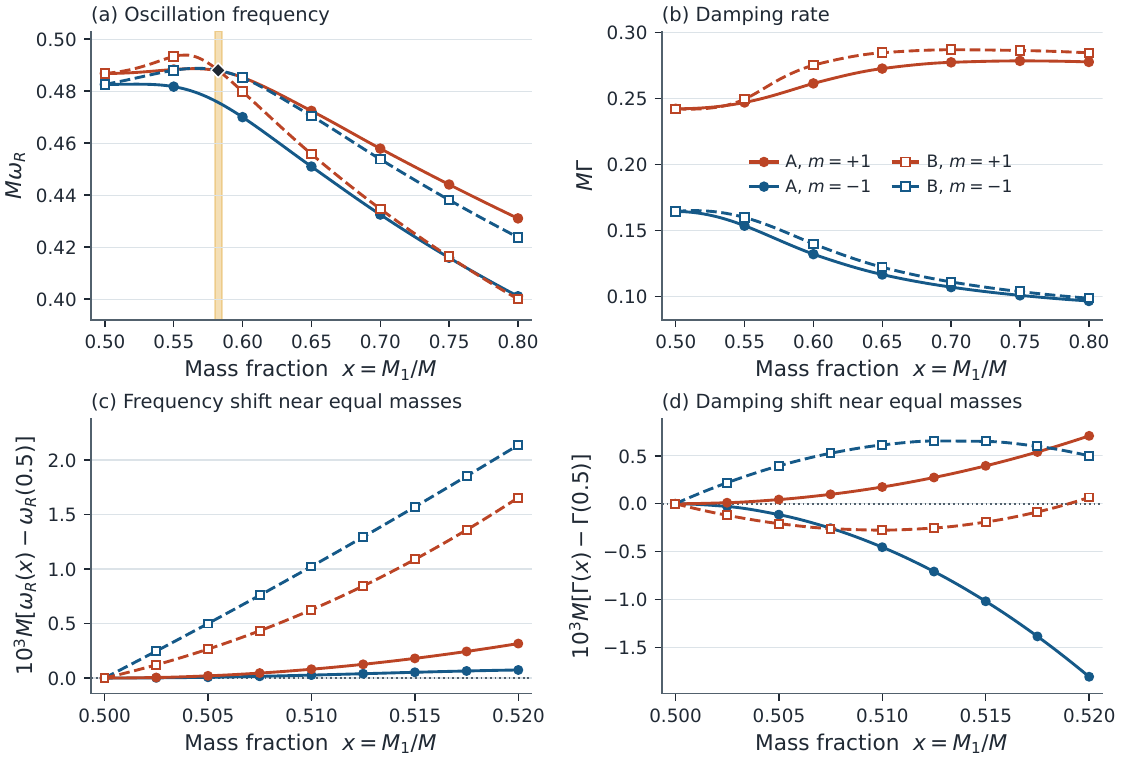}%
\caption{Broad massless QNMs at $d/M=2$
along the spin-first path. Solid curves show A
($\chi_1=\chi_2=0.4$) and dashed curves show B
($J_1=J_2$, $\chi_2=0.4$). We compute each curve at
30 values of $x$. The lower panels show the
changes from the equal-mass values, multiplied by $10^3$,
with all computed points in the enlarged interval.
The cubic curves use the initial slopes from
Eq.~\eqref{eq:utan}. The shaded band brackets the
frequency crossing in B. The diamond marks the
independently computed crossing.}
\label{fig:unequal_ring}
\end{figure}

The lower panels of Fig.~\ref{fig:unequal_ring} show
how the two modes respond near equal masses. In B,
both oscillation frequencies initially rise with $x$,
but the damping rates change in opposite directions.
The damping rate $\Gamma_+$ first falls and then rises,
while $\Gamma_-$ first rises and then falls.
Both turning points persist as we increase the
numerical resolution.

\begin{table}[htbp]\centering\small
\caption{Broad massless QNMs with $|m|=1$ at $d/M=2$.
We follow the even mode $E_1$ of the static equal-mass
binary, $M\omega\simeq0.5094-0.2031\ii$, along the
spin-first path. The first row gives the parallel pair
in Table~\ref{tab:low} at $d/M=2$. We reach C from B
at fixed $x=0.65$ and $J_{\rm tot}$.}\label{tab:uring}
\setlength{\tabcolsep}{11pt}
\begin{tabular}{@{}lrrrc@{}}\toprule
System & $x$ & $M\omega_{+1}$ & $M\omega_{-1}$ & $\Gamma_+/\Gamma_-$\\\midrule
A and B & .50 & $.48682-.24228\ii$ & $.48263-.16432\ii$ & 1.47\\
A & .65 & $.47243-.27280\ii$ & $.45101-.11647\ii$ & 2.34\\
B & .65 & $.45583-.28483\ii$ & $.47048-.12204\ii$ & 2.33\\
C & .65 & $.46025-.28133\ii$ & $.46667-.12026\ii$ & 2.34\\
A & .80 & $.4311-.2778\ii$ & $.4011-.0964\ii$ & 2.88\\
B & .80 & $.4000-.2848\ii$ & $.4238-.0985\ii$ & 2.89\\\bottomrule
\end{tabular}
\end{table}

At equal masses the $m=+1$ mode oscillates faster than
the $m=-1$ mode. In A, the frequency splitting
$\Delta_R=M(\omega_{R,+}-\omega_{R,-})$ remains positive
throughout the sampled sequence. In B, the two frequencies
cross as $x$ increases, and the $m=-1$ mode then oscillates
faster (Fig.~\ref{fig:unequal_ring}).

In B, the two angular momenta are equal at each $x$,
but their common value varies with $x$. Holding both
$J_i$ fixed moves the crossing closer to equal masses.
In both scans the $m=+1$ mode decays faster at the
crossing.

\Needspace{4\baselineskip}
\subhead{Mode exchange and exceptional points}
\leavevmode\phantomsection\label{sec:transport}%
At the crossing in Fig.~\ref{fig:unequal_ring}(a),
the two QNMs oscillate at the same frequency. Panel~(b)
shows that they still decay at different rates.
The modes circulate in opposite directions, and axial
symmetry prevents them from mixing.

Two QNMs with the same $m$ can merge as we vary the
masses and spins. At a \emph{second-order exceptional
point}, their oscillation frequencies and damping rates
coincide, and only one independent spatial profile
remains~\cite{KerrEP,KerrCascade}. If we follow the
two modes around a small loop enclosing this point,
they exchange places. A second circuit brings each
mode back to its starting point.

\begin{figure}[htbp]
\centering
\includegraphics[width=.90\linewidth]{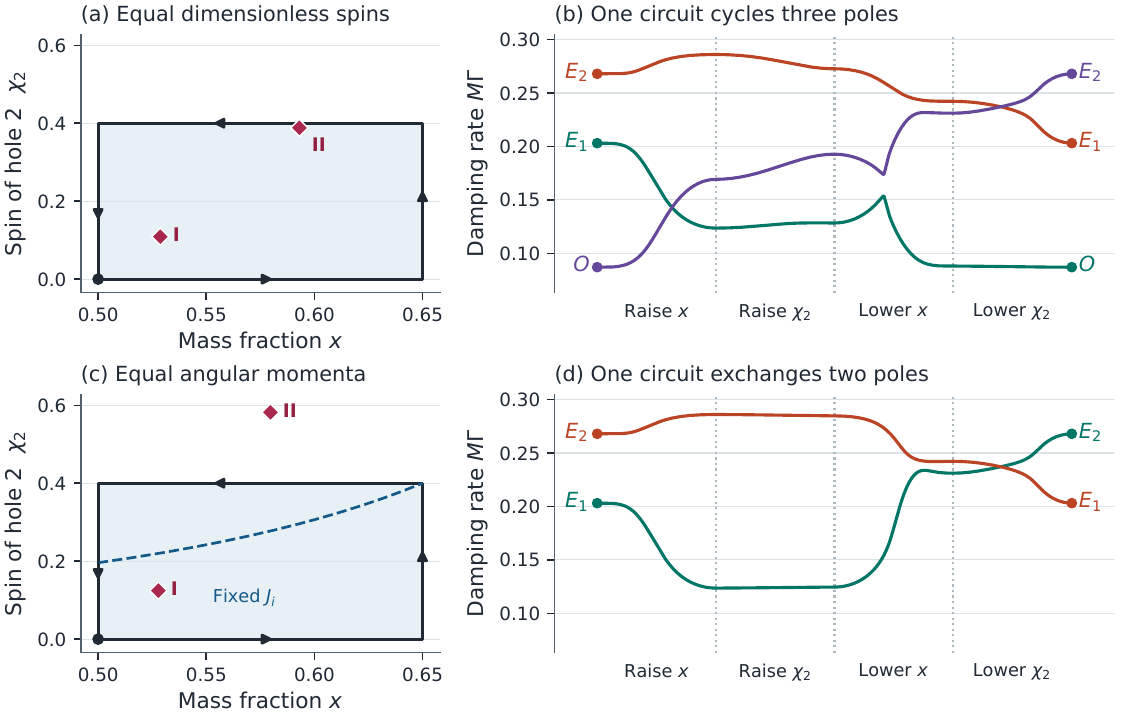}%
\caption{Mode exchange for massless
scalar QNMs with $m=+1$ at $d/M=2$. The left panels
show the paths in A (equal $\chi_i$) and B (equal
$J_i$). Arrows trace the route from $(x,\chi_2)=(0.50,0)$
to $(0.65,0.4)$ and back. Diamonds mark candidate
exceptional points. We label the modes along the
mass-first path. Point~I involves $E_1$ and $E_2$,
and point~II involves $E_1$ and $O$. The right panels
show the damping rates along the solid loops. The
dashed return path in (c) holds both $J_i$ fixed
until $(0.50,0.196)$.}
\label{fig:pole_paths}
\end{figure}

Figure~\ref{fig:pole_paths} shows how we look for
this exchange. We start with a static equal-mass
binary. The modes $E_1$ and $E_2$ are even under
reflection across $z=0$, while $O$ is odd. Once the
masses differ, these labels tell us which mode we
started from.

We first change the masses and then turn on the spins
along A or B [Eq.~\eqref{eq:AB}]. We call this the
\emph{mass-first} path. We then return to the static
binary along the \emph{spin-first} path described above.
Each curve in panels~(b) and~(d) follows the damping
rate of one mode. The labels at the two ends show
which mode we recover after completing the loop.

Consider first family B. The loop in
Fig.~\ref{fig:pole_paths}(c) encloses only point~I
(B-I). In panel~(d), the curve that starts at $E_1$
ends at $E_2$, and the one that starts at $E_2$ ends
at $E_1$. Taking the dashed return path gives the
same exchange.

In family A, the loop encloses both A-I and A-II.
The two pairwise exchanges now involve three modes.
Following the curves in panel~(b) gives the cycle
$E_1\to O\to E_2\to E_1$.

\begin{figure}[htbp]
\centering
\includegraphics[width=.92\linewidth]{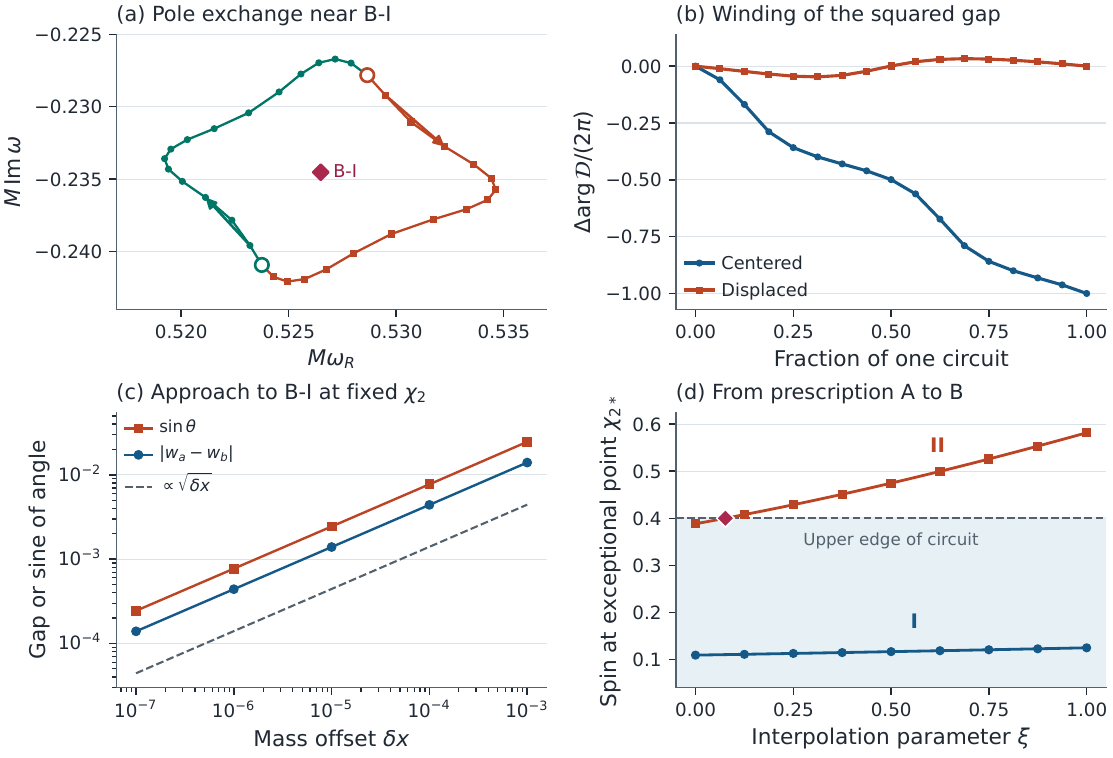}%
\caption{Evidence for mode exchange.
(a) The two QNMs exchange places after one circuit
around the candidate exceptional point B-I.
We denote their dimensionless complex frequencies
by $w_a=M\omega_a$ and $w_b=M\omega_b$.
(b) Their squared difference $\mathcal D=(w_a-w_b)^2$
winds once around zero. This winding disappears when
we shift the circuit to exclude B-I.
(c) As we approach B-I, the two frequencies and
spatial profiles become identical up to an overall
phase of the profiles. At fixed $\chi_2=\chi_{2*}$,
both the frequency gap $|w_a-w_b|$ and the profile
difference $\sin\theta$ decrease as $\sqrt{\delta x}$,
where $\delta x=x-x_*>0$. Here
$\cos\theta=|\bm u_a^\dagger\bm u_b|$ for normalized
profiles on the same grid.
(d) As we move from A ($\xi=0$) to B ($\xi=1$),
point~I remains inside the circuit, while point~II
crosses its upper edge (dashed line). We vary the
spins according to
$\chi_1=(1-\xi)\chi_2+\xi[(1-x)/x]^2\chi_2$.}
\label{fig:pole_tests}
\end{figure}

\FloatBarrier
Figure~\ref{fig:pole_tests} shows two checks near B-I.
First, shifting the loop so that B-I lies outside it
removes the exchange. Each mode then returns to itself.
Second, as we approach B-I, the two complex frequencies
converge and the spatial profiles become proportional.
Together these results support the identification of
B-I as a second-order exceptional point.

Figure~\ref{fig:pole_tests}(d) explains why three
modes participate in A and only two in B. As we
change the spin prescription from A to B, point~II
moves outside the loop while point~I stays inside.

The final binary has a unique spectrum. The path
determines how we connect its modes to those of the
static binary. In B, for example, we can follow $E_1$
along either path to the rotating binary. We reach
different modes for $m=+1$ and the same mode for $m=-1$.

\Needspace{4\baselineskip}
\subhead{Driven absorption in unequal binaries}
\leavevmode\phantomsection\label{sec:broadpower}%
As we have seen, the order in which we vary the masses
and spins can affect which QNMs we pair. We can determine
how much power each black hole absorbs without making
this choice. We drive the binary with a periodic source
and measure the power entering each horizon once the
field reaches a steady state.

In the equal-mass counterrotating binary, reversing
the wave's circulation switched the dominant absorber
(Table~\ref{tab:power}). We now consider parallel spins
and examine how absorption depends on the way the two
black holes share the angular momentum.

We use the same driving frequency for all configurations.
The toroidal source is centered on a circle of radius
$\rho=M$ in the plane $z=(z_1+z_2)/2$, midway between
the two holes. We choose the profile
\[
 s_{\rm ext}(\rho,z)=B(\rho,z)
 \left[\max\left(0,1-
 \frac{(\rho-M)^2+[z-(z_1+z_2)/2]^2}{(0.55M)^2}
 \right)\right]^6.
\]
The source vanishes outside the torus. Its spatial
weight $B(\rho,z)$ depends on the binary geometry.

\begin{table}[htbp]\centering\small
\caption{Channel-resolved power fractions for a massless
scalar field at $M\omega=0.48$ and $d/M=2$. We give
each power as a percentage of the sum over all channels.
Site~1 is the lower hole and site~2 the upper one.
For unequal masses, site~1 is the heavier hole.
The sum agrees with an independent calculation of
the power supplied by the source.}
\label{tab:udrive}
\setlength{\tabcolsep}{12pt}
\begin{tabular}{@{}lrrrrr@{}}\toprule
System & $x$ & $m$ & Site 1 & Site 2 & Infinity\\\midrule
A and B & .50 & $+1$ & .5302 & .5302 & 98.9395\\
A and B & .50 & $-1$ & 2.9564 & 2.9564 & 94.0872\\
A & .65 & $+1$ & 5.3608 & .0180 & 94.6213\\
A & .65 & $-1$ &17.2536 & .1218 & 82.6246\\
B & .65 & $+1$ & 9.9231 & .0161 & 90.0608\\
B & .65 & $-1$ &13.2644 & .1306 & 86.6051\\
C & .65 & $+1$ & 8.8239 & .0380 & 91.1380\\
C & .65 & $-1$ &14.3054 & .0848 & 85.6098\\\bottomrule
\end{tabular}
\end{table}

Most of the supplied power escapes to infinity
(Table~\ref{tab:udrive}). For equal masses, reflection
symmetry ensures that the two holes absorb equal shares
for either direction of circulation. For the unequal
masses considered here, the heavier hole absorbs almost
all the power that reaches the horizons, even when we
reverse the circulation.

Going from A to B reduces only the heavier hole's spin
(Table~\ref{tab:geo}). The fraction of the supplied power
absorbed by the two holes together increases for $m=+1$
and decreases for $m=-1$. The two directions respond
differently because the frame-dragging term
$2m\omega T(\rho,z)$ in Eq.~\eqref{eq:wave} changes sign
when we reverse $m$. For equal electric and magnetic
charges, this is the only term linear in the spins.

In B and C the masses, separation and total angular
momentum are the same. The two holes share $J_{\rm tot}$
equally in B, whereas the heavier hole carries a larger
share in C. The leading frame dragging far from the
binary is the same in both cases, but it differs near
each hole. The lighter hole receives only a small
fraction of the supplied power. When we redistribute
the angular momentum from B to C, this fraction
increases for $m=+1$ and decreases for $m=-1$.

\FloatBarrier
\Needspace{4\baselineskip}
\subhead{Frequency splitting at $J_{\rm tot}=0$}
\leavevmode\phantomsection\label{sec:triple}%
In the equal-mass counterrotating binary, reversing
the wave's circulation leaves both its frequency and
lifetime unchanged. To see whether zero total angular
momentum alone guarantees this result, we consider
the balanced triple of Fig.~\ref{fig:geometry}.

The two outer holes spin in the same direction.
The central hole spins in the opposite direction
and balances their combined angular momentum.
We increase all three spins together by varying
$\lambda$ from zero to unity,
\[
 (J_1,J_2,J_3)/M^2=\lambda(0.0216,-0.0432,0.0216).
\]
Both $\sum_i J_i$ and $\sum_i J_i z_i$ vanish for
every $\lambda$. This removes the first two terms
in the large-distance expansion of $T(\rho,z)$.
Frame dragging persists near the holes because each
spin contributes in proportion to $J_i/r_i^3$.

We follow two QNMs with $m=\pm1$ that are even under
reflection across $z=0$. At zero spin they have the
same complex frequency. For $m=+1$, Eq.~\eqref{eq:spin}
gives the initial change in frequency as we turn on
the spins,
\begin{equation}
 \begin{aligned}
 \left.\frac{\dd(M\omega)}{\dd\lambda}\right|_{\lambda=0}
 &=\underbrace{(0.005167-0.009617\ii)}_{\text{outer pair}}
 +\underbrace{(0.009828+0.007345\ii)}_{\text{center}}\\
 &\simeq0.014995-0.002272\ii .
 \end{aligned}
 \label{eq:triplering}
\end{equation}
The contribution of each spin depends on both the
amplitude and the phase of the wave. Despite their
opposite spins, the outer pair and the central hole
both raise $\omega_R$ for $m=+1$. Their contributions
to the damping rate partly cancel. Since
$\omega=\omega_R-\ii\Gamma$, the negative imaginary
part of the slope means that $\Gamma$ initially
increases.

\begin{figure}[htbp]
\centering
\includegraphics[width=.88\linewidth]{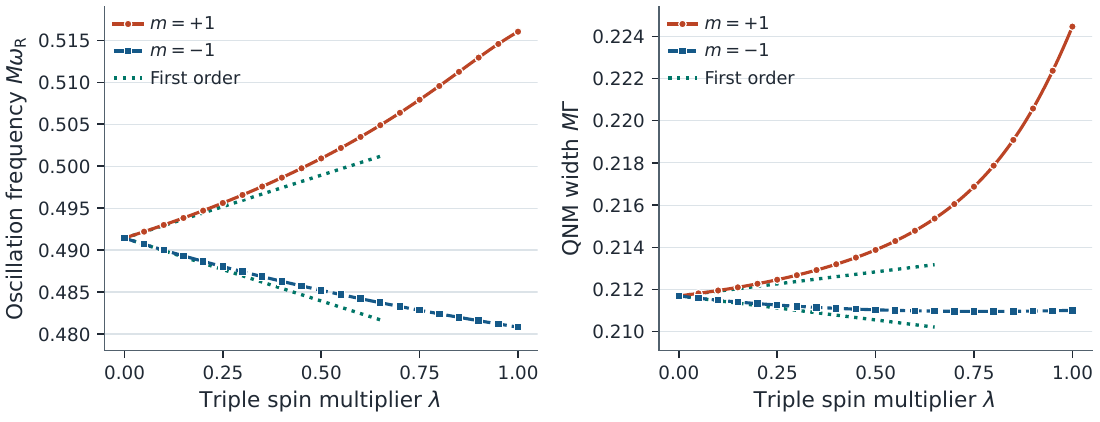}%
\caption{Even QNMs of the balanced triple black hole system
at $J_{\rm tot}=0$. The two modes start at
$M\omega\simeq0.49143-0.21170\ii$ for $\lambda=0$.
The left panel shows the oscillation frequencies
and the right panel the damping rates. The dotted
lines give the first-order predictions near zero spin.
The curves and dotted lines use degree-six polynomials.
We evaluate Eq.~\eqref{eq:triplering} at degree seven.}
\label{fig:triple}
\end{figure}

Reversing $m$ reverses the sign of the slope.
Thus, for $m=-1$, both $\omega_R$ and $\Gamma$
initially decrease. For every nonzero spin shown in
Fig.~\ref{fig:triple}, the $m=+1$ mode oscillates
faster and has a shorter lifetime than its $m=-1$
partner.

The alternating chain also has $J_{\rm tot}=0$.
Here, reflection across $z=0$ pairs each hole with
one of equal mass and opposite spin. It therefore
relates modes with opposite $m$ and guarantees equal
frequencies and lifetimes [Eq.~\eqref{eq:exchange}].
In the triple, reflection exchanges two holes with
identical spins and leaves the central hole in place.
It preserves $m$, so the two directions of circulation
can have different spectra.
\section{Quasibound states}\label{sec:cloud}

A quasibound state (QBS) of a massive scalar field forms a
cloud whose amplitude falls exponentially at large distances.
No current escapes to infinity. Thus, the lifetime measures the
combined absorption by the black holes, and the horizon
currents tell us how they share the loss. We first identify
the clouds and compare their frequencies and lifetimes.
We then derive the absorption rate at each horizon and test
how it depends on the masses, spins and charges.

\Needspace{4\baselineskip}
\subhead{Weak binding and frequency splitting}
At weak binding, $\omega_R=\mu-E_b$ with $E_b\ll\mu$.
Far from the holes, the total mass $M$ determines the leading
potential. The wave equation reduces to the Coulomb
problem~\cite{Detweiler,DolanKerr,Wong,Ikeda},
\begin{equation}
 \begin{gathered}
 \left[-\frac{1}{2\mu}\left(
 \frac{\partial^2}{\partial\rho^2}+\frac{1}{\rho}\frac{\partial}{\partial\rho}
 +\frac{\partial^2}{\partial z^2}-\frac{m^2}{\rho^2}\right)
 -\frac{M\mu}{\sqrt{\rho^2+z^2}}\right]u(\rho,z)=-E_b\,u(\rho,z),\\
 a_0=\frac{1}{M\mu^2},\qquad
 E_b\simeq\frac{\mu(M\mu)^2}{2n^2},\qquad n=n_r+\ell+1 .
 \end{gathered}
 \label{eq:hydro}
\end{equation}
Here $a_0=1/(M\mu^2)$ is the gravitational Bohr radius. We label clouds
by their hydrogenic limits as $M\mu\to0$. The principal
quantum number is $n$ and $n_r$ counts radial nodes. The
labels $s,p,d$ denote spherical harmonic degrees $\ell=0,1,2$.
Axial symmetry fixes $m$. Different $\ell$ can mix at fixed
$m$, subject to equatorial parity when reflection preserves $m$.

For $\ell\geq1$, the leading shift in $\omega_R$ that
changes sign with circulation is the hydrogenic expectation value
\begin{equation}
 \left\langle\frac{2mJ_{\rm tot}}{(\rho^2+z^2)^{3/2}}\right\rangle_{n\ell m}
 \simeq
 \frac{2mJ_{\rm tot}}{a_0^3 n^3\ell(\ell+\tfrac12)(\ell+1)} .
 \label{eq:farspin}
\end{equation}
Thus the frequency splitting mainly measures $J_{\rm tot}$.
When the separations approach $a_0$, the cloud can resolve
the individual masses~\cite{Ikeda}.

For a single dyon with equal charges, $M\mu=0.20$ and $\chi=0.6$,
we find a $2p$ splitting of $3.75\times10^{-6}$ in $M\omega_R$,
compared with $3.20\times10^{-6}$ from Eq.~\eqref{eq:farspin}.
Yet $\tau_+/\tau_-=46.6$ (Table~\ref{tab:onecloud}). The
barrier suppresses absorption for $m>0$. The horizon flux
remains inward for both signs of $m$, ruling out the rotational
superradiance possible in Kerr~\cite{Detweiler,DolanKerr}.

\begin{table}[htbp]\centering\small
\caption{Absorption by a single dyon at $M\mu=0.20$ for $m=\pm\ell$. The subscripts give the sign of $m$ and $\tau_+/\tau_-=\Gamma_-/\Gamma_+$.}\label{tab:onecloud}
\begin{tabular}{@{}lccrrr@{}}\toprule
Cloud & $\alpha$ & $\chi$ & $M\Gamma_+$ & $M\Gamma_-$ & $\tau_+/\tau_-$\\\midrule
$2p$ & $\pi/4$ & 0 & $7.10\times10^{-10}$ & $7.10\times10^{-10}$ & 1\\
$2p$ & $\pi/4$ & .60 & $5.07\times10^{-11}$ & $2.36\times10^{-9}$ & 46.6\\
$2p$ & $\pi/4$ & .80 & $4.63\times10^{-12}$ & $3.15\times10^{-9}$ & 681\\
$3p$ & $\pi/4$ & .80 & $1.72\times10^{-12}$ & $1.16\times10^{-9}$ & 675\\
$3d$ & $\pi/4$ & .80 & $8.05\times10^{-23}$ & $1.78\times10^{-16}$ & $2.21\times10^6$\\
$2p$ & .60 & .60 & $4.97\times10^{-12}$ & $1.33\times10^{-9}$ & 268\\\bottomrule
\end{tabular}
\end{table}

\Needspace{4\baselineskip}
\subhead{Cloud levels in a binary}
In the equal-mass parallel binary of Table~\ref{tab:shells},
$a_0=25M$ at $M\mu=0.20$. All fourteen states with $n\leq3$
have definite equatorial parity $(-1)^{\ell+|m|}$ at equal charges.

\begin{table}[htbp]
\centering
\small
\caption{Quasibound states of the equal-mass parallel
binary at $d/M=2$, $\chi=0.4$, $\alpha=\pi/4$ and
$M\mu=0.20$. For the long-lived states marked by
$\mathrm{F}$, we determine the decay rates from the
scalar currents entering the two black holes using
Eq.~\eqref{eq:balance}. For the remaining states,
we obtain $\Gamma$ directly from the imaginary part
of the frequency. Figure~\ref{fig:hydrogenic} tests
the identification of the excited $s$ states.}
\label{tab:shells}
\begin{tabular}{@{}ccccccrr@{}}
\toprule
\multicolumn{4}{c}{Hydrogenic labels} &
\multicolumn{2}{c}{Exact symmetry labels} &
\multicolumn{2}{c}{Frequency and width} \\
\cmidrule(lr){1-4}
\cmidrule(lr){5-6}
\cmidrule(lr){7-8}
State & $n$ & $n_r$ & $\ell$ & $m$ & Parity
& $M\omega_R$ & $M\Gamma$ \\
\midrule
$1s$ & 1 & 0 & 0 & $0$ & Even
& 0.19411585 & $8.45\times10^{-4}$ \\
\midrule
$2s$ & 2 & 1 & 0 & $0$ & Even
& 0.19870927 & $1.08\times10^{-4}$ \\
$2p$ & 2 & 0 & 1 & $0$ & Odd
& 0.19896842 & $1.75\times10^{-8}$ \\
$2p$ & 2 & 0 & 1 & $-1$ & Even
& 0.19896827 & $3.44\times10^{-11}$ \\
$2p$ & 2 & 0 & 1 & $+1$ & Even
& 0.19896951 & $2.82\times10^{-12}$ \\
\midrule
$3s$ & 3 & 2 & 0 & $0$ & Even
& 0.19946770 & $2.97\times10^{-5}$ \\
$3p$ & 3 & 1 & 1 & $0$ & Odd
& 0.19954221 & $6.42\times10^{-9}$ \\
$3p$ & 3 & 1 & 1 & $-1$ & Even
& 0.19954217 & $1.26\times10^{-11}$ \\
$3p$ & 3 & 1 & 1 & $+1$ & Even
& 0.19954255 & $1.04\times10^{-12}$ \\
\addlinespace[3pt]
$3d$ & 3 & 0 & 2 & $0$ & Even
& 0.19955100 & $1.48\times10^{-14}$ \\
$3d$ & 3 & 0 & 2 & $-1$ & Odd
& 0.19955097 & $4.36\times10^{-16}\,{}^{\mathrm{F}}$ \\
$3d$ & 3 & 0 & 2 & $+1$ & Odd
& 0.19955104 & $3.8\times10^{-17}\,{}^{\mathrm{F}}$ \\
$3d$ & 3 & 0 & 2 & $-2$ & Even
& 0.19955096 & $6.14\times10^{-20}\,{}^{\mathrm{F}}$ \\
$3d$ & 3 & 0 & 2 & $+2$ & Even
& 0.19955109 & $3.49\times10^{-22}\,{}^{\mathrm{F}}$ \\
\bottomrule
\end{tabular}
\end{table}

The axial $2p$ cloud ($m=0$) decays about $6200$ times as
fast as the $m=+1$ cloud. Near hole $i$, its hydrogenic profile
is proportional to $z=z_i+(z-z_i)$. The constant term can
excite a local monopole. The circulating dipoles
vanish on the axis because of the factors $\rho e^{\pm\ii\varphi}$
and face a dipole barrier. For $3d$, the lowest local multipoles
at $|m|=0,1,2$ are the monopole, dipole and quadrupole.
The widths span a factor of $4.2\times10^7$.

\begin{figure}[htbp]
\centering
\includegraphics[width=.97\linewidth]{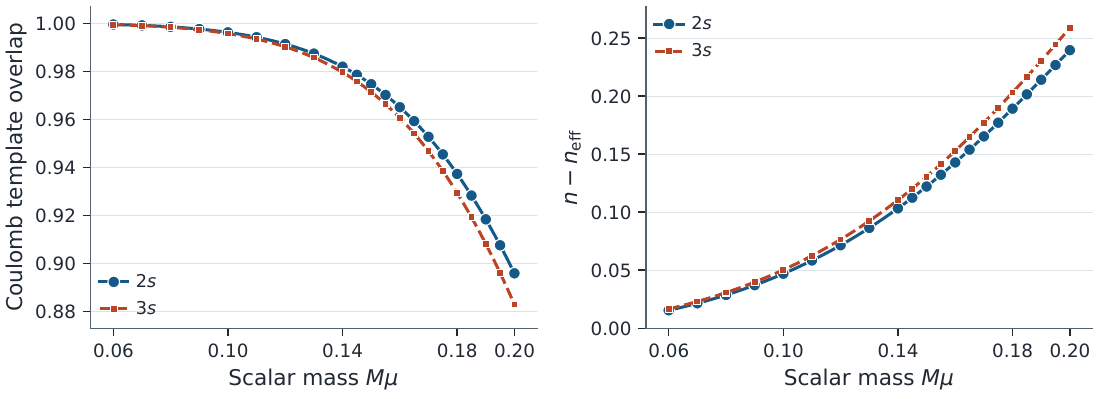}%
\caption{Approach to the hydrogenic limit
for the $2s$ and $3s$ clouds of Table~\ref{tab:shells}.
Left, the overlap between the numerical and hydrogenic
wavefunctions approaches unity as the binding weakens.
Right, the effective principal quantum number
$n_{\rm eff}$ inferred from the binding energy
approaches the expected value $n=2$ or $3$.}
\label{fig:hydrogenic}
\end{figure}

At $M\mu=0.20$ the $2s$ and $3s$ overlaps with hydrogenic
states are $0.896$ and $0.883$, mainly because the radial
profiles differ (Fig.~\ref{fig:hydrogenic}).
At $M\mu=0.06$ both exceed $0.9995$, and the effective level
$n_{\rm eff}=[(M\mu)^3/(2ME_b)]^{1/2}$ reaches $1.985$ and $2.983$.

\Needspace{4\baselineskip}
\subhead{Lifetimes of circulating dipoles}
For $2p$ at $\chi=0.4$ and $M\mu=0.20$, we find a splitting
of $1.25\times10^{-6}$ in $M\omega_R$ and $\tau_+/\tau_-=12.2$.
At fixed $J_{\rm tot}=0.05M^2$, changing $(\chi_1,\chi_2)$
from $(0.2,0.2)$ to $(0.4,0)$ increases the $m=+1$ width
by $15\%$ without changing either real frequency to the
precision of Table~\ref{tab:cloud}.

\begin{table}[htbp]\centering\small
\caption{Circulating $2p$ clouds at $M\mu=0.20$ and $\alpha=\pi/4$. All binaries have $d/M=2$. The static pair has equal masses. The number after each binary label gives the nonzero spin magnitude.}\label{tab:cloud}
\setlength{\tabcolsep}{7pt}
\begin{tabular}{@{}lrrrr@{}}\toprule
Configuration & $M\omega_{R,+}$ & $M\omega_{R,-}$ & $10^{12}M\Gamma_+$ & $10^{12}M\Gamma_-$\\\midrule
Static & .1989688904 & .1989688904 & 13.470 & 13.470\\
Parallel, .20 & .1989692019 & .1989685783 & 6.953 & 22.588\\
Parallel, .40 & .1989695128 & .1989682657 & 2.820 & 34.400\\
Parallel, .60 & .1989698232 & .1989679525 & .707 & 48.897\\
One spin, .40 & .1989692019 & .1989685783 & 8.019 & 23.689\\
Opposite, .40 & .1989688904 & .1989688904 & 17.868 & 17.868\\
Unequal, opposite, .40 & .1989692504 & .1989685012 & 10.660 & 98.145\\
Balanced triple & .1989688803 & .1989688811 & 5.894 & 1.529\\
Alternating chain & .1989689691 & .1989689691 & .72 & .72\\\bottomrule
\end{tabular}
\end{table}

\begin{figure}[htbp]
\centering
\includegraphics[width=.90\linewidth]{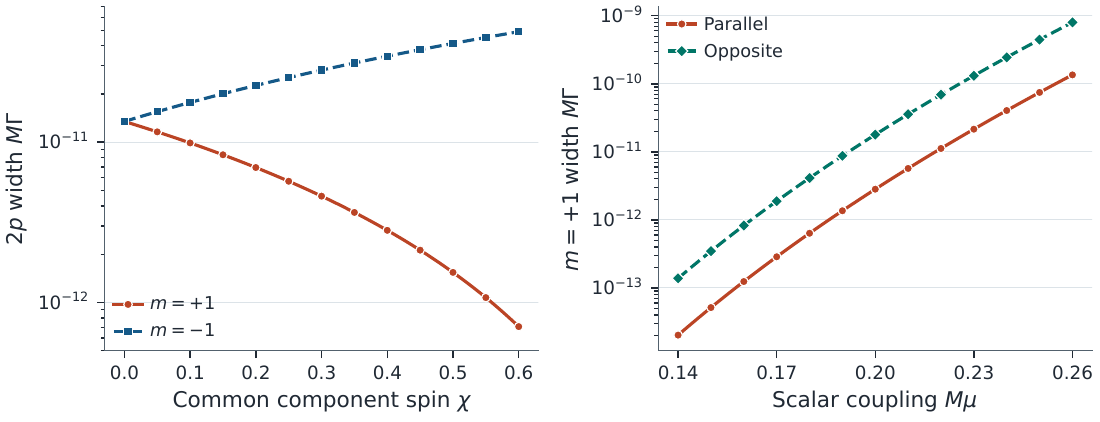}%
\caption{Dipole widths for equal masses at $d/M=2$ and
$\alpha=\pi/4$ on logarithmic scales.
Left, increasing the common parallel spin at $M\mu=0.20$
lengthens the $m=+1$ lifetime and shortens the $m=-1$ lifetime.
Right, the $m=+1$ width grows with scalar mass for both
spin arrangements at $|\chi_i|=0.40$.}
\label{fig:clouds}
\end{figure}

At $\chi=0.4$ and $M\mu=0.20$, increasing $d/M$ from $1$ to $4$
roughly halves the parallel pair's $M\Gamma_+$.
Raising $M\mu$ from $0.14$ to $0.26$
shrinks $a_0$ from $51M$ to $15M$, increasing absorption
(Fig.~\ref{fig:clouds}).

\Needspace{4\baselineskip}
\subhead{Redistributing angular momentum}
\leavevmode\phantomsection\label{sec:ucloud}%
We now consider a $2p$ cloud surrounding two black
holes of unequal mass with parallel spins. We keep
the masses and separation fixed and vary the spins
as in configurations A, B and C of Table~\ref{tab:geo}.

Since no scalar flux escapes to infinity, the cloud
decays entirely through absorption by the two black
holes. The total decay rate is therefore
$\Gamma=\Gamma_1+\Gamma_2$, and the lighter hole's
share of the absorption is $f_2=\Gamma_2/\Gamma$
[Eq.~\eqref{eq:balance}].

Going from A to B, we reduce only the heavier hole's
spin. For $m=+1$, the heavier hole's contribution
$\Gamma_1$ to the decay rate rises sharply, while
$\Gamma_2$ increases only slightly
(Table~\ref{tab:ucloud}). The total decay rate thus
grows faster than $\Gamma_2$, so the lighter hole's
share of the absorption falls.

\begin{table}[htbp]\centering\small
\caption{$2p$ clouds in binaries with parallel spins at
$x=0.65$, $d/M=2$, $\alpha=\pi/4$ and $M\mu=0.20$.
The heavier hole accounts for a fraction $f_1$ of
the total absorption. The lighter hole contributes
$\Gamma_2$ to the decay rate $\Gamma$. The holes
have equal dimensionless spins in A and C and equal
angular momenta in B. Configurations B and C have
the same $J_{\rm tot}$.}
\label{tab:ucloud}
\setlength{\tabcolsep}{9pt}
\begin{tabular}{@{}lrrrrr@{}}\toprule
System & $m$ & $M\omega_R$ & $10^{12}M\Gamma$
& $100f_1$ & $10^{12}M\Gamma_2$\\\midrule
A & $+1$ & .198969555 & 9.094 & 98.706 & .1177\\
A & $-1$ & .198968195 & 101.95 & 98.433 & 1.598\\
B & $+1$ & .198969182 & 28.410 & 99.574 & .1212\\
B & $-1$ & .198968570 & 56.771 & 97.267 & 1.552\\
C & $+1$ & .198969182 & 23.302 & 98.594 & .3276\\
C & $-1$ & .198968570 & 64.686 & 98.479 & .9839\\\bottomrule
\end{tabular}
\end{table}

To isolate the effect of redistributing angular
momentum, we compare B and C. In B the two holes
share $J_{\rm tot}$ equally. In C the heavier hole
carries a larger share, while $J_{\rm tot}$ stays
fixed.

Most of the weakly bound cloud lies far from the
binary, where the leading contribution to frame
dragging depends only on $J_{\rm tot}$. For the
$2p$ cloud, Eq.~\eqref{eq:farspin} therefore predicts
the same splitting between the two directions of
circulation in B and C,
\begin{equation}
 M(\omega_{R,+}-\omega_{R,-})\simeq
 \frac{J_{\rm tot}}{6M^2}(M\mu)^6 .
 \label{eq:udipole}
\end{equation}

The frequencies of B and C agree to all the digits
shown in Table~\ref{tab:ucloud}. Computing the
frequency splitting directly from the numerical
wave profiles (Appendix~\ref{sec:methods}), we find
that it changes by only $0.033\%$ between the two
configurations.

Absorption is much more sensitive to the distribution
of angular momentum. The small portion of the cloud
that reaches each horizon experiences the local
frame dragging produced by the individual black holes.
Going from B to C reduces the lighter hole's spin.
For $m=+1$, this lowers the potential barrier towards
its horizon and increases $\Gamma_2$ by a factor of
$2.70$. For $m=-1$, the same redistribution reduces
$\Gamma_2$.

\begin{figure}[htbp]
\centering
\includegraphics[width=.97\linewidth]{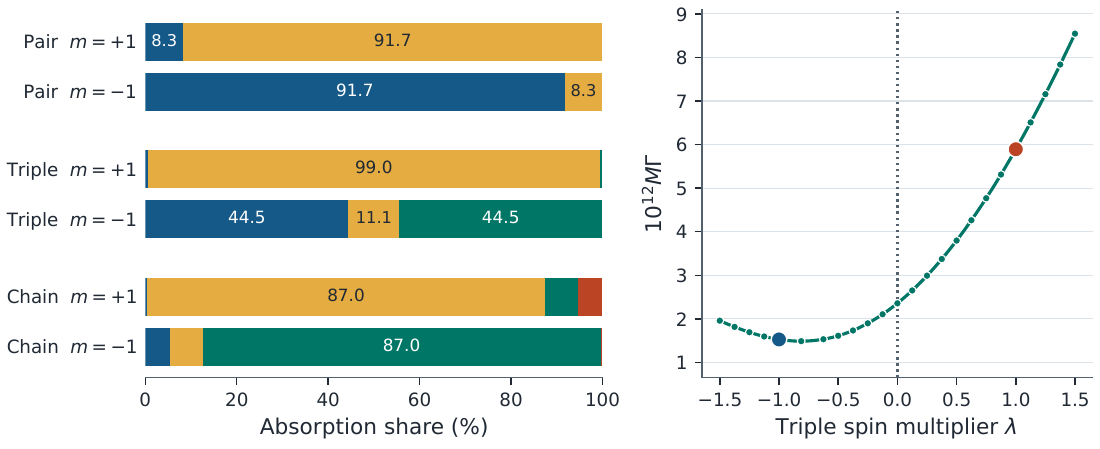}%
\caption{Absorption of $2p$ clouds at $M\mu=0.20$.
Left, horizon shares in order of increasing $z$. The equal-mass
pair has $d/M=2$ and $(\chi_1,\chi_2)=(0.4,-0.4)$.
Right, the triple's $m=+1$ width has a minimum near $\lambda=-0.81$.
At equal charges, reversing all spins is equivalent to reversing $m$.}
\label{fig:partition}
\end{figure}

\Needspace{4\baselineskip}
\subhead{Cloud absorption at $J_{\rm tot}=0$}
Figure~\ref{fig:partition} compares three systems with
$J_{\rm tot}=0$. In the counterrotating pair and alternating
chain, reversing $m$ preserves the lifetime and interchanges
the currents at reflected horizons.
In the balanced triple the central hole receives $99\%$ for $m=+1$ and $11\%$ for $m=-1$.
At equal charges the outer holes share the rest equally.

For $m=+1$ we differentiate with respect to the triple's spin
multiplier $\lambda$ [Eq.~\eqref{eq:triplering}]. The contributions
of the outer pair and center to $M\omega_R'(0)$ nearly cancel,
leaving $-3.52\times10^{-10}$. Their contributions to
$\I[M\omega^\prime(0)]=-M\Gamma^\prime(0)$,
$+7.27\times10^{-13}$ and $-2.91\times10^{-12}$, cancel only partially.

\begin{figure}[htbp]
\centering
\includegraphics[width=.97\linewidth]{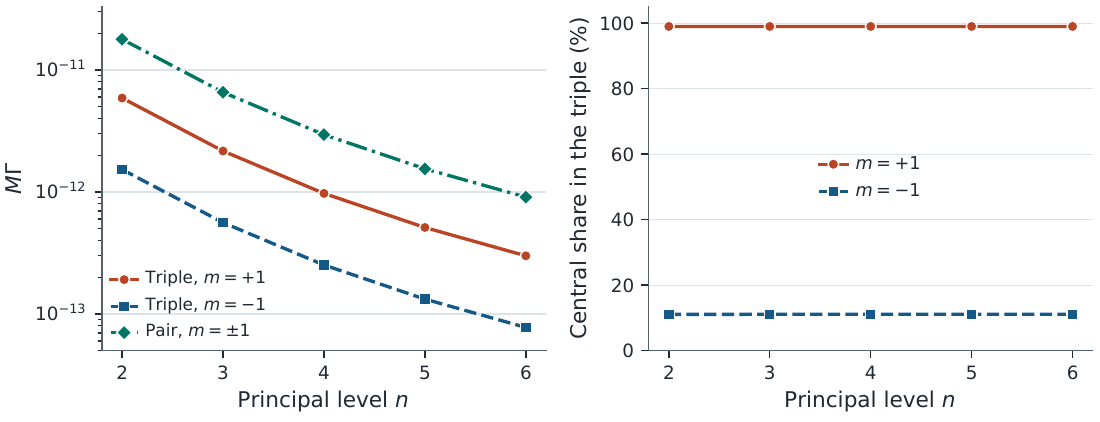}%
\caption{Dipole clouds at $M\mu=0.20$. Left, the widths
for opposite circulations coincide in the equal-mass binary
with $d/M=2$ and $(\chi_1,\chi_2)=(0.4,-0.4)$ and differ in
the triple. Right, the central hole's share in the triple
depends strongly on $m$ and weakly on $n$.}
\label{fig:ladder}
\end{figure}

From $2p$ to $6p$ the triple's widths fall roughly twentyfold
while the shares barely change (Fig.~\ref{fig:ladder}).
We find $\tau_-/\tau_+=\Gamma_+/\Gamma_-\simeq3.86$ throughout
Table~\ref{tab:ladder} and use this ratio in Table~\ref{tab:together}.
The $2p$ ratios from Tables~\ref{tab:cloud}, \ref{tab:ladder}
and \ref{tab:angle} are $3.85497$, $3.85550$ and $3.85226$,
respectively, using unrounded currents or widths. Their spread
is below $0.085\%$. The individual $m=-1$ widths differ by
up to $0.12\%$.

\begin{table}[htbp]\centering\small
\caption{Radially excited dipoles of the balanced triple at $M\mu=0.20$. We compute the width ratio before rounding. The central absorption fractions are $f_{c,\pm}=F_{2,\pm}/\sum_i F_{i,\pm}$.}\label{tab:ladder}
\begin{tabular}{@{}rrrrrrr@{}}\toprule
$n$ & $M\omega_{R,+}$ & $10^{12}M\Gamma_+$ & $10^{12}M\Gamma_-$ & $\Gamma_+/\Gamma_-$ & $f_{c,+}$ & $f_{c,-}$\\\midrule
2 & .198968880 &5.89 &1.53 &3.86 &.9899 &.1109\\
3 & .199542357 &2.17 &.561 &3.86 &.9899 &.1112\\
4 & .199743615 &.974 &.252 &3.86 &.9899 &.1113\\
5 & .199836486 &.512 &.133 &3.86 &.9899 &.1114\\
6 & .199886762 &.300 &.0776 &3.86 &.9899 &.1114\\\bottomrule
\end{tabular}
\end{table}

\Needspace{4\baselineskip}
For $m=+1$ in the triple we hold the quantum defect~\cite{nist}
$n-M[2\omega(n)^2-\mu^2]/\sqrt{\mu^2-\omega(n)^2}$
at its $n=2$ value, where $\omega(n)$ is the complex frequency.
This predicts the $6p$ binding energy within $0.03\%$ but
underestimates the width by $27\%$. If the absorption
coefficient is energy independent, $\Gamma_+(n)$ scales with
the squared slope of the normalized hydrogenic radial function
$R_{n1}(r)$,
\begin{equation}
 \left|\left.\frac{\dd R_{n1}(r)}{\dd r}\right|_{r=0}\right|^2
 =\frac{4}{9a_0^5}\,\frac{n^2-1}{n^5},\qquad
 \frac{\Gamma_+(n)}{\Gamma_+(2)}\simeq \frac{32(n^2-1)}{3n^5}.
 \label{eq:ladder}
\end{equation}
The signed percentage error
$100(\Gamma_{\rm predicted}/\Gamma_{\rm numerical}-1)$
lies between $-5.68$ and $-4.52$ for $n=3$ through $6$.
A linear fit of $n^5\Gamma_+(n)/(n^2-1)$ against $1/n^2$
at $n=2,3$ reduces the errors below $1.5\%$ for $n=4,5,6$.
\FloatBarrier

\Needspace{4\baselineskip}
\subhead{Matching the cloud to each horizon}
\leavevmode\phantomsection\label{sec:matching}%
We now derive the partial widths by matching the cloud to
the ingoing wave at each horizon~\cite{Wong}. For circular
states with $n=\ell+1$ and $|m|=\ell\ge1$, we take $M\mu\to0$
at fixed nonzero separations $|z_i-z_j|$ in units of $M$
and spins strictly inside the area bound.
Near the holes the leading profile $\rho^\ell e^{\ii m\varphi}$
is independent of $z$, so all holes see the same incident
multipole.

The local barrier controls transmission down each
throat~\cite{cvetic,siopsis,Costa}. In the radial variable
$\omega_R\mathcal A_i/[4\pi r_i(\rho,z)]$, the logarithmic
phase in Eq.~\eqref{eq:ingoing} gives the Coulomb parameter
\begin{equation}
 \frac{8\pi mJ_i}{\mathcal A_i}
 -\frac{8\pi\omega_R M_i^3\sin^4(2\alpha)}{\mathcal A_i}
 \left(1+\sin^2(2\alpha)\sum_{j\ne i}\frac{M_j}{|z_i-z_j|}\right).
 \label{eq:eta}
\end{equation}
Only $8\pi mJ_i/\mathcal A_i=m\chi_i/\sqrt{\sin^6(2\alpha)-\chi_i^2}$
survives as $M\mu\to0$. It raises the barrier for $mJ_i>0$
and lowers it for $mJ_i<0$. The Coulomb normalization is then~\cite{dlmf}
\begin{equation}
 C_\ell\!\left(\frac{8\pi mJ_i}{\mathcal A_i}\right)
 =\frac{2^\ell\,\exp(-4\pi^2mJ_i/\mathcal A_i)}{(2\ell+1)!}
 \left|\Gamma\!\left(\ell+1+\frac{8\pi\ii mJ_i}{\mathcal A_i}\right)\right| .
 \label{eq:Coul}
\end{equation}
Here $\Gamma(\cdot)$ is the Euler gamma function. Matching
the two waves gives the leading coefficient for hole $i$,
\begin{equation}
 \gamma_i\equiv\lim_{M\mu\to0}\frac{M\Gamma_i}{(M\mu)^{6\ell+6}}
 =\frac{(2/n)^{2\ell+3}(2\ell+1)^2}{4n\,(2\ell+1)!}
 \left(\frac{\mathcal A_i}{4\pi M^2}\right)^{2\ell+1}
 C_\ell\!\left(\frac{8\pi mJ_i}{\mathcal A_i}\right)^2 .
 \label{eq:partial}
\end{equation}
Increasing $\ell$ by one adds four powers of $M\mu$ from
cloud normalization and two from transmission. The circular
$2p$ and $3d$ widths thus scale as $(M\mu)^{12}$ and $(M\mu)^{18}$.

Companion masses enter Eq.~\eqref{eq:eta}. Companion spins
change the incident amplitude at hole $i$ by a fraction
$-(2m\omega_R/\ell)\sum_{j\ne i}J_j/|z_i-z_j|$.
Combining both effects gives
\begin{equation}
\begin{aligned}
 \ln\frac{M\Gamma_i}{\gamma_i(M\mu)^{6\ell+6}}&=\mu D_i+o(M\mu),\\
 D_i&=\frac{8\pi M_i^3\sin^4(2\alpha)}{\mathcal A_i}
 \left(1+\sin^2(2\alpha)\sum_{j\ne i}\frac{M_j}{|z_i-z_j|}\right)\\
 &\quad{}\times\left[\pi+2\I\psi\!\left(\ell+1+\frac{8\pi\ii mJ_i}{\mathcal A_i}\right)\right]
 -\frac{4m}{\ell}\sum_{j\ne i}\frac{J_j}{|z_i-z_j|},
\end{aligned}
 \label{eq:correction}
\end{equation}
Here $\psi$ is the digamma function. The logarithm on the
left has initial slope $D_i/M$ with respect to $M\mu$.
With $\gamma=\sum_i\gamma_i$, hole $i$ receives a limiting
fraction $\gamma_i/\gamma$. For the triple's $2p$ cloud this gives
central shares of $0.9898$ and $0.0524$ for $m=+1$ and $-1$.
We predict $\Gamma_+/\Gamma_-=2.982$ as $M\mu\to0$ and
find $3.041$ at $M\mu=0.025$.

\Needspace{4\baselineskip}
\subhead{Second-order corrections to the decay rates}
\leavevmode\phantomsection\label{sec:widths}%
For equal masses, spins $(+\chi,-\chi)$ from lower to upper,
$\alpha=\pi/4$ and $m=\ell>0$, we calculate the second-order
correction in $M\mu$.
Far from the binary, $B(\rho,z)$ and $W(\rho,z)$ contain
$6M^2/r^2$ and $M^2/r^2$, respectively. With $\omega_R\simeq\mu$,
$\omega_R^2 B-\mu^2 W$ contributes $5(M\mu)^2/r^2$, weakening
the centrifugal barrier. The radial power shifts from $\ell$
to $\ell-5(M\mu)^2/(2\ell+1)$. Across the scale ratio $a_0/M$
this adds $20(M\mu)^2\ln[1/(M\mu)]/(2\ell+1)$ to the logarithm
of the squared amplitude.

Each throat adds a further logarithm. By reflection, the
logarithms of the partial widths have identical second-order
terms. The $(M\mu)^2\ln[1/(M\mu)]$ correction therefore survives
in the total width and cancels from the current ratio.
With $D=(\gamma_1D_1+\gamma_2D_2)/(M\gamma)$, we exponentiate
to keep the widths positive. The subscript $\mathrm{an}$
denotes our predictions for the total width, the lower hole's
share $f_l=F_l/(F_l+F_u)$ and the partial widths,
\begin{align}
 M\Gamma_{\rm an}
 &=\gamma(M\mu)^{6\ell+6}\exp\!\left\{D\,M\mu+
 (M\mu)^2\left[L\ln\frac{1}{M\mu}+C\right]\right\},
 \label{eq:widthpred}\\
 f_{l,{\rm an}}
 &=\left[1+\exp\!\left(\frac{16\pi^2 mJ_1}{\mathcal A_1}
             -\mu(D_1-D_2)\right)\right]^{-1},\nonumber\\
 \Gamma_{1,{\rm an}}&=f_{l,{\rm an}}\Gamma_{\rm an},\qquad
 \Gamma_{2,{\rm an}}=(1-f_{l,{\rm an}})\Gamma_{\rm an}.
 \label{eq:share}
\end{align}
The outer cloud gives the first term in $L$. Projecting the
near-horizon $1/r_i^2$ term onto the normalized harmonic
$Y_{\ell\ell}$ gives the second,
\[
 L=\frac{20}{2\ell+1}
 +\frac{1}{2(2\ell+1)}
 \left[6\left(1+\frac{M}{2d}\right)^2
 -\int |Y_{\ell\ell}(\theta_i,\varphi)|^2
 \sqrt{1-\chi^2\cos^2\theta_i}\,\dd\Omega\right].
\]
To find $C$ we integrate the projected radial equation across
the binary, subtract the known powers and logarithms at both
ends, and include cloud normalization and throat transmission.
Summing the rates adds $\gamma_1\gamma_2(D_1-D_2)^2/(2\gamma^2M^2)$
to $C$. For $d/M=2$ and $\chi=0.4$, matching alone gives
\begin{align}
 (\gamma,D,L,C)_{2p,\,m=1}&=(9.308029\times10^{-4},\,3.537747,\,8.065215,\,7.764012),\nonumber\\
 (\gamma,D,L,C)_{3d,\,m=2}&=(3.308212\times10^{-8},\,3.286454,\,4.838659,\,6.457386).
 \label{eq:widthcoeff}
\end{align}

\begin{table}[htbp]\centering\small
\caption{Circular clouds in the equal-mass counterrotating pair at $d/M=2$, $\chi=0.4$ and $\alpha=\pi/4$. Both widths use the unit in column three. We compare Eqs.~\eqref{eq:widthpred} and \eqref{eq:share} with the total loss and lower fraction $f_l=F_l/(F_l+F_u)$ from the wave currents.}\label{tab:weak}
\setlength{\tabcolsep}{9pt}
\begin{tabular}{@{}lrrrrrr@{}}\toprule
 & & & \multicolumn{2}{c}{$M\Gamma$} & \multicolumn{2}{c}{$f_l$}\\
\cmidrule(lr){4-5}\cmidrule(lr){6-7}
Cloud & $M\mu$ & Unit & Analytic & Wave & Analytic & Wave\\\midrule
$2p$, $m=1$ & .012 & $10^{-27}$ & 8.7134 & 8.7133 & .06170 & .06170\\
& .025 & $10^{-23}$ & 6.2049 & 6.2049 & .06299 & .06299\\
& .050 & $10^{-19}$ & 2.9375 & 2.9377 & .06555 & .06554\\
& .100 & $10^{-15}$ & 1.7253 & 1.7264 & .07095 & .07092\\
& .200 & $10^{-12}$ & 17.737 & 17.868 & .08300 & .08281\\\midrule
$3d$, $m=2$ & .012 & $10^{-43}$ & 9.199 & 9.199 & .00423 & .00423\\
& .025 & $10^{-37}$ & 5.3063 & 5.3062 & .00435 & .00434\\
& .050 & $10^{-31}$ & 1.5674 & 1.5673 & .00457 & .00456\\
& .100 & $10^{-26}$ & 5.4797 & 5.4799 & .00505 & .00505\\
& .200 & $10^{-20}$ & 2.9584 & 2.9608 & .00617 & .00616\\\bottomrule
\end{tabular}
\end{table}

\begin{figure}[htbp]
\centering
\includegraphics[width=.95\linewidth]{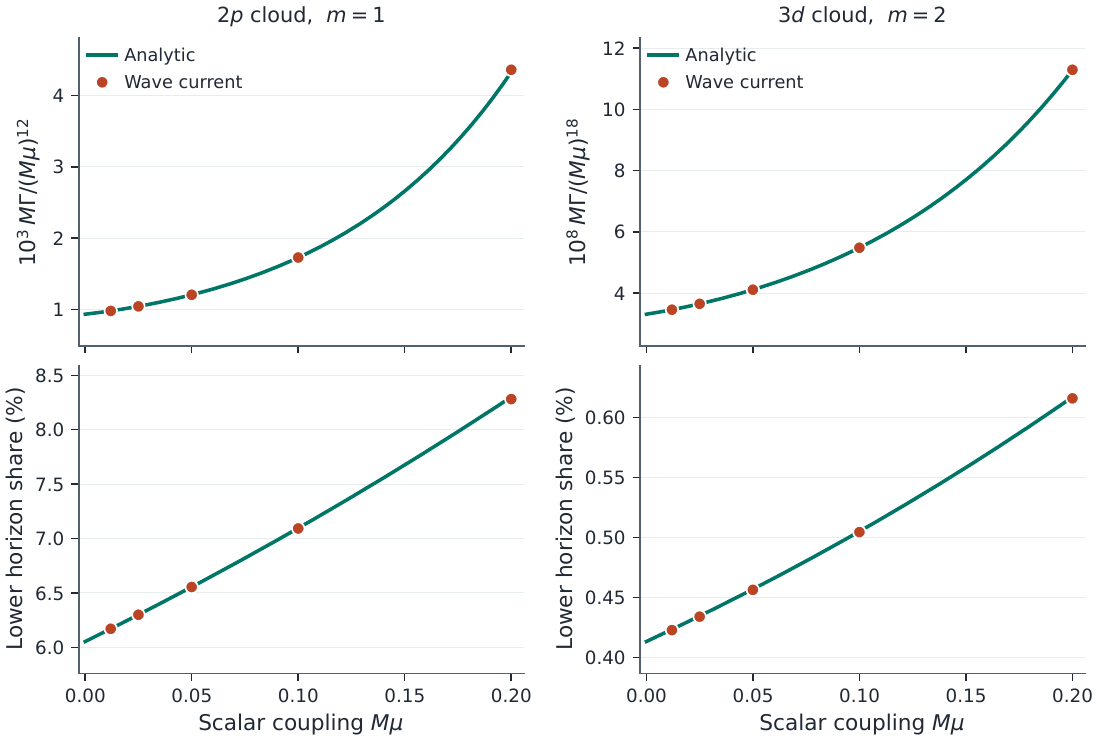}%
\caption{Circular clouds in Table~\ref{tab:weak}.
Top, widths after dividing out $(M\mu)^{6\ell+6}$.
Bottom, the fraction absorbed by the lower, positive-spin hole.
Curves show the predictions and points the wave solutions.}
\label{fig:matching}
\end{figure}

For all ten states in Table~\ref{tab:weak} and Fig.~\ref{fig:matching},
both total widths and lower shares agree with the wave solutions
within $1\%$. For both horizons we use locally refined solutions
of degree eleven. We check currents through real spheres against
the loss in each absorbing layer. On the global grids the weaker $3d$ current
changes by $9$--$24\%$ between degrees five and seven, even
when the total width is stable. The accuracy of the expansion
may deteriorate near the spin bound or at separations comparable
to $a_0$.

\begin{figure}[htbp]
\centering
\includegraphics[width=.97\linewidth]{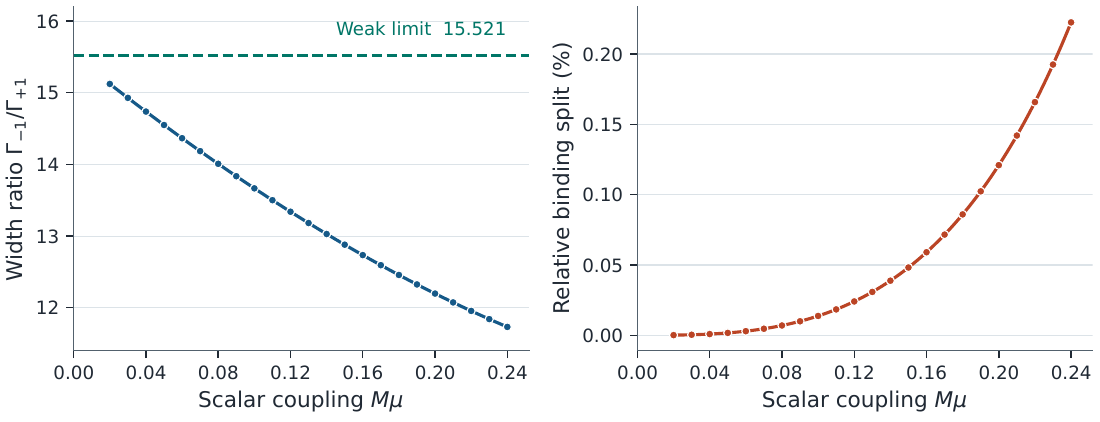}%
\caption{Parallel pair at $\chi=0.4$ and $d/M=2$.
As $M\mu$ decreases, the $2p$ width ratio $R_\parallel$ approaches $15.521$
(left), while the absolute difference in binding energies
divided by their mean tends to zero (right).}
\label{fig:corotation}
\end{figure}

\Needspace{4\baselineskip}
\subhead{The role of the companion's spin}
\leavevmode\phantomsection\label{sec:contrast}%
To isolate the companion's spin, we take equal masses, equal
charges, $m=\ell>0$ and $J=\chi M^2/8>0$. We compare the width
ratio in the parallel pair with the current ratio for one
cloud in the counterrotating pair,
\begin{equation}
 R_{\parallel}=\left.\frac{\Gamma_{-m}}{\Gamma_{+m}}\right|_{(J,J)},
 \qquad R_{\rm opp}=\left.\frac{F_u}{F_l}\right|_{(J,-J),+m}.
 \label{eq:ratios}
\end{equation}
Only the exponential in Eq.~\eqref{eq:Coul} distinguishes
opposite signs of $mJ_i$. Both ratios thus tend to
$\exp[2\pi m\chi/\sqrt{1-\chi^2}]$, even as the relative
binding split vanishes (Fig.~\ref{fig:corotation}).

In Eq.~\eqref{eq:correction} local transmission affects both
ratios equally, whereas the companion spin enters with opposite
signs. The logarithm of their ratio is independent of $\ell$
to first order,
\begin{equation}
 \mathcal C=\ln\frac{R_{\parallel}}{R_{\rm opp}}
 =\frac{16\mu J}{d}+o(M\mu)
 =2\chi\,\frac{M}{d}\,M\mu+o(M\mu).
 \label{eq:contrast}
\end{equation}

\begin{table}[htbp]\centering\small
\caption{Companion spin measured with the $2p$ cloud at $\chi=0.4$. The last column compares $\mathcal C$ from the wave currents with Eq.~\eqref{eq:contrast}.}\label{tab:contrast}
\begin{tabular}{@{}rrrrrr@{}}\toprule
$d/M$ & $M\mu$ & $R_{\parallel}$ & $R_{\rm opp}$ & $\mathcal C$ & $\mathcal C/(16\mu J/d)$\\\midrule
2 & .025 &15.02528&14.87508& .010047 &1.0047\\
2 & .050 &14.54994&14.25712& .020330 &1.0165\\
2 & .100 &13.66639&13.10026& .042308 &1.0577\\
2 & .200 &12.19767&11.07520& .096536 &1.2067\\\midrule
4 & .025 &15.04390&14.96831& .005037 &1.0074\\
4 & .050 &14.58517&14.43642& .010251 &1.0251\\
4 & .100 &13.72647&13.43240& .021656 &1.0828\\\bottomrule
\end{tabular}
\end{table}

Doubling $d$ at $M\mu=0.025$ reduces $\mathcal C$ by a factor
of $1.995$ (Table~\ref{tab:contrast}). At $M\mu=0.20$ and
$d/M=2$, $\mathcal C$ exceeds the linear prediction by $21\%$.

\Needspace{4\baselineskip}
\subhead{Mass dependence of horizon absorption}
\leavevmode\phantomsection\label{sec:ulaw}%
We next consider parallel spins with $M_1>M_2$ and $P_i=Q_i$.
In A the dimensionless spins are equal, so the transmission
factors in Eq.~\eqref{eq:partial} cancel in the current ratio,
\[
 \lim_{M\mu\to0}\frac{F_{1,\pm}}{F_{2,\pm}}
 =\left(\frac{M_1}{M_2}\right)^{4\ell+2},
\]
independent of spin. At $M_1/M_2=13/7$ the heavier hole
receives $97.621\%$ of the dipole loss and $99.796\%$ of
the quadrupole loss.

For circulating $2p$ clouds, Eq.~\eqref{eq:partial} becomes
\begin{equation}
 \gamma_{i,\pm}=\frac{1}{48}\left(\frac{M_i}{M}\right)^6
 \frac{\pm 2\pi\chi_i}{\exp\!\left(\pm 2\pi\chi_i/\sqrt{1-\chi_i^2}\right)-1}.
 \label{eq:ug}
\end{equation}
The last factor tends to unity at zero spin. In A,
$\chi_1=\chi_2=\chi$ gives
$\gamma_{i,-}/\gamma_{i,+}=\exp[2\pi\chi/\sqrt{1-\chi^2}]$.
Thus $\tau_+/\tau_-$ approaches $15.52$ at $\chi=0.4$ for
any fixed mass ratio.

In B, equal angular momenta imply $\chi_2=(M_1/M_2)^2\chi_1$.
The lighter hole's larger dimensionless spin suppresses
absorption for $m=+1$ and enhances it for $m=-1$.
For $0<\chi_1<\chi_2<1$ we obtain
\begin{equation}
\begin{gathered}
 \lim_{M\mu\to0}\frac{F_{1,\pm}}{F_{2,\pm}}
 =\left(\frac{M_1}{M_2}\right)^4
 \frac{\exp\!\left(\pm2\pi\chi_2/\sqrt{1-\chi_2^2}\right)-1}
      {\exp\!\left(\pm2\pi\chi_1/\sqrt{1-\chi_1^2}\right)-1},\\
 \left(\frac{M_1}{M_2}\right)^4
 <\lim_{M\mu\to0}\frac{F_{1,-}}{F_{2,-}}
 <\left(\frac{M_1}{M_2}\right)^6
 <\lim_{M\mu\to0}\frac{F_{1,+}}{F_{2,+}} .
\end{gathered}
 \label{eq:ubounds}
\end{equation}
The lower bound follows from the increase of
$1-\exp[-2\pi\chi/\sqrt{1-\chi^2}]$ with $\chi$. For the
other bounds, the last factor in Eq.~\eqref{eq:ug} decreases
with $\chi$ for $m=+1$ and increases for $m=-1$.
At $x=0.65$ and $\chi_2=0.4$ in B, the heavier hole's limiting
shares are $0.99377$ and $0.95537$ for $m=+1$ and $-1$,
respectively, and $\tau_+/\tau_-\to2.166$.

These bounds hold only as $M\mu\to0$. At $x=0.80$ and
$M\mu=0.20$ in the standard B scan we find $f_{1,-}\simeq0.99977426$, so
\begin{equation}
 \frac{F_{1,-}}{F_{2,-}}=\frac{f_{1,-}}{1-f_{1,-}}\simeq4429>4096=\left(\frac{M_1}{M_2}\right)^6 .
 \label{eq:finitebound}
\end{equation}
The ratio exceeds its limiting upper bound by $8.1\%$.
This excess is resolved only on sufficiently fine grids.
The ratio rises from $3627$ at degree four to $4430$ at
degree five and rounds to $4429$ at degrees six through eight.

We remove the explicit sixth power of the mass ratio by forming
\[
 \mathcal L=\ln\!\left(\frac{F_{1,+}/F_{2,+}}{F_{1,-}/F_{2,-}}\right).
\]
Equation~\eqref{eq:correction} gives
\begin{equation}
\begin{aligned}
 \mathcal L={}&2\pi\left(\frac{\chi_2}{\sqrt{1-\chi_2^2}}
              -\frac{\chi_1}{\sqrt{1-\chi_1^2}}\right)\\
 &+\frac{8\mu M_1(1+M_2/d)}{\sqrt{1-\chi_1^2}}\,
 \I\psi\!\left(2+\frac{\ii\chi_1}{\sqrt{1-\chi_1^2}}\right)\\
 &-\frac{8\mu M_2(1+M_1/d)}{\sqrt{1-\chi_2^2}}\,
 \I\psi\!\left(2+\frac{\ii\chi_2}{\sqrt{1-\chi_2^2}}\right)
 +\frac{8\mu(J_1-J_2)}{d}+o(M\mu).
\end{aligned}
 \label{eq:ulcorr}
\end{equation}
In A the intercept vanishes and the terms proportional to
$M_1M_2/d$ cancel. In B the term proportional to $J_1-J_2$
vanishes. At $x=0.65$ and $d/M=2$ we predict opposite slopes,
\begin{equation}
 \mathcal L_{\rm A}=0.95984\,M\mu+o(M\mu),\qquad
 \mathcal L_{\rm B}=2.00856-0.65031\,M\mu+o(M\mu).
 \label{eq:ulslope}
\end{equation}

\begin{figure}[htbp]
\centering
\includegraphics[width=.97\linewidth]{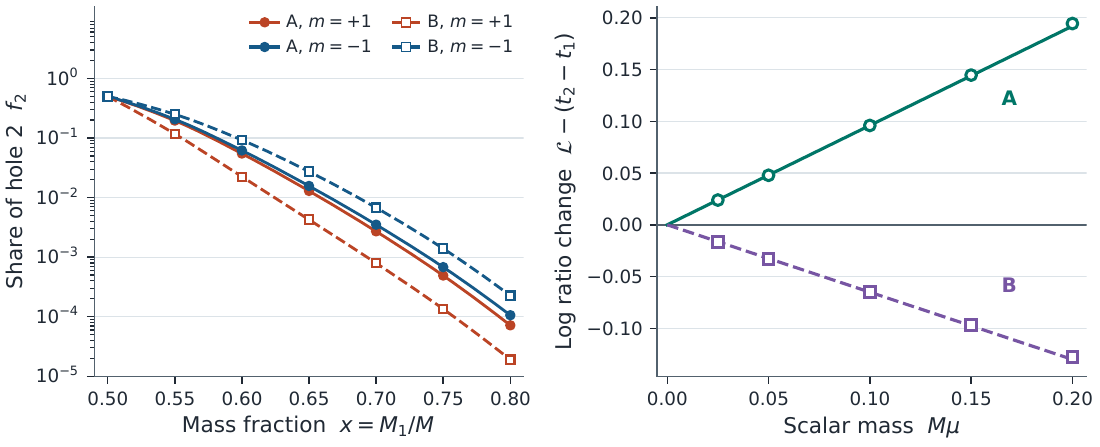}%
\caption{Standard A and B scans at $\chi_2=0.4$ and $d/M=2$.
Left, the upper hole's share at $M\mu=0.20$, with the conventions of
Fig.~\ref{fig:unequal_ring}. Right, change in $\mathcal L$
from its limiting value $t_2-t_1$ at $x=0.65$, where
$t_i=2\pi\chi_i/\sqrt{1-\chi_i^2}$. The lines follow from
Eq.~\eqref{eq:ulslope} without fitting.}
\label{fig:unequal_cloud}
\end{figure}

\begin{table}[htbp]\centering\small
\caption{Dipole absorption at $x=0.65$, $d/M=2$. The first two columns for each family compare $\mathcal L$ from the separate currents with Eq.~\eqref{eq:ulslope}. The third gives the measured lifetime ratio.}\label{tab:ul}
\setlength{\tabcolsep}{10pt}
\begin{tabular}{@{}r rrr rrr@{}}\toprule
& \multicolumn{3}{c}{A, equal $\chi_i$} & \multicolumn{3}{c}{B, equal $J_i$}\\
\cmidrule(lr){2-4}\cmidrule(lr){5-7}
$M\mu$ & Wave & Analytic & $\tau_+/\tau_-$ & Wave & Analytic & $\tau_+/\tau_-$\\\midrule
0.025 & 0.0239 & 0.0240 & 14.871 & 1.9922 & 1.9923 & 2.142\\
0.050 & 0.0478 & 0.0480 & 14.252 & 1.9759 & 1.9760 & 2.119\\
0.100 & 0.0960 & 0.0960 & 13.109 & 1.9436 & 1.9435 & 2.074\\
0.150 & 0.1446 & 0.1440 & 12.096 & 1.9119 & 1.9110 & 2.033\\
0.200 & 0.1944 & 0.1920 & 11.210 & 1.8810 & 1.8785 & 1.998\\\bottomrule
\end{tabular}
\end{table}

The wave currents confirm both slopes
(Fig.~\ref{fig:unequal_cloud} and Table~\ref{tab:ul}).

\Needspace{4\baselineskip}
\subhead{Equal absorption at a critical spin}
We now ask when the lighter hole absorbs more. For spins
$(+\chi,-\chi)$, $P_i=Q_i$ and $m=\ell>0$ we find
\begin{equation}
 \ln\frac{F_1}{F_2}=(4\ell+2)\ln\frac{M_1}{M_2}
 -\frac{2\pi m\chi}{\sqrt{1-\chi^2}}+\mu(D_1-D_2)+o(M\mu).
 \label{eq:odds}
\end{equation}
Mass favors the heavier hole and spin favors the lighter one.
Reversing $m$ reverses the spin preference. Equating the
currents gives the threshold spin and its first correction,
\begin{equation}
\begin{aligned}
 \chi_*^{(0)}&=\frac{(2\ell+1)\ln(M_1/M_2)}
 {\sqrt{\pi^2m^2+(2\ell+1)^2\ln^2(M_1/M_2)}},\\
 \chi_*&=\chi_*^{(0)}+\frac{\mu[1-(\chi_*^{(0)})^2]^{3/2}}{2\pi m}
 \left.(D_1-D_2)\right|_{\chi=\chi_*^{(0)}}+o(M\mu).
\end{aligned}
 \label{eq:cross}
\end{equation}

\begin{figure}[htbp]
\centering
\includegraphics[width=.97\linewidth]{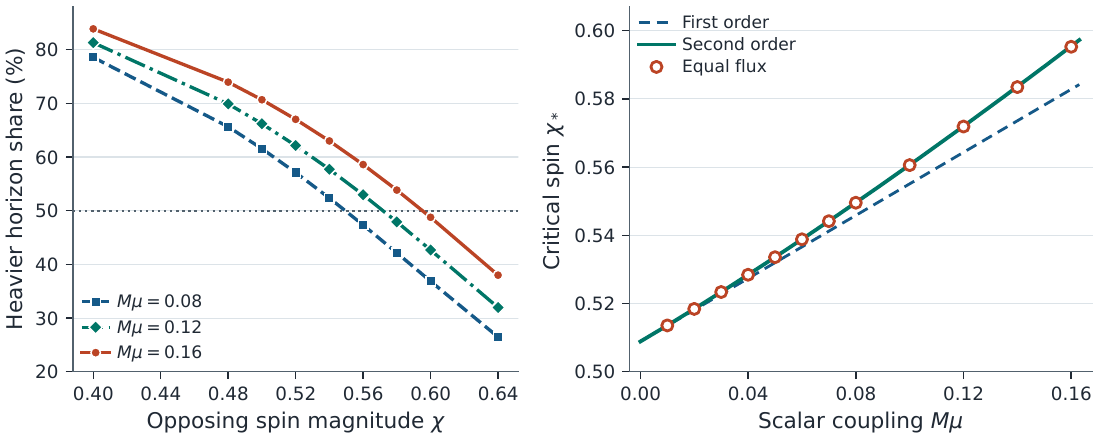}%
\caption{Counterrotating binary at $x=0.65$,
$d/M=2$ and $\alpha=\pi/4$ for the $2p$ cloud with $m=+1$.
Left, the heavier hole's share falls through $50\%$ as
$\chi$ increases. Right, the dashed line gives the linear
prediction~\eqref{eq:cross} and the solid curve includes both
second-order terms. Each circle marks a separate solution of
$F_1=F_2$. The intercept gives the critical spin for equal
absorption in the weak-binding limit $M\mu\to0$.}
\label{fig:crossover}
\end{figure}

For the $2p$ cloud in Fig.~\ref{fig:crossover}, put
$\epsilon=M\mu$. The two throats have different corrections
to the centrifugal term and hence different radial powers in
the matching region. The common outer normalization cancels
in $F_1/F_2$, but the difference of these powers leaves a
logarithm. Expanding the equal-current condition one order
further at $x=0.65$, $d/M=2$ and $\alpha=\pi/4$ gives
\[
 \chi_*=\chi_*^{(0)}+c_1\epsilon+
 \epsilon^2\!\left[c_{\log}\ln(1/\epsilon)+c_2\right]+o(\epsilon^2).
\]
The geometry gives $\chi_*^{(0)}=0.508876$, $c_1=0.462069$,
$c_{\log}=0.129787$ and $c_2=0.255523$, independently of the
wave data.

At $M\mu=0.08$, raising $\chi$ from $0.40$ to $0.64$ reduces
the heavier hole's share from $78.57\%$ to $26.48\%$.
The horizons absorb equally at $\chi_*\simeq0.54955$,
compared with $0.54584$ at first order and $0.54957$ at
second order. At $M\mu=0.16$ the two predictions are
$0.58281$ and $0.59544$, compared with $0.59527$ from
the wave equation. We solve for the threshold at twelve
couplings from $0.01$ to $0.16$. Raising the polynomial
degree from seven to eight changes $\chi_*$ by at most
$1.24\times10^{-6}$.
\FloatBarrier

\Needspace{4\baselineskip}
\subhead{Charge ratio and horizon absorption}
\leavevmode\phantomsection\label{sec:anglecloud}%
Finally, we decrease $\alpha$ from $\pi/4$ at fixed masses
and spins. For $mJ_i>0$, $8\pi mJ_i/\mathcal A_i$ increases,
raising the barrier. In the equal-mass counterrotating pair,
$T$ and the spin perturbation of the incident field are odd
under reflection, while $W$ and $B$ are even. The second-order
terms still cancel in the current ratio. We use Eq.~\eqref{eq:share}
for $f_{l,{\rm an}}$ with the areas and slopes at each $\alpha$.
Equation~\eqref{eq:widthcoeff} applies only at $\alpha=\pi/4$.

\begin{table}[htbp]\centering\small
\caption{Circulating $2p$ clouds at $M\mu=0.20$. The equal-mass binaries have $d/M=2$ and $|\chi_i|=0.4$. The triple is specified in Table~\ref{tab:geo}. We report $f_\pm=f_{1,\pm}$ for the lower hole of each binary and $f_\pm=f_{c,\pm}$ for the central hole of the triple. For the opposite pair, reflection fixes the $m=-1$ values, which we also compute directly at $\alpha=0.66$. Small central shares use refined solutions.}\label{tab:angle}
\begin{tabular}{@{}lrrrrr@{}}\toprule
System & $\alpha$ (rad) & $10^{12} M\Gamma_+$ & $10^{12} M\Gamma_-$ & $f_+$ (\%) & $f_-$ (\%)\\\midrule
Parallel & $\pi/4$ &2.820&34.400&50.00&50.00\\
& .66&1.538&25.568&49.97&49.96\\
& .60&.693&18.081&49.95&49.95\\\midrule
Opposite & $\pi/4$ &17.868&17.868&8.28&91.72\\
& .66&13.004&13.004&6.21&93.79\\
& .60&8.996&8.996&4.05&95.95\\\midrule
Balanced triple & $\pi/4$ &5.896&1.530&98.97&11.12\\
& .66&4.361&1.10&99.32&6.6\\
& .60&3.076&.76&99.63&2.8\\\bottomrule
\end{tabular}
\end{table}

\begin{figure}[htbp]
\centering
\includegraphics[width=.97\linewidth]{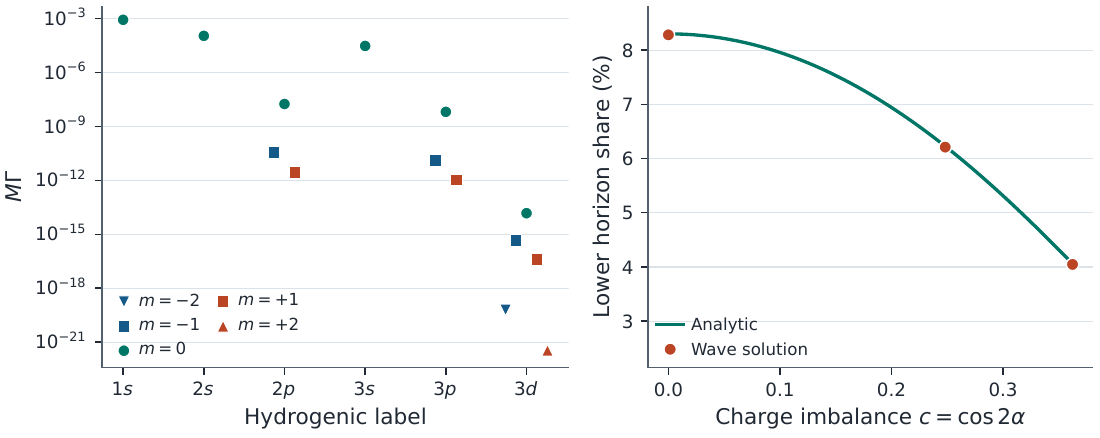}%
\caption{Left, widths of the fourteen clouds in
Table~\ref{tab:shells} at equal charges. Symbols distinguish
$m$. Right, the lower hole's share in the equal-mass
counterrotating pair of Table~\ref{tab:angle} for $m=1$ and $M\mu=0.20$. The curve gives
Eq.~\eqref{eq:share} as $c=\cos(2\alpha)$ varies.}
\label{fig:charge_cloud}
\end{figure}

\Needspace{3\baselineskip}
As $\alpha$ decreases from $\pi/4$ to $0.60$, the lower
hole's $m=+1$ share drops from $8.28\%$ to $4.05\%$ while the lifetimes
remain equal (Table~\ref{tab:angle} and Fig.~\ref{fig:charge_cloud}).
In the parallel pair $\tau_+/\tau_-$ rises from $12.2$ to $26.1$.

Although the predicted share depends on $\alpha$ only through
$\sin(2\alpha)$, complementary angles can give different
frequencies. In the counterrotating pair we find
$M\omega_R=0.1989716616$ at $\alpha=0.66$ and $0.1989716750$
at $\pi/2-0.66$. In the parallel pair and balanced triple,
charge exchange preserves the frequencies and interchanges
the currents at reflected horizons [Eq.~\eqref{eq:complement}].
\FloatBarrier
\section{Comparison of quasinormal and quasibound spectra}\label{sec:common}

We now compare massless QNMs (Sec.~\ref{sec:ring})
and $2p$ scalar clouds (Sec.~\ref{sec:cloud}) on
the same black hole geometries. Both lose energy
through horizon absorption, while the QNMs also
radiate to infinity. We examine how these differences
affect their frequencies and lifetimes.

\Needspace{4\baselineskip}
\subhead{Lifetime reversal between QNMs and QBS }
For the parallel pair and the unequal binaries in
Table~\ref{tab:together}, the $m=+1$ QNM decays
faster than its $m=-1$ partner, while the $m=+1$
cloud lives longer. In configurations A, B and C,
the lifetime ordering of the QNMs can depend on
which modes we pair, as discussed in
Sec.~\ref{sec:ring}. The cloud lifetimes and the
absorbed powers under periodic driving
(Table~\ref{tab:udrive}) are independent of this choice.

\begin{table}[htbp]\centering\small
\caption{Massless QNMs and $2p$ clouds ($M\mu=0.20$)
with $|m|=1$ and $\alpha=\pi/4$. A damping-rate ratio
$\Gamma_+/\Gamma_-=\tau_-/\tau_+>1$ means that the
$m=+1$ mode decays faster. All binaries have $d/M=2$,
with $x=0.65$ for unequal masses. The first three rows
use $|\chi_i|=0.4$. We follow the QNMs along the
spin-first path in A and B and continue from B to C
(Tables~\ref{tab:low} and~\ref{tab:uring}).
Cloud decay rates are given in
Tables~\ref{tab:cloud}--\ref{tab:ladder}.}
\label{tab:together}
\setlength{\tabcolsep}{6pt}
\begin{tabular}{@{}lrrrr@{}}\toprule
& & & \multicolumn{2}{c}{$\Gamma_+/\Gamma_-$}\\
System & $J_{\rm tot}/M^2$ & $M(\omega_{R,+}-\omega_{R,-})$ for QNMs & QNM & QBS\\\midrule
Parallel pair & .100 & .0042 &1.47 &.0820\\
Opposite pair & 0 & 0 &1 &1\\
Unequal, opposite & .060 & .0770 &1.17 &.109\\
Unequal, A & .109 & .0214 &2.34 &.0892\\
Unequal, B & .049 & $-.0146$ &2.33 &.5004\\
Unequal, C & .049 & $-.0064$ &2.34 &.3602\\
Balanced triple & 0 & .0352 &1.064 &3.86\\
Alternating chain & 0 & 0 &1 &1\\\bottomrule
\end{tabular}
\end{table}

In the equal-mass counterrotating pair and the alternating
chain, reflection gives both circulations the same lifetime.
The balanced triple also has $J_{\rm tot}=0$, yet the
QNM and the cloud both decay faster for $m=+1$. Frame dragging cancels
to leading order far away, but persists near the horizons
[Eqs.~\eqref{eq:spin} and~\eqref{eq:farspin}].

\Needspace{4\baselineskip}
\subhead{Changing the mass ratio at fixed $J_i$}
\leavevmode\phantomsection\label{sec:fixed}%
Along the fixed-$J_i$ sequence of
Table~\ref{tab:geo}, the two QNM frequencies
exchange order as $x$ increases
(Table~\ref{tab:ufixed}). The cloud frequency
splitting, however, remains nearly unchanged.
Most of the cloud lies far from the binary, where
the leading contribution to frame dragging depends
only on $J_{\rm tot}$, which remains fixed
[Eq.~\eqref{eq:udipole}].

The distribution of absorption changes considerably.
As the mass difference increases, the lighter hole
receives a progressively smaller share of the
absorption for both circulations. This suppression
is particularly strong for $m=+1$, consistent
with Eq.~\eqref{eq:ulcorr}.

\begin{table}[htbp]\centering\small
\caption{Varying the mass fraction $x$ at
$J_1=J_2=0.0245M^2$ and $d/M=2$.
Here $\Delta_R=M(\omega_{R,+}-\omega_{R,-})$.
A lifetime ratio $\tau_+/\tau_-=\Gamma_-/\Gamma_+>1$
means that the $m=+1$ mode lives longer.
We follow the QNM pair that matches B at $x=0.65$.
The last two columns give hole~2's share of cloud
absorption ($M\mu=0.20$). Hole~2 is lighter for $x>0.50$.}
\label{tab:ufixed}
\setlength{\tabcolsep}{9pt}
\begin{tabular}{@{}r rr rrrr@{}}\toprule
 &\multicolumn{2}{c}{QNMs}&\multicolumn{4}{c}{$2p$ cloud}\\
\cmidrule(lr){2-3}\cmidrule(lr){4-7}
$x$ & $\Delta_R$ & $\tau_+/\tau_-$ & $10^7\Delta_R$ & $\tau_+/\tau_-$ & $f_{2,+}$ & $f_{2,-}$\\\midrule
0.50 & $+0.00103$ & 0.765 & 6.1110 & 3.170 & 0.5000 & 0.5000\\
0.55 & $+0.00415$ & 0.661 & 6.1111 & 2.834 & 0.1570 & 0.2350\\
0.60 & $-0.01106$ & 0.510 & 6.1113 & 2.332 & 0.0307 & 0.0856\\
0.65 & $-0.01465$ & 0.428 & 6.1118 & 1.998 & $4.26\times10^{-3}$ & 0.0273\\
0.70 & $-0.01514$ & 0.385 & 6.1125 & 1.791 & $3.26\times10^{-4}$ & $8.15\times10^{-3}$\\
0.75 & $-0.01534$ & 0.360 & 6.1133 & 1.653 & $2.42\times10^{-6}$ & $2.30\times10^{-3}$\\\bottomrule
\end{tabular}
\end{table}

\FloatBarrier
\Needspace{4\baselineskip}
\subhead{How spin redistributes the horizon currents}
For equal masses, spins $(\chi,-\chi)$ and $\alpha=\pi/4$,
reversing $\chi$ exchanges the upper and lower currents
by reflection. They are equal at zero spin. For $m>0$
we quantify the effect of a small spin on their ratio
by the slope
\begin{equation}
 \frac{1}{m}\left.\frac{\partial}{\partial\chi}
 \ln\frac{F_u(\chi)}{F_l(\chi)}\right|_{\chi=0}.
 \label{eq:S}
\end{equation}
For localized QNMs at $d/M=0.50$, tunnelling through
the barriers around the light ring sets this slope.
On fixed measuring surfaces it approaches $3.8090$
at large $m$ [Eq.~\eqref{eq:slope}].

For circular clouds ($m=\ell$), transmission down each
throat controls the ratio. If $f_{l,{\rm an}}$ is the
predicted share of the lower hole, Eq.~\eqref{eq:share} gives
\[
 \ln\frac{1-f_{l,{\rm an}}}{f_{l,{\rm an}}}
 =\frac{2\pi m\chi}{\sqrt{1-\chi^2}}-\mu[D_1(\chi)-D_2(\chi)] ,
\]
where we evaluate $D_i$ from Eq.~\eqref{eq:correction}
at $(\chi_1,\chi_2)=(\chi,-\chi)$. Differentiating gives
\begin{equation}
 \frac{1}{m}\left.\frac{\partial}{\partial\chi}
 \ln\frac{1-f_{l,{\rm an}}}{f_{l,{\rm an}}}\right|_{\chi=0}
 =2\pi-\frac{\mu}{m}\left.\frac{\dd}{\dd\chi}[D_1(\chi)-D_2(\chi)]\right|_{\chi=0}
 \ \longrightarrow\ 2\pi\quad (M\mu\to0)
 \label{eq:cloudslope}
\end{equation}
at any fixed nonzero separation. In both limits,
a small positive $\chi$ favors the upper horizon.
The different limiting slopes reflect the different
mechanisms controlling absorption. For localized
QNMs, the wave tunnels across the barriers surrounding
the light ring, while for weakly bound clouds,
transmission down each throat controls the absorption.

\Needspace{4\baselineskip}
\subhead{Lifetimes from periodic driving}
Longer-lived modes produce narrower resonances.
We vary the driving frequency $\omega$ and fit
the response near a single resonance to
\begin{equation}
 \mathcal A(\omega)\simeq A_{\rm reg}(\omega)+
 \frac{A_{\rm res}}{\omega-\omega_0+\ii\Gamma_{\rm fit}} .
 \label{eq:response}
\end{equation}
The pole $\omega_0-\ii\Gamma_{\rm fit}$ gives the
frequency and damping rate. Its residue is $A_{\rm res}$.
Interference with the background $A_{\rm reg}$ can skew the peak.

\begin{figure}[htbp]
\centering
\includegraphics[width=.97\linewidth]{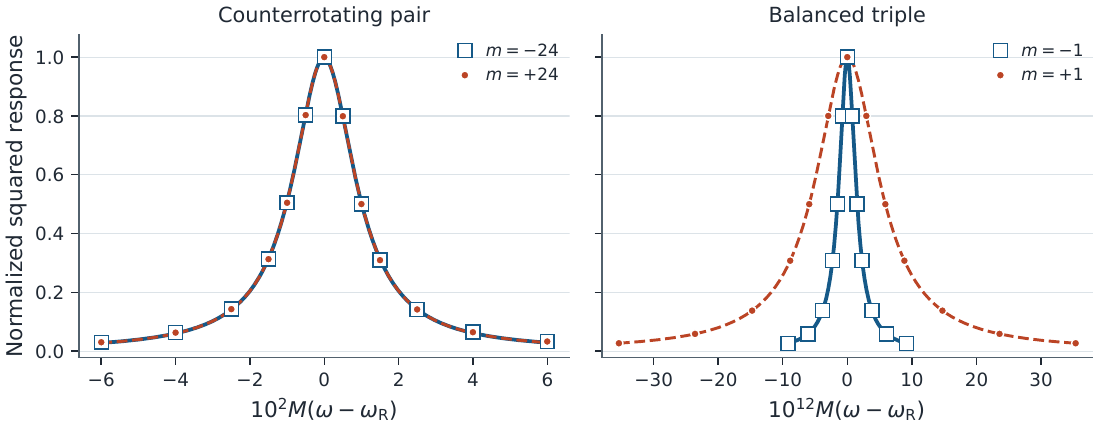}%
\caption{Squared response to a periodic
scalar source. Left, massless QNMs with $m=\pm24$
in the equal-mass counterrotating binary at
$d/M=0.50$ and $(\chi_1,\chi_2)=(0.12,-0.12)$.
The source remains centered on the equatorial
plane for both circulations. Right, $2p$ clouds
with $m=\pm1$ and $M\mu=0.20$ in the balanced
triple. We center each response at its independently
computed $\omega_R$ and normalize it to unity
there. Symbols show numerical solutions. Curves show
fits to Eq.~\eqref{eq:response}, assuming that
the nonresonant part of the response varies
negligibly across the frequency interval shown.}
\label{fig:response}
\end{figure}

In the equal-mass counterrotating binary, reversing
$m$ exchanges the horizon currents. For a source
and receiver symmetric under equatorial reflection,
the two resonance curves coincide
(Fig.~\ref{fig:response}, left).

In the balanced triple, the two resonances have
different widths (Fig.~\ref{fig:response}, right).
The narrower resonance for $m=-1$ corresponds to
the longer-lived cloud.

\Needspace{4\baselineskip}
\subhead{Interference near an exceptional point}
As two QNMs approach an exceptional point, their
individual contributions to the wave response can
become very large. These contributions can interfere
destructively, leaving a finite total
response~\cite{MotohashiEP,NariaiEP}.

At the exceptional point, a brief impulse can excite
a term proportional to $(t/M)e^{-\ii\omega_*t}$.
Although the prefactor grows linearly with time,
the exponential damping eventually dominates since
$\I\omega_*<0$.

\begin{figure}[htbp]
\centering
\includegraphics[width=.89\linewidth]{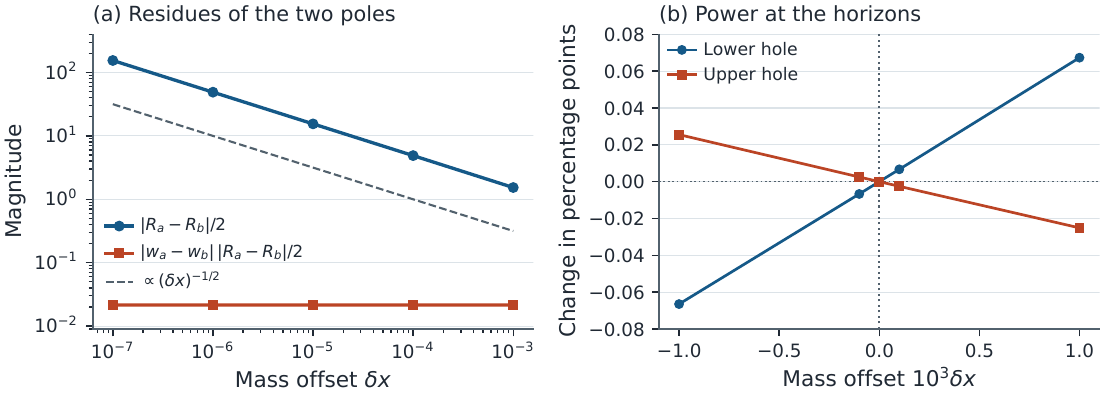}%
\caption{Interference and absorption
near the exceptional point B-I.
(a) As the two poles approach each other,
$|R_a-R_b|/2$ grows, while its product with the
pole separation $|w_a-w_b|$ remains nearly constant.
Here $R_a$ and $R_b$ are the residues of the two
poles. (b) Changes in the fraction of power absorbed
by each black hole, in percentage points relative
to the value at B-I. We vary the mass fraction
$x$ along family B while keeping
$\chi_2=\chi_{2*}$ and $\omega=\R\omega_*$ fixed.
The mass offset is $\delta x=x-x_*$.}
\label{fig:pole_response}
\end{figure}

Figure~\ref{fig:pole_response}(a) shows how the
magnitude of the difference between the two residues
grows as we approach B-I. To examine the corresponding
absorption, we use the source profile of
Table~\ref{tab:udrive} and drive at
$\omega=\R\omega_*$. The absorbed power remains
finite at both B-I and A-II. Near B-I, the fraction
of power absorbed by each black hole varies smoothly
across the exceptional point
[Fig.~\ref{fig:pole_response}(b)].

\FloatBarrier

\section{Conclusions, limitations and outlook}
\label{sec:conclusion}

In a multicenter black hole system, the frequency
and lifetime of a scalar mode alone cannot determine
which black hole receives the largest share of the
total horizon absorption. In an equal-mass binary
with equal and opposite spins, reversing the direction
of wave circulation preserves both the quasinormal
and quasibound spectra while interchanging the
absorption currents at the two horizons. For a
periodic scalar source centered on the equatorial
plane of this binary, the upper black hole absorbs
$98.36\%$ of the injected power at $m=+24$.
Reversing the azimuthal phase pattern of the source
to $m=-24$, while keeping its frequency and spatial
envelope fixed, directs the same fraction of power
into the lower black hole. Frame dragging can
therefore strongly influence absorption even when
every horizon has zero angular velocity.

For QNMs localized near stable light rings, we derive
and numerically verify a tunnelling prediction for
how the ratio of the scalar currents entering the
two black holes varies with their spins. In a binary
with parallel spins, changing the electric-to-magnetic
charge ratio can reverse the ordering of the damping
rates of oppositely circulating modes while their
oscillation frequencies remain distinct.

For more rapidly damped QNMs in unequal-mass
binaries, we find that the identification of
individual resonances can depend on the path
followed in parameter space. Starting from the
same mode, changing the masses before turning on
the spins can lead to a different resonance than
performing these changes in the reverse order.
The final geometry and its spectrum are identical
in both cases. We find numerical evidence that
exceptional points account for these mode exchanges.

Weakly bound scalar clouds reveal two distinct
effects of rotation. The frequency splitting between
oppositely circulating clouds depends primarily on
the total angular momentum, whereas their decay
rates can be highly sensitive to its distribution
among the black holes. At fixed masses, separation
and total angular momentum, changing from equal
angular momenta (configuration B) to equal
dimensionless spins (configuration C) increases
the lighter black hole's partial decay rate for
the $m=+1$ dipole cloud by a factor of $2.70$,
while the $2p$ frequency splitting changes by
only $0.033\%$.

The balanced triple black hole system illustrates why vanishing
total angular momentum alone cannot guarantee
equal lifetimes for opposite circulations.
Despite $J_{\rm tot}=0$, the $m=-1$ dipole cloud
lives $3.86$ times as long as its $m=+1$ counterpart.
The equality of lifetimes in the equal-mass
counterrotating binary follows from the reflection
symmetry that relates the two directions of
circulation.

For weakly bound circular clouds, we derive the
individual horizon absorption rates and obtain
the scaling $M\Gamma_i\propto(M\mu)^{6\ell+6}$.
In the equal-mass counterrotating binary, the
logarithmic correction due to binding contributes
to the total decay rate but cancels from the ratio
of the two horizon currents. Our analytical
predictions reproduce both the total decay rates
and the absorption fractions to within $1\%$ for
the ten $2p$ and $3d$ states in
Table~\ref{tab:weak}.

Our study has several important limitations. First, it is restricted to selected quasinormal
and quasibound modes of a neutral scalar field.
The stability of the coupled gravitational,
electromagnetic and dilaton fields remains an
open question. Our analytical treatment of horizon absorption
for QBSs assumes that the scalar cloud is much
larger than the black hole system. In this limit,
the outer cloud is approximately hydrogenic,
with its spatial profile determined primarily by
the total mass of the system. When the separations
become comparable to the cloud radius, the
gravitational attraction of the individual black
holes can significantly distort the cloud and
alter the strength of the wave reaching each
horizon. Extending our analytical treatment to
this regime would require determining the outer
cloud profile in the multicenter gravitational
field before matching it to the local wave
solutions near each horizon. Our numerical
calculations already incorporate the full
multicenter geometry.

A further extension would be to consider generic
spin orientations~\cite{nonalign}, for which the
loss of axial symmetry allows modes with different
azimuthal numbers $m$ to mix. We plan to investigate
these extensions in future work.
\begin{acknowledgments}
We gratefully acknowledge the support of the Department of Physics
at IIT Kharagpur. We also acknowledge the use of OpenAI's GPT
 for assistance in developing the
numerical codes used in this work. 
\end{acknowledgments}

\subhead{Data availability}
The data associated with this manuscript are available from the authors upon reasonable request.
\appendix
\section{Numerical method}\label{sec:methods}

For a single KK dyonic black hole, we solve a radial equation
for a massless scalar and coupled spherical harmonic
equations for a massive scalar. For multicenter
configurations, we divide the $(\rho,z)$ plane into
small elements, using a finer grid near each horizon.
Within each element, we approximate the field by
polynomials through Gauss-Lobatto points. The
discretized wave equation~\eqref{eq:wave} takes the form
\begin{equation}
 (\mathsf K\bm u)_j+
 \big[\mu^2W(\rho_j,z_j)+2m\omega T(\rho_j,z_j)
 -\omega^2B(\rho_j,z_j)\big]
 u(\rho_j,z_j)\,\Delta V_j=0 .
\end{equation}
Here $\bm u$ contains the field values at the grid
points, $\mathsf K$ represents the spatial derivatives
and azimuthal barrier, and $\Delta V_j$ is the
integration weight at each point.

To impose the ingoing boundary condition, we extend
$1/r_i$ into the complex plane near each horizon so
that the ingoing wave decays towards the grid boundary.
For QNMs, we similarly extend the radial coordinate
at large distances to damp outgoing waves. For QBSs,
the field already decays at infinity. All currents
are evaluated in the real coordinate region.

We determine each complex frequency by starting
from an approximate value and refining it iteratively.
As the black hole parameters change, we use the
previously computed frequency as the initial guess
and compare the spatial profiles to ensure that we
continue to follow the same mode. When two frequencies
approach each other, the iterative search may fail
to distinguish them. We therefore use Beyn's contour
integration method~\cite{Beyn} to independently
determine the number and locations of the modes
within a small circle in the complex frequency plane.

For periodic sources, we solve the same discretized
wave equation at real frequencies with the prescribed
source on the right-hand side. For
Fig.~\ref{fig:response}, we choose a normalized
spatial profile $\bm g$ and set the source vector
to $\mathsf B\bm g$, where
$(\mathsf B)_{jj}=B(\rho_j,z_j)\Delta V_j$.
We measure the response through the overlap
$\mathcal A(\omega)=\bm g^\dagger\bm u$
between the source profile and the resulting
scalar field. We vary the driving frequency
across each resonance and fit the response
using Eq.~\eqref{eq:response}.

For Fig.~\ref{fig:pole_response}(b), we keep the
driving frequency fixed and vary the mass fraction
across the exceptional point B-I.

For slowly decaying clouds, the imaginary part of
the frequency can be too small to resolve directly.
We then determine the partial decay rates from the
horizon currents using
$\Gamma_i=F_i/(2Q_{\mathcal V})$
[Eq.~\eqref{eq:balance}]. We check convergence by
varying the grid resolution, boundary locations and
onset of complex stretching within the grid. For the weakly bound
clouds in Table~\ref{tab:weak}, increasing the local
polynomial degree from nine to eleven changes each
partial decay rate by less than $0.045\%$.

To resolve small frequency splittings, we compute
the two modes with $m=\pm1$ on a common grid.
Multiplying their equations by $\bm u_-^T$ and
$\bm u_+^T$, respectively, and subtracting gives
\[
 \omega_+-\omega_-=
 \frac{\bm u_-^T\mathsf D_+\bm u_+}
      {\bm u_-^T\mathsf B\bm u_+},
 \qquad
 (\mathsf D_+)_{jj}=2T_j\Delta V_j,\quad
 (\mathsf B)_{jj}=B_j\Delta V_j .
\]
Here $T_j$ and $B_j$ are the metric functions at
grid point $j$. The transpose follows from the
complex symmetry of the discretized wave operator.
The real part of this expression gives the
oscillation frequency splitting.
\section{Numerical validation }\label{sec:validation}

\subhead{Frequencies and lifetimes}
At $\alpha=\pi/4$, a single static black hole has the
extremal Reissner-Nordstr\"om geometry. For each
$\ell=0,1,2$, we use two-sided radial shooting to find
the fundamental massless scalar QNM and its first two
overtones. All nine complex frequencies agree with the
continued-fraction results of Onozawa et al.~\cite{Ono}
to the quoted precision.

For the $2p$, $3p$ and $3d$ clouds at $M\mu=0.20$, we
independently integrate the radial equation~\cite{WangRN}
by Taylor series. We match the ingoing solution near the
horizon to the solution that decays at infinity. The resulting
decay rates agree with those from the Gauss-Lobatto
spectral element method to within one part in $10^{12}$.
For the
$3d$ cloud we find \mbox{$M\Gamma=7.74\times10^{-18}$}.

\subhead{Horizon absorption}
We use the radial Wronskian to find the fraction of an
incident massless wave absorbed by the same black hole.
At $M\omega=6.25\times10^{-4}$, the
absorption probabilities for $\ell=0,1,2$ agree with the
leading low-frequency predictions~\cite{BrownRN,EmparanTrezzi}
to within $0.8\%$.

\subhead{Rotation and trapping}
For a single dyon with equal charges and $\chi=0.6$, we
compare the fundamental massless QNMs at $\ell=|m|=24$
and $48$. For either sign of $m$, the change in $\omega_R$
per unit $|m|$ agrees with the photon orbital frequency
$|\Omega|$~\cite{GrunauKruse} to within $0.004\%$.

For equal-mass binaries with $|\chi_i|=0.02$ and $m>0$,
we check the range of separations that admit stable light
rings (Table~\ref{tab:opt}). For both parallel and opposite
spins, the two endpoints agree with those of Kagohashi
et al.~\cite{kag} to within $0.001$ in $d/M$.


\begin{thebibliography}{99}
\interlinepenalty=10000
\renewcommand{\bibliography}[1]{}

\bibitem{Majumdar}
S.~D. Majumdar,
\href{https://doi.org/10.1103/PhysRev.72.390}{A class of exact solutions of Einstein's field equations},
Phys. Rev. \textbf{72}, 390 (1947).

\bibitem{Papapetrou}
A. Papapetrou,
\href{https://sources.nli.ie/Record/PS_UR_081160}{A static solution of the equations of the gravitational field for an arbitrary charge-distribution},
Proc. R. Ir. Acad. A \textbf{51}, 191 (1947).

\bibitem{HartleHawking}
J.~B. Hartle and S.~W. Hawking,
\href{https://doi.org/10.1007/BF01645696}{Solutions of the Einstein-Maxwell equations with many black holes},
Commun. Math. Phys. \textbf{26}, 87 (1972).

\bibitem{Rasheed}
D. Rasheed,
\href{https://arxiv.org/abs/hep-th/9505038}{The rotating dyonic black holes of Kaluza-Klein theory},
Nucl. Phys. B \textbf{454}, 379 (1995).

\bibitem{Larsen}
F. Larsen,
\href{https://arxiv.org/abs/hep-th/9909102}{Rotating Kaluza-Klein black holes},
Nucl. Phys. B \textbf{575}, 211 (2000).

\bibitem{emparan}
R. Emparan and A. Maccarrone,
\href{https://doi.org/10.1103/PhysRevD.75.084006}{Statistical description of rotating Kaluza-Klein black holes},
Phys. Rev. D \textbf{75}, 084006 (2007).

\bibitem{tw}
E. Teo and T. Wan,
\href{https://doi.org/10.1103/PhysRevD.109.044054}{Multicentered rotating black holes in Kaluza-Klein theory},
Phys. Rev. D \textbf{109}, 044054 (2024).

\bibitem{asym}
S. Tomizawa, J. Sakamoto, and R. Suzuki,
\href{https://doi.org/10.1103/p824-5cpg}{Asymmetric dyonic multicentered rotating black holes},
Phys. Rev. D \textbf{112}, 124047 (2025).

\bibitem{nonalign}
S. Tomizawa, H. Furugori, J. Sakamoto, and R. Suzuki,
\href{https://doi.org/10.1103/h1xz-h6z1}{Multirotating black holes with nonaligned angular momenta in 5D Kaluza-Klein theory},
Phys. Rev. D \textbf{114}, 104032 (2026).
\bibitem{Candlish}
G. N. Candlish,
\href{https://doi.org/10.1088/0264-9381/27/6/065005}
{On the smoothness of the multi-BMPV black hole spacetime},
Class. Quantum Grav. \textbf{27}, 065005 (2010),
\href{https://arxiv.org/abs/0904.3885}
{arXiv:0904.3885 [hep-th]}.
\bibitem{SD}
J.~O. Shipley and S.~R. Dolan,
\href{https://doi.org/10.1088/0264-9381/33/17/175001}{Binary black hole shadows, chaotic scattering and the Cantor set},
Classical Quantum Gravity \textbf{33}, 175001 (2016).

\bibitem{DS}
S.~R. Dolan and J.~O. Shipley,
\href{https://doi.org/10.1103/PhysRevD.94.044038}{Stable photon orbits in stationary axisymmetric electrovacuum spacetimes},
Phys. Rev. D \textbf{94}, 044038 (2016).

\bibitem{kag}
E. Kagohashi, R. Suzuki, and S. Tomizawa,
\href{https://doi.org/10.1103/PhysRevD.110.024013}{Innermost stable circular orbits around a spinning black hole binary},
Phys. Rev. D \textbf{110}, 024013 (2024).

\bibitem{moreira}
Z.~S. Moreira, C.~A.~R. Herdeiro, and L.~C.~B. Crispino,
\href{https://doi.org/10.1103/PhysRevD.111.084002}{Spinning generalizations of Majumdar-Papapetrou multi-black-hole spacetimes: Light rings, lensing, and shadows},
Phys. Rev. D \textbf{111}, 084002 (2025).

\bibitem{reviewKS}
K.~D. Kokkotas and B.~G. Schmidt,
\href{https://doi.org/10.12942/lrr-1999-2}{Quasi-normal modes of stars and black holes},
Living Rev. Relativity \textbf{2}, 2 (1999).

\bibitem{reviewBerti}
E. Berti, V. Cardoso, and A.~O. Starinets,
\href{https://doi.org/10.1088/0264-9381/26/16/163001}{Quasinormal modes of black holes and black branes},
Classical Quantum Gravity \textbf{26}, 163001 (2009).

\bibitem{KKshadow}
M. Ghasemi-Nodehi, M. Azreg-A\"{\i}nou, K. Jusufi, and M. Jamil,
\href{https://doi.org/10.1103/PhysRevD.102.104032}{Shadow, quasinormal modes, and quasiperiodic oscillations of rotating Kaluza-Klein black holes},
Phys. Rev. D \textbf{102}, 104032 (2020).

\bibitem{KKstatic}
S.~H. Hendi, S. Hajkhalili, M. Jamil, and M. Momennia,
\href{https://doi.org/10.1140/epjc/s10052-021-09836-9}{Stability and phase transition of rotating Kaluza-Klein black holes},
Eur. Phys. J. C \textbf{81}, 1112 (2021).

\bibitem{ACI}
T. Assump\c{c}\~ao, V. Cardoso, A. Ishibashi, M. Richartz, and M. Zilh\~ao,
\href{https://doi.org/10.1103/PhysRevD.98.064036}{Black hole binaries: Ergoregions, photon surfaces, wave scattering, and quasinormal modes},
Phys. Rev. D \textbf{98}, 064036 (2018).

\bibitem{bernard}
L. Bernard, V. Cardoso, T. Ikeda, and M. Zilh\~ao,
\href{https://doi.org/10.1103/PhysRevD.100.044002}{Physics of black hole binaries: Geodesics, relaxation modes, and energy extraction},
Phys. Rev. D \textbf{100}, 044002 (2019).

\bibitem{TT}
N. Tang and Z. Tao,
\href{https://arxiv.org/abs/2611.24063}{Long lived QNM for multiple black holes},
arXiv:2611.24063 [gr-qc] (2026).

\bibitem{KerrEP}
J.~P. Cavalcante, M. Richartz, and B. Carneiro da Cunha,
\href{https://doi.org/10.1103/PhysRevLett.133.261401}{Exceptional point and hysteresis in perturbations of Kerr black holes},
Phys. Rev. Lett. \textbf{133}, 261401 (2024).

\bibitem{KerrCascade}
J.~P. Cavalcante, M. Richartz, and B. Carneiro da Cunha,
\href{https://doi.org/10.1103/mssm-ws7d}{Ergodic hysteresis of the Kerr black hole spectrum},
Phys. Rev. D \textbf{113}, L101504 (2026).

\bibitem{MotohashiEP}
H. Motohashi,
\href{https://doi.org/10.1103/PhysRevLett.134.141401}{Resonant excitation of quasinormal modes of black holes},
Phys. Rev. Lett. \textbf{134}, 141401 (2025).

\bibitem{NariaiEP}
N. Nakamoto and N. Oshita,
\href{https://doi.org/10.1103/q6q5-lmwt}{Exceptional lines and excitation of nearly double-pole quasinormal modes: A semianalytic study in the Nariai black hole},
Phys. Rev. D \textbf{113}, 104032 (2026).

\bibitem{Detweiler}
S. Detweiler,
\href{https://doi.org/10.1103/PhysRevD.22.2323}{Klein-Gordon equation and rotating black holes},
Phys. Rev. D \textbf{22}, 2323 (1980).

\bibitem{DolanKerr}
S.~R. Dolan,
\href{https://doi.org/10.1103/PhysRevD.76.084001}{Instability of the massive Klein-Gordon field on the Kerr spacetime},
Phys. Rev. D \textbf{76}, 084001 (2007).

\bibitem{Wong}
L.~K. Wong,
\href{https://doi.org/10.1103/PhysRevD.101.124049}{Evolution of diffuse scalar clouds around binary black holes},
Phys. Rev. D \textbf{101}, 124049 (2020).

\bibitem{Ikeda}
T. Ikeda, L. Bernard, V. Cardoso, and M. Zilh\~ao,
\href{https://doi.org/10.1103/PhysRevD.103.024020}{Black hole binaries and light fields: Gravitational molecules},
Phys. Rev. D \textbf{103}, 024020 (2021).

\bibitem{Guo}
Y. Guo, W. Zhong, Y. Ma, and D. Su,
\href{https://doi.org/10.1103/PhysRevD.109.104046}{Mass transfer and boson cloud depletion in a binary black hole system},
Phys. Rev. D \textbf{109}, 104046 (2024).

\bibitem{Yang}
H. Yang and D. Su,
\href{https://doi.org/10.1103/l8xk-rgwb}{Mass distribution of ultralight boson in binary black hole systems},
Phys. Rev. D \textbf{114}, 043018 (2026).

\bibitem{cvetic}
M. Cveti\v{c} and F. Larsen,
\href{https://arxiv.org/abs/hep-th/9706071}{Greybody factors for rotating black holes in four dimensions},
Nucl. Phys. B \textbf{506}, 107 (1997).

\bibitem{siopsis}
G. Siopsis,
\href{https://doi.org/10.1103/PhysRevD.61.024029}{Scalar absorption by spinning D3-branes},
Phys. Rev. D \textbf{61}, 024029 (2000).

\bibitem{Costa}
M.~S. Costa,
\href{https://arxiv.org/abs/hep-th/9912073}{Absorption by double-centered D3-branes and the Coulomb branch of $N=4$ SYM theory},
J. High Energy Phys. \textbf{05} (2000) 041.

\bibitem{Hu}
H.-W. Hu, C. Lan, Z.-K. Guo, and R.-G. Cai,
\href{https://arxiv.org/abs/2609.18105}{Symmetry preservation in black hole quasinormal mode spectra},
arXiv:2609.18105 [gr-qc] (2026).

\bibitem{Ono}
H. Onozawa, T. Mishima, T. Okamura, and H. Ishihara,
\href{https://doi.org/10.1103/PhysRevD.53.7033}{Quasinormal modes of maximally charged black holes},
Phys. Rev. D \textbf{53}, 7033 (1996).

\bibitem{newextremal}
S. Ogawa, T. Hirose, and O. Morikawa,
\href{https://doi.org/10.1093/ptep/ptag160}{Complex-scaling approach to quasinormal modes of Schwarzschild and Reissner-Nordstr\"om black holes},
Prog. Theor. Exp. Phys. \textbf{2026}, 093E03 (2026).

\bibitem{Warburton2010}
N. Warburton and L. Barack,
\href{https://doi.org/10.1103/PhysRevD.81.084039}{Self-force on a scalar charge in Kerr spacetime: Circular equatorial orbits},
Phys. Rev. D \textbf{81}, 084039 (2010).

\bibitem{Mendes2011}
R. F. P. Mendes and G. E. A. Matsas,
\href{https://doi.org/10.1103/PhysRevD.84.124035}{Radiation interference from sources rotating around Schwarzschild black holes},
Phys. Rev. D \textbf{84}, 124035 (2011).

\bibitem{Kanai2013}
K. Kanai and Y. Nambu,
\href{https://doi.org/10.1088/0264-9381/30/17/175002}{Viewing black holes by waves},
Class. Quantum Grav. \textbf{30}, 175002 (2013).

\bibitem{Cardoso2021}
V. Cardoso, F. Duque, and G. Khanna,
\href{https://doi.org/10.1103/PhysRevD.103.L081501}{Gravitational tuning forks and hierarchical triple systems},
Phys. Rev. D \textbf{103}, L081501 (2021).

\bibitem{nist}
W.~C. Martin and W.~L. Wiese,
\href{https://physics.nist.gov/Pubs/AtSpec/node13.html}{Term series, quantum defects, and spectral-line series},
in \emph{Atomic Spectroscopy}, Sec.~13, National Institute of Standards and Technology.

\bibitem{dlmf}
NIST Digital Library of Mathematical Functions,
\href{https://dlmf.nist.gov/33.2}{Coulomb functions, Sec.~33.2, definitions and basic properties},
and \href{https://dlmf.nist.gov/33.5}{Sec.~33.5, limiting forms}.

\bibitem{Beyn}
W.-J. Beyn,
\href{https://doi.org/10.1016/j.laa.2011.03.030}{An integral method for solving nonlinear eigenvalue problems},
Linear Algebra Appl. \textbf{436}, 3839 (2012).

\bibitem{WangRN}
Y.-R. Wang, P. Yang, and K. Zhang,
\href{https://doi.org/10.1007/JHEP07(2026)121}{Quasinormal modes of extremal Reissner-Nordstr\"om black holes via Seiberg-Witten quantization},
J. High Energy Phys. \textbf{07} (2026) 121.

\bibitem{BrownRN}
A.~R. Brown, L.~V. Iliesiu, G. Penington, and M. Usatyuk,
\href{https://doi.org/10.1007/JHEP01(2026)109}{The evaporation of charged black holes},
J. High Energy Phys. \textbf{01} (2026) 109.

\bibitem{EmparanTrezzi}
R. Emparan and S. Trezzi,
\href{https://doi.org/10.1007/JHEP10(2025)023}{Quantum transparency of near-extremal black holes},
J. High Energy Phys. \textbf{10} (2025) 023.

\bibitem{GrunauKruse}
S. Grunau and M. Kruse,
\href{https://doi.org/10.1103/PhysRevD.101.024051}{Motion of charged particles around a scalarized black hole in Kaluza-Klein theory},
Phys. Rev. D \textbf{101}, 024051 (2020).

\end{thebibliography}
\end{document}